\documentclass[11pt, a4paper]{article}

\usepackage[margin=1in]{geometry}
\usepackage[T1]{fontenc}
\usepackage{lmodern}
\usepackage{microtype}
\usepackage{amsmath, amssymb, amsthm}
\usepackage{booktabs}
\usepackage{tabularx}
\newcolumntype{L}{>{\raggedright\arraybackslash}X}
\usepackage{graphicx}
\usepackage{pifont}
\DeclareRobustCommand{\hfull}{\ding{52}}
\DeclareRobustCommand{\hhalf}{\ding{115}}
\DeclareRobustCommand{\hnone}{\ding{56}}
\usepackage{enumitem}
\usepackage{xcolor}
\PassOptionsToPackage{hyphens}{url}
\usepackage[colorlinks=true, linkcolor=blue!50!black, citecolor=blue!50!black, urlcolor=blue!50!black]{hyperref}
\hypersetup{pdftitle={A Resource Calculus for Degree Regulations}, pdfauthor={Albert Sunny}}
\usepackage{authblk}

\usepackage{tocloft}
\theoremstyle{definition}
\newtheorem{defn}{Definition}[section]
\newtheorem{thm}[defn]{Theorem}
\newtheorem{lem}[defn]{Lemma}
\newtheorem{prop}[defn]{Proposition}
\newtheorem{cor}[defn]{Corollary}
\newtheorem{asm}[defn]{Assumption}
\newtheorem{exa}[defn]{Example}

\newcommand{\Gather}{\mathsf{Gather}}
\newcommand{\Draw}{\mathsf{Draw}}
\newcommand{\pool}{\mathit{pool}}
\newcommand{\mode}{\mathit{mode}}
\newcommand{\Allowance}{\mathsf{Allowance}}
\newcommand{\Prior}{\mathsf{Prior}}
\newcommand{\earned}{\mathit{earned}}
\newcommand{\rlist}{\mathit{reads}}
\newcommand{\Bound}{\mathsf{Bound}}
\newcommand{\true}{\mathsf{true}}
\newcommand{\regcheck}{\mathit{check}}
\newcommand{\pass}{\mathsf{pass}}
\newcommand{\warn}{\mathsf{warn}}
\newcommand{\Ach}{\mathit{Ach}}
\newcommand{\safe}{\mathit{admissible}}
\newcommand{\avail}{\mathit{avail}}
\newcommand{\offered}{\mathit{offered}}
\newcommand{\adm}{\mathit{adm}}
\newcommand{\registrable}{\mathit{registrable}}
\newcommand{\eligible}{\mathit{eligible}}
\newcommand{\mayTake}{\mathit{mayTake}}
\newcommand{\qualifies}{\mathit{qualifies}}
\newcommand{\coreqMet}{\mathit{coreqMet}}
\newcommand{\best}{\mathit{best}}
\newcommand{\passed}{\mathit{passed}}
\newcommand{\satset}{\mathit{attended}}
\newcommand{\course}{\mathit{course}}
\newcommand{\courses}{\mathit{courses}}
\newcommand{\credited}[1]{\pi({#1})}
\newcommand{\grade}{\mathit{grade}}
\newcommand{\point}{\mathit{point}}
\newcommand{\Passing}{\mathit{Passing}}
\newcommand{\Sitting}{\mathit{Attended}}
\newcommand{\LetterGraded}{\mathcal{C}_\ell}
\newcommand{\PassFail}{\mathcal{C}_p}
\newcommand{\gpa}{\mathit{gpa}}
\newcommand{\pre}{\mathit{pre}}
\newcommand{\coreq}{\mathit{coreq}}
\newcommand{\dem}{\mathit{dem}}
\newcommand{\simrel}{\mathsf{sim}}
\newcommand{\eqrel}{\mathsf{eq}}
\newcommand{\eqin}{\in_{\eqrel}}
\newcommand{\eqsub}{\subseteq_{\eqrel}}
\newcommand{\sep}{\mathbin{*}}
\newcommand{\surplus}{\mathit{surplus}}
\newcommand{\load}{\mathit{load}}
\newcommand{\Lmax}{L_{\max}}
\newcommand{\dmax}{d_{\max}}
\newcommand{\creditm}{\mathsf{credit}}
\newcommand{\merge}{+}
\newcommand{\countm}{\mathsf{count}}
\newcommand{\bigsep}{\mathop{\text{\Large$\sep$}}}
\newcommand{\dres}{\mathbin{\downharpoonright}}

\title{A Resource Calculus for Degree Regulations}
\author[]{Albert Sunny}\affil[]{Department of Computer Science and Engineering \\Indian Institute of Technology Palakkad \\Kerala, India}
\affil[]{\texttt{albert@iitpkd.ac.in}}
\date{December 30, 2026}

\begin{document}
	\maketitle
	
	\begin{abstract}
		Degree regulations specify the academic requirements for a degree. They are seldom given a formal semantics, and the general results we know of concern the complexity of checking requirements, of comparing programs and of planning. We present a calculus for degree regulations in which credit is a resource that a requirement consumes, whereas an achievement is a property of the record and the student's background that is read without being consumed. Requirements are combined with a separating conjunction over footprints, which rules out double counting. We prove that satisfaction is preserved when a record is extended, that refinement of a regulation by a curriculum is sound, and that registering an admissible set of courses in the current term preserves the existence of a graduating plan, provided the rules on repeated attempts and on averages are monotone. Double majors, dual degrees, honors and revisions are derived without extending the language, and a minor is a further requirement on the same record. We encode a corpus of sixteen published documents from six countries, record where the calculus and the corpus agree, and identify the clauses the language cannot express.
	\end{abstract}

	\tableofcontents

	\section{Introduction}
	\label{sec:intro}

    Consider a program that requires 19 credits of core coursework, one of whose 4-credit core courses also establishes a \emph{discrete mathematics} competency that a later elective lists as a prerequisite. A student who passes this course expects it to count toward the core and to meet the prerequisite. If the course is used up when it establishes the prerequisite, its credits are no longer available for the core. If instead a course may be used any number of times, nothing stops its credits from counting toward a second credit requirement. \emph{Credit} is something a student spends, and the credits of this course should therefore be counted exactly once, whereas an \emph{achievement}, such as a course attended or a competency held, is something a regulation reads without spending, and can meet any number of prerequisites.

    We treat credit as a resource that requirements consume. Each requirement is met by a set of the student's credited courses, its \emph{footprint}. Footprints are drawn from the \emph{credited projection} of the record, which retains one enrollment for each passed course, so failure, repetition and grade improvement need no constructs of their own in the requirement language. Requirements are combined with the separating conjunction of separation logic~\cite{reynolds2002,ohearn2001}, which divides a footprint between them, so that no course is spent twice. The resulting language is a fragment of Boolean BI, the logic underlying separation logic. An achievement is checked against the record and the student's \emph{background}, the competencies held on entry, and takes no footprint. Since a requirement may depend on the background, one curriculum serves students with different backgrounds. In the terminology of separation logic, credit is spatial and achievement is pure, and linear logic~\cite{girard1987} separates consumable from persistent hypotheses in the same way. A regulation states its coursework as requirements under labels and names the achievements it reads, and a curriculum refines a regulation for a particular program.

    Requirements are generated by a grammar, so a property proved by induction on it holds for every regulation expressible in the language. We prove that satisfaction is \emph{upward closed}, that is, a satisfied requirement remains satisfied as the record is extended with further enrollments, and that refinement is \emph{sound}, that is, every record that satisfies a curriculum satisfies the regulation it refines. A \emph{graduating plan} schedules the terms after the current one so that the curriculum is completed within the permitted duration, and a student's state is \emph{feasible} when such a plan exists. The registration gate decides from the student's state alone, with no plan, whether a set of courses is \emph{admissible}, and we prove that registering an admissible set from a feasible state leaves the state feasible, provided the attempt rule and, under a minimum average, the averaging rule are monotone. Entering a new term can make the state infeasible. We show that if the student has registered as a graduating plan prescribes and all earlier grades are known and agree with the plan, then the courses planned for the new term, if there are any, are admissible, and registering them makes the state feasible again.

	We evaluate the calculus against a corpus of sixteen documents from six countries, namely nine regulations, five curricula, a course map and a subject catalog. The regulations themselves state several of our constructs, among them the credited projection and the computation of a grade average as a maximization over footprints. A few clauses state the distinction between credit and achievement, such as a focus-area rule at NUS and a waiver at IIT Palakkad. The remaining clauses are consistent with it, apart from those that deliberately count work twice. When the calculus and a regulation diverge, we record the clause and the design decision that excludes it. The calculus is implemented in Python, and all our numbered results are also proved in Lean.

  \medskip
  \noindent
  The contributions of this paper are as follows.

\begin{enumerate}[label=(\arabic{*}), itemsep=2pt]
    \item A requirement language with five constructs and a footprint semantics, in which credit is spent under separating conjunction, and regulations that name, beside their coursework, the achievements they read.

    \item Proofs that satisfaction is upward closed, that refinement of a regulation by a curriculum is sound, and that registering an admissible set of courses preserves feasibility, as does passing its courses, with the highest passing grades when the regulation imposes a minimum grade average. The last two hold under the monotonicity conditions stated above.

    \item Double majors, dual degrees, honors and revisions, including the migration of a cohort, derived with no extension of the language, and minors as further requirements on the same record.

    \item An encoding study of the corpus, showing what the calculus captures directly, what requires reformulation and what lies outside it.
\end{enumerate}

     Section~\ref{sec:related} reviews related work. Section~\ref{sec:calculus} develops the calculus and Section~\ref{sec:planning} its planning layer. Section~\ref{sec:derivations} derives the constructions of item~(3), Section~\ref{sec:validation} reports the encoding study, and Section~\ref{sec:conclusion} states the limits of the calculus and discusses the complexity of satisfaction and planning. Table~\ref{tab:notation} lists the main notation.

\section{Related work}
	\label{sec:related}
	
		The work closest to ours is that of Hahn et al.~\cite{hahn2024}, who formalize study regulations at the University of Potsdam in answer set programming to generate study plans. Their analysis covers more than a dozen regulations and leads to a general framework.

        Their basic unit is the module, which a department realizes through courses. They define a constraint semantically, as the set of study plans that satisfy it, and then use a small set of predicates to encode these constraints. This allows them to express any property that can be defined over study plans. In particular, they can state restrictions on what a student may take and not only on what may be credited. Their study plans record the modules of each semester and no grades, so a failed attempt, its repetition and grade averages lie outside their study plans. We fix the vocabulary through a grammar and prove upward closure and the soundness of refinement once for every requirement it generates. In their framework, such properties would have to be established separately for each constraint or encoding pattern.

		Although their framework admits any such constraint, their ASP encoding handles a few recurring forms, mainly through predicates for emptiness, equality, inclusion, cardinality bounds, and weighted sums. These predicates amount to a requirement language that was identified empirically. Their weighted sums and cardinality bounds correspond to the credit and count bounds of Section~\ref{sec:req}, while inclusion and equality correspond to count bounds and the choice of pool. Their uses of emptiness, which keep a module to its season and to one semester of a study plan, correspond to the offering and to the availability of a course in Section~\ref{sec:planning}. Section~\ref{sec:potsdam} compares the two vocabularies and encodes their running example.

        The distinction between credit and achievement is absent from their framework. Module groups are sets and may overlap, and a module contributes its credits to every group it lies in. In their running example the groups are nested, with the optional group containing the foundational one and the whole program containing both. As a result, the overlap is a stack of bounds on one footprint and no credit is counted twice. The framework, however, has no notion of consumption, so nesting and double counting are written in the same way and nothing marks which of the two is intended. When groups overlap and an institution intends a module to count once, the group it serves would have to be fixed by an additional constraint. In our calculus, the separating conjunction $\sep$ captures this distinction, and a course may still establish several competencies. Their credit-threshold prerequisite (90 credits accumulated before the semester of the thesis) is expressed as a temporal constraint on a running credit total and not as an achievement read from the record.

		Otunuya et al.~\cite{otunuya2025} model a degree program in the specification language SemaLogic and answer students' questions about their study plans with an answer set programming service. A question is put as bounds on, or preferences over, sums, counts and ranges of attributes of the modules, such as credits. Their concern is the choice among the study plans of one program, whereas ours is what holds of every regulation in the language.

        In linear logic the distinction between persistent and consumable hypotheses is explicit in dual-context presentations~\cite{barber1996} and in focused proof search~\cite{andreoli1992}. Linear logic programming has also long combined consumable state with persistent facts~\cite{hodas1994}, as does Ceptre for interactive systems~\cite{martens2015}. We nevertheless choose a footprint model, because the regulations in our corpus specify credit totals and rule out counting the same or overlapping work twice. These are properties of the set of resources spent, which a linear context does not expose directly.

		Schneider et al.~\cite{schneider2018} formalize curriculum timetabling in the B method and execute the resulting model with ProB, which lets them validate institutional timetables and support their incremental modification. They check whether a given timetable lets a student attend the classes that a curriculum prescribes without conflicts and within the standard period of study. Their model includes the choice of modules, stated as a tree with a minimum and a maximum number of modules or credits at each level, and a class that fits two requirements counts toward one of them only. The requirements there are data against which a timetable is validated, whereas we take the offering as given and study the requirements themselves. Catala~\cite{merigoux2021} formalizes legal rules, encoding statutes clause by clause, in one-to-one correspondence with the source text. Its case studies are US tax law and French family benefits, and it uses prioritized default logic and no resource logic.

		General results on degree requirements have been proved about their complexity. Parameswaran et al.~\cite{parameswaran2011} recommend courses that help a student meet requirements of the form ``take $k$ courses from a set'', where a course is used once. They decide whether the courses taken meet such requirements by maximum flow, and show that the problem becomes NP-hard with forbidden pairs of courses, with minimum units or with nesting. Turaev et al.~\cite{turaev2026} model a curriculum by prerequisites, credit thresholds on groups of courses and a capacity per term, and a course may count toward several groups. They show that finding the time to a degree is strongly NP-hard, and that deciding whether every way to complete one program also completes another is coNP-complete. Baldoni et al.~\cite{baldoni2007} state models of curricula as constraints on competencies in linear temporal logic, and check by model checking that a curriculum complies with one. Our results are of a different kind from all of these, since they concern what is preserved when a record grows, a regulation is refined or a student registers.

		Other work on degree planning is algorithmic and takes the requirements as given. Samaranayake et al.~\cite{samaranayake2023} present a decision-support system that stores degree requirements in a uniform data structure and evaluates a student's completed courses against candidate majors and minors. Rosas Baldazo et al.~\cite{baldazo2023} schedule personalized study plans with duration models that account for stress and learning effects. Wagner et al.~\cite{wagner2023} combine process mining with rule-based reasoning for study planning and monitoring. Shen et al.~\cite{shen2022} recommend courses by extending a traditional recommendation algorithm with course-path factors.

		Curricular analytics~\cite{heileman2018} studies the prerequisite graph of a program. It scores a course by its delay factor, the number of courses on the longest prerequisite path through it, and by its blocking factor, the number of courses reachable from it. A curriculum in curricular analytics is the set of a program's courses with their requisite relations, and its term-by-term arrangement is a degree plan, which corresponds to a graduating plan in our framework. We use curriculum for the requirements a program imposes under a regulation.

        University registrars already use requirement languages. Degree-audit systems such as Ellucian's Degree Works encode program requirements as rules, written with a tool called Scribe, that drive degree audits~\cite{degreeworks}. To our knowledge, these languages have no stated semantics and provide no formal guarantees about the regulations they encode. Our calculus gives a formal semantics to requirements of the kind they check, within the limits that Section~\ref{sec:divergence} records.

        The regulations we formalize are constitutive, in the ``counts as'' sense that Jones and Sergot formalize~\cite{jones1996}. They define what counts as satisfying a requirement and being eligible to register. We do not treat them as normative rules, although regulations do also impose obligations, grant permissions, and specify sanctions. Formalizing these aspects belongs to deontic logic and compliance frameworks~\cite{governatori2005}, which represent violations and their consequences explicitly. The term-boundary progression gates of Section~\ref{sec:gates-finding} lie between constitutive and normative rules.
	
	\section{The calculus}
	\label{sec:calculus}

	\begin{table}[p]
	\centering
	\small
	\begin{tabularx}{\textwidth}{@{}l>{\raggedright\arraybackslash}Xl@{}}
	\toprule
	Symbol & Meaning & Definition \\
	\midrule
	\multicolumn{3}{@{}l}{\emph{Courses and grades}} \\
    \midrule
	$\mathcal{C}$, $\LetterGraded$, $\PassFail$ & courses, letter-graded courses, pass/fail courses & \ref{def:universe} \\
	$\Gamma_{\creditm}$, $\Gamma_{\countm}$ & credit and number of a set of enrollments & \ref{def:enrollment} \\
	$G$, $\Passing$, $\Sitting$ & grades; those that pass; those that record attendance & \ref{def:grades} \\
	$\point(g)$, $\le_{G}$ & grade points of a letter grade; order on grades & \ref{def:grades} \\
	$\eqrel$, $\simrel$ & equivalent courses; courses not credited together & \ref{def:eqsim} \\
	$\eqin$, $\eqsub$ & membership and inclusion up to $\eqrel$ & \ref{def:eqsim} \\
	\addlinespace
    \midrule
	\multicolumn{3}{@{}l}{\emph{Records and footprints}} \\
    \midrule
	$T$, $e$, $\bot$ & record, enrollment, grade of a pending enrollment & \ref{def:enrollment}, \ref{def:record} \\
	$\passed(T)$, $\satset(T)$ & courses passed and courses attended & \ref{def:cuts} \\
	$\best(c,T)$, $\credited{T}$ & best enrollment of a passed course; all of these & \ref{def:best}, \ref{def:credited} \\
	$W$, $E{\dres}S$ & footprint; the part of $E$ in the pool $S$ & \ref{def:footprint}, \ref{def:restrict} \\
	$B \subseteq \mathcal{K}$ & background, the competencies held on entry & \ref{def:comp} \\
	\addlinespace
    \midrule
	\multicolumn{3}{@{}l}{\emph{Requirements}} \\
    \midrule
	$R$, $\true$, $\Prior(k)$ & requirement; any footprint; a competency held on entry & \ref{def:reqlang} \\
	$\Bound(P,m,M,\mode)$ & floor $m$ and ceiling $M$ on the courses of $P$ & \ref{def:reqlang} \\
	$\sep$, $\mathbf{1}$ & separating conjunction and its unit & \ref{def:sat} \\
	$\Draw(S)$, $\Gather(S,m,M,\mode)$ & footprint within the pool $S$; with a bound on $S$ & \ref{def:reqlang} \\
	$\pool(R)$ & courses from which a requirement may draw & \ref{def:pool} \\
	$T,B,W \models R$ & $W$ meets $R$ at record $T$ and background $B$ & \ref{def:sat} \\
	$R' \sqsubseteq R$ & $R'$ refines $R$ & \ref{def:requirement_refine} \\
	\addlinespace
    \midrule
	\multicolumn{3}{@{}l}{\emph{Achievements, regulations and curricula}} \\
    \midrule
	$\dem(k)$, $\earned(k,T)$ & demonstration of a competency; $T$ earns $k$ & \ref{def:dem} \\
	$\mathcal{A}$, $\Ach(T,B)$ & achievements; those a student holds & \ref{def:ach} \\
	$\pre(c)$, $\coreq(c)$ & prerequisites and co-requisites of a course & \ref{def:preq}, \ref{def:coreq} \\
	$\Sigma$, $\lambda \in \mathcal{L}$, $\rlist(\Sigma)$ & regulation, label, reads of the regulation & \ref{def:regulation} \\
	$\mathcal{V}$, $\gpa_{\mathcal{V}}(T,B,\Phi)$ & averaging rule and the average under it & \ref{def:cgpa} \\
	$\rho$ & number of breaks that do not count & \ref{def:reg_params} \\
	$\dmax$, $\Lmax$, $\mathit{gpa}_{\min}$ & most terms of study, most credits in a term, least average & \ref{def:reg_params} \\
	$\qualifies(T,B,\Phi)$ & the record qualifies for the award & \ref{def:qualifies} \\
	$\Phi$ & curriculum, a regulation that refines another & \ref{def:curriculum} \\
	\addlinespace
    \midrule
	\multicolumn{3}{@{}l}{\emph{Planning and registration}} \\
    \midrule
	$\adm$, $\tau$, $\tau_{\max}$ & admission term, current term, deadline & \ref{def:admission}, \ref{def:state} \\
	$\offered(u)$, $\mathit{Regular}$ & courses offered in a term; the regular semesters & Section~\ref{sec:planning} \\
	$s = (T,B,\adm,\tau)$ & student state & \ref{def:state} \\
	$\mathit{elapsed}(j)$, $\mathit{studied}(T,\tau)$ & number of regular terms after $\adm$ up to $j$; number of those that are terms of study or $\tau$ & \ref{def:state} \\
	$\mayTake(c,T,B)$ & the course may be attempted, for the first time or again & \ref{def:improve} \\
	$\avail(T,B,\tau)$ & the courses open to the student in term $\tau$ & \ref{def:avail} \\
	$\registrable(c,T,B,\tau)$ & the course may be registered for & \ref{def:registrable} \\
	$\safe(S,s)$ & the set of courses passes the registration gate & \ref{def:safe} \\
	$T^{*}$, $T^{\circ}$ & record with some, or all, pending grades filled in & \ref{def:resolution} \\
	$P = (P_{1},\dots,P_{h})$ & graduating plan over the next $h$ terms & \ref{def:plan} \\
	\addlinespace
    \midrule
	\multicolumn{3}{@{}l}{\emph{Derived constructions}} \\
    \midrule
	$\Phi \merge_{\mathcal{O}} \Psi$, $\Phi + \Psi$ & merge of two regulations over labels $\mathcal{O}$; extension & \ref{def:merge} \\
	$\Omega$, $\mathcal{M}$, $\mathcal{D}(\Phi)$ & residual demands; disciplinary labels and achievements & \ref{def:disciplinary} \\
	\bottomrule
	\end{tabularx}
	\caption{Notation and the definitions that introduce it.}
	\label{tab:notation}
	\end{table}

	\subsection{Courses and grades}
	\label{sec:courses}

	\begin{defn}
		\label{def:universe} The set $\mathcal{C}$ of courses is finite. Every course is either letter graded or pass/fail, and
		carries a credit weight:
		\[
		\mathcal{C}= \LetterGraded \uplus \PassFail, \qquad \Gamma_{\creditm}: \mathcal{C}
		\to \mathbb{N}.
		\]
		
	\end{defn}

	\begin{defn}
		\label{def:grades} $G = G_{\ell} \uplus G_{p}$ is a finite set of grade symbols, partitioned into those a letter-graded course may receive and those a pass/fail course may receive. Two nested subsets are distinguished,
		\[
		\Passing \subseteq \Sitting \subseteq G,
		\]
		and a partial map $\point : G \rightharpoonup \mathbb{N}$ of grade points is defined exactly on $G_{\ell}$. A grade in $\Passing$ credits its course, while one in $\Sitting$ records that the student attended the course. Each half of $G$ contains a passing grade, so every course can be passed. Grades $g_{0}$ and $g$ that are both in $G_{\ell}$ or both in $G_{p}$ are ordered by
		\[
		g_{0} \le_{G} g \iff
		\begin{cases}
            g \in \Passing \wedge \point(g_{0}) \le \point(g) & \text{if } g_{0} \in G_{\ell} \cap \Passing, \\
			g \in \Passing & \text{if } g_{0} \in G_{p} \cap \Passing, \\
			g \in \Sitting & \text{if } g_{0} \in \Sitting \setminus \Passing, \\
			\text{true} & \text{if } g_{0} \notin \Sitting.
		\end{cases}
		\]
	\end{defn}

	The relation $\le_{G}$ is a total preorder on $G_{\ell}$ and on $G_{p}$. For each course $c$, let $G(c)$ denote its grading alphabet, which is $G_{\ell}$ if $c \in \LetterGraded$, and $G_{p}$ otherwise. A passing grade of $G(c)$ is a \emph{highest passing grade} of $c$ when no passing grade of $G(c)$ ranks strictly above it under $\le_{G}$, so every passing grade of a pass/fail course is one. Where an institution's scale ranks lower numbers higher, we take $\point$ to be an order-reversing affine rescaling of it, and rescale with it the minimum average of Definition~\ref{def:reg_params} and any other threshold on grade points. An affine map carries weighted means to weighted means.

	\begin{exa}
		\label{exa:grades} The IIT Palakkad B.Tech.\ regulation~\cite{iitpkd-btech} awards $\mathrm{U}$ when a student has attended but failed a course, and $\mathrm{W}$ when the student has inadequate attendance. Both carry zero grade points, but a course with a $\mathrm{U}$ grade can satisfy a prerequisite, whereas a course with a $\mathrm{W}$ grade cannot. Here $\mathrm{U} \in \Sitting$ and $\mathrm{W} \notin \Sitting$, and neither is in $\Passing$.
	\end{exa}

	\begin{defn}
		\label{def:eqsim} $\eqrel \subseteq \mathcal{C}\times \mathcal{C}$ is an equivalence relation. $\eqrel(c,c')$ means $c$ stands in for $c'$ wherever $c'$ is named.
		$\simrel \subseteq \mathcal{C}\times \mathcal{C}$ is reflexive and symmetric. $\simrel(c,c')$ means at most one of $c$ and $c'$ may count in one footprint (Definition~\ref{def:footprint}), because their
		contents overlap. Membership and inclusion are read up to $\eqrel$. For $c \in \mathcal{C}$ and $P, S \subseteq \mathcal{C}$,
		\[
		c \eqin S \iff \exists c' \in S.\ \eqrel(c,c'), \qquad P \eqsub S \iff \forall
		c \in P.\ c \eqin S .
		\]
	\end{defn}

	Since $\eqrel$ is transitive, $\eqsub$ is transitive. It is also monotone in its right-hand argument, that is, $P \eqsub S$ and $S \subseteq S'$ give $P \eqsub S'$.

	\begin{asm}
		\label{asm:coherence} $\eqrel$ and $\simrel$ satisfy the following conditions.
		\begin{enumerate}[label=(\alph{*}), itemsep=0pt]
			\item $\eqrel \subseteq \simrel$, that is, equivalent courses conflict.

			\item $\simrel$ is closed under $\eqrel$, that is, if $\simrel(a,b)$ and $\eqrel(b,b')$ then $\simrel(a,b')$.

			\item $\Gamma_{\creditm}$ is constant on $\eqrel$-classes, and no $\eqrel$-class straddles $\LetterGraded$ and $\PassFail$.
		\end{enumerate}
	\end{asm}

	Condition (a) follows from (b), since $\simrel$ is reflexive, and is listed separately because the proofs refer to it.

	\begin{defn}
		\label{def:conflict-free} A set of courses $P \subseteq \mathcal{C}$ is \emph{conflict-free}
		if $\forall c,c' \in P.\ c \neq c' \implies \neg\simrel(c,c').$
	\end{defn}

	\subsection{Records, footprints and backgrounds}
	\label{sec:records}

	\begin{defn}
		\label{def:enrollment} An \emph{enrollment} is a triple
		$e = (\course(e), \mathit{term}(e), \grade(e))$ with
		$\course(e) \in \mathcal{C}$, $\mathit{term}(e) \in \mathbb{N}$, and
		\[
		\grade(e) \in
		\begin{cases}
			G_{\ell} \uplus \{\bot\}, & \course(e) \in \LetterGraded, \\
			G_{p} \uplus \{\bot\}, & \course(e) \in \PassFail.
		\end{cases}
		\]
		We write $\mathcal{E}$ for the set of enrollments.
	\end{defn}

	The term of an enrollment is a calendar term, so a record does not depend on when its student was admitted. An enrollment with grade $\bot$, one whose grade has not yet been determined, is \emph{pending}.
	Since $\bot \notin \Sitting$, a pending enrollment is neither attended
	nor passed. A finite set of enrollments $E \subseteq \mathcal{E}$ can be measured in two ways:
	\[
	\Gamma_{\creditm}(E) = \sum \nolimits_{e \in E}\Gamma_{\creditm}(\course(e))
	, \qquad \Gamma_{\countm}(E) = |E|.
	\]

	\begin{defn}
		\label{def:record} A \emph{record} is a finite set of enrollments $T \subseteq \mathcal{E}$, carrying at most one enrollment of a given course in a given term. Let $\courses(T)$ denote the set $\{\course(e) : e \in T\}$.
	\end{defn}

	\begin{defn}
		\label{def:cuts} The courses a record $T$ passes and the courses it attends are
		\begin{align*}
			\passed(T) & = \{\, c \in \courses(T) : \exists e \in T.\ \course(e) = c \wedge \grade(e) \in \Passing \,\} \\
			\satset(T) & = \{\, c \in \courses(T) : \exists e \in T.\ \course(e) = c \wedge \grade(e) \in \Sitting \,\}.
		\end{align*}
		$\passed(T) \subseteq \satset(T)$, since $\Passing \subseteq \Sitting$. We call $\passed(T)$ and $\satset(T)$ the two \emph{cuts} of $T$.
	\end{defn}

	\begin{defn}
		\label{def:best} For $c \in \passed(T)$, let
		\[
		E_{c}(T) = \{\, e \in T : \course(e) = c \ \wedge\ \grade(e) \in \Passing
		\,\}
		\]
		be the set of passing enrollments of $c$ in $T$. Define an order $\le_{c}$ on $E_{c}(T)$ by
		\[
		e \le_{c} e' \iff
		\begin{cases}
			\point(\grade(e)) \le \point(\grade(e')) & \text{if } c \in \LetterGraded, \\
			\mathit{term}(e) \le \mathit{term}(e') & \text{if } c \in \PassFail,
		\end{cases}
		\]
		with ties among letter grades broken by $\mathit{term}(e) \le \mathit{term}(e')$. By Definition~\ref{def:record} no two enrollments of $c$ share a
		term, so $\le_{c}$ is total. The \emph{best enrollment} of $c$ in $T$ is
		\[
		\best(c,T) = \max\nolimits_{\le_c}E_{c}(T).
		\]
	\end{defn}

	\begin{defn}
		\label{def:restrict} The \emph{restriction} of a set of enrollments $E \subseteq \mathcal{E}$ to a pool $S \subseteq \mathcal{C}$ is
		\[
		E{\dres}S = \{\, e \in E : \course(e) \eqin S \,\}.
		\]
	\end{defn}

	\begin{defn}
		\label{def:credited} The \emph{credited projection}
		$\credited{T}\subseteq T$ is defined as
		\[
		\credited{T}= \{\, \best(c,T) : c \in \passed(T) \,\}.
		\]
	\end{defn}

	$\credited{T}$ holds exactly one enrollment per passed course, so $\courses(\credited{T}) = \passed(T)$ and $\credited{\credited{T}}= \credited{T}$. The measures of a subset of $\credited{T}$ therefore do not depend on failed attempts, repeated enrollments or grade improvements.

	\begin{defn}
		\label{def:footprint} A \emph{footprint} of a record $T$ is a subset $W \subseteq \credited{T}$ with $\courses(W)$ conflict-free. The record is left implicit where it is clear from context. Every subset of a footprint is a footprint.
	\end{defn}

	\begin{defn}
		\label{def:lift}
		Let $T$ and $T'$ be records and $W$ a footprint of $T$. A \emph{choice of equivalents} for $W$ in $T'$ is a map $\varphi : \courses(W) \to \passed(T')$ with $\eqrel(c,\varphi(c))$ for every $c$. The \emph{lifting} of $W$ to $T'$ along $\varphi$ is
		\[
		W{\uparrow}_{\varphi}T' = \{\, \best(\varphi(c),T') : c \in \courses(W) \,\} .
		\]
		When $T \subseteq T'$, the identity is a choice of equivalents, and we write $W{\uparrow}T'$ for the lifting along it, so that $W{\uparrow}T' = \{\, \best(c,T') : c \in \courses(W) \,\}$. For $W_{1} \subseteq W$ we write $W_{1}{\uparrow}_{\varphi}T'$ for the lifting of $W_{1}$ along the restriction of $\varphi$ to $\courses(W_{1})$.
	\end{defn}

	\begin{defn}
		\label{def:comp} $\mathcal{K}$ is a finite set of competencies.
		A \emph{background} $B \subseteq \mathcal{K}$ is the set of competencies a student holds on entry.
	\end{defn}

	\subsection{Requirements}
	\label{sec:req}

	\subsubsection{Syntax and semantics}

	\begin{defn}
		\label{def:reqlang} A \emph{requirement} is generated by
		\[
		\begin{array}{r@{\ }c@{\ }l@{\qquad}l}
			R & ::= & \true & \text{any footprint} \\
  			& \mid & \Prior(k) & \text{a competency held on entry} \\
			& \mid & R \wedge \Bound(P,m,M,\mode) & \text{a bound on part of its footprint} \\
			& \mid & R \sep R & \text{separate credit} \\
			& \mid & R \vee R & \text{a choice}
		\end{array}
		\]
		with $\, P \subseteq \mathcal{C}$, $\mode\in \{\creditm, \countm\}$,
		$m \in \mathbb{N}$, $M \in \mathbb{N}\cup \{\infty\}$, $m \le M$, and $k \in \mathcal{K}$. Let $\mathcal{R}$ denote the set of requirements. A \emph{slot} is a requirement in which no $\Prior$ occurs.
	\end{defn}

    Because $\Bound$ is conjoined to a requirement and not to a pool, a bound can sit above any composition inside a single demand and read the footprints of its parts together. We write
	\[
	\Allowance(P,m,M,\mode,R) \ \triangleq\ R \wedge \Bound(P,m,M,\mode) .
	\]
	A requirement that confines a footprint to a pool $S$ is a bound of zero on the courses outside it. For $S \subseteq \mathcal{C}$ let $\overline{S} = \{\, c \in \mathcal{C} : \neg\,(c \eqin S) \,\}$, and write
	\[
		\Draw(S) \ \triangleq\ \true \wedge \Bound(\overline{S}, 0, 0, \countm) .
	\]
	The set $\mathcal{C} \setminus S$ would not do in place of $\overline{S}$. It may contain a course equivalent to some $c \in S$, for instance a revised version of $c$, and since bounds count courses up to $\eqrel$, a bound of zero on it would exclude $c$ as well.
	We also write
	\[
	\Gather(S,m,M,\mode) \ \triangleq\ \Allowance\big(S,m,M,\mode,\Draw(S)\big) .
	\]

	\begin{defn}
		\label{def:pool} The \emph{pool} of a requirement is the set of courses from which it may draw:
		\begin{align*}
			\pool(\true) &{}= \mathcal{C} \\
			\pool(\Prior(k)) &= \emptyset \\
			\pool(R \wedge \Bound(P,m,M,\mode)) &{}=
			\begin{cases}
				\pool(R) \cap \overline{P} & \text{if } M = 0 \wedge \mode = \countm, \\
				\pool(R) & \text{otherwise}
			\end{cases} \\
			\pool(R_{1} \sep R_{2}) &= \pool(R_{1}) \cup \pool(R_{2}) \\
			\pool(R_{1} \vee R_{2}) &= \pool(R_{1}) \cup \pool(R_{2}).
		\end{align*}
	\end{defn}

	\begin{defn}
		\label{def:sat} The relation $T, B, W \models R$, defined for a footprint $W \subseteq \credited{T}$ of the record, means that the requirement $R$ is met against record $T$ and background $B$, using the credited enrollments in $W$.
		\begin{align*}
			T,B,W & {}\models \true & & \text{for every } W \\[2pt]
T, B, W & \models \Prior(k) & & \iff k \in B \ \wedge\ W = \emptyset \\[2pt]
			T, B, W & {}\models R \wedge \Bound(P,m,M,\mode) & & {}\iff T,B,W \models R \ \wedge\ m \le \Gamma_{\mode}(W{\dres}P) \le M \\[2pt]
			T, B, W & \models R_{1} \sep R_{2} & & \iff \exists W_{1}, W_{2}.\ W = W_{1} \cup W_{2} \ \wedge\ W_{1} \cap W_{2} = \emptyset \\
			& & & \qquad \wedge\ T,B,W_{1} \models R_{1} \ \wedge\ T,B,W_{2} \models R_{2} \\[2pt]
			T, B, W & \models R_{1} \vee R_{2} & & \iff T,B,W \models R_{1} \vee T,B,W \models R_{2}.
		\end{align*}
		We write $T,B \models R$ when such a $W$ exists. The clauses for $\wedge$, $\vee$ and $\sep$ are the standard ones of Boolean BI (Section~\ref{sec:resource-model}).
	\end{defn}

	A count of zero on $P$ leaves no course of $P$ in the footprint, so those courses leave the pool. A credit bound of zero does not remove them, since $P$ may hold zero-credit courses. Because $\overline{S}$ is closed under $\eqrel$, the two definitions give
	\[
		\pool(\Draw(S)) = \{\, c \in \mathcal{C} : c \eqin S \,\}, \qquad T,B,W \models \Draw(S) \iff \courses(W) \eqsub S .
	\]

	Let $\mathbf{1} \triangleq \Draw(\emptyset)$ denote the requirement satisfied only by the empty footprint. For any finite family of requirements $\{ R_{j} \}_{j\in J}$, write $\bigsep_{j\in J}R_{j}$ for their separating composition, with $\bigsep_{j\in\emptyset}R_{j}=\mathbf{1}$ and, for $J$ in some fixed order with last element $j_{0}$, $\bigsep_{j\in J}R_{j} = \big(\bigsep_{j\in J\setminus\{j_{0}\}}R_{j}\big) \sep R_{j_{0}}$.

	$\Bound$ is not itself a requirement, and occurs only as a conjunct of one. The requirement $\true \wedge \Bound(P,m,M,\mode)$ says nothing about courses outside $P$, so it accepts courses unrelated to any demand. We therefore write every demand on credit over $\Draw$, which confines the footprint to a pool.

	Each clause of Definition~\ref{def:sat} reads the record only through the courses of the footprint, and hence a requirement needs no course outside its footprint. If $T,B,W \models R$, let $T'$ hold one enrollment for each course of $W$, in term $0$ and with the grade it has in $W$. Then $T',B,T' \models R$. The background is read only through $\Prior(k)$, which does not read the record, so a competency earned in the program does not meet it.

		\begin{lem}
			\label{lem:poolsound} If $T,B,W \models R$ then $\courses(W) \eqsub \pool(R)$.
		\end{lem}

		\begin{proof}
			We do induction on the structure of $R$. For $\true$ the pool is $\mathcal{C}$. For a bound $R_{1} \wedge \Bound(P,m,M,\mode)$, the footprint satisfies $R_{1}$, so $\courses(W) \eqsub \pool(R_{1})$, which is the pool of the whole term unless $M = 0$ and $\mode = \countm$. In that case $W{\dres}P = \emptyset$, so no course of $W$ lies in $P$ up to $\eqrel$, and $\courses(W) \eqsub \pool(R)$. For $\Prior(k)$ the footprint is empty. For $R_{1} \sep R_{2}$ the footprint splits as $W_{1} \uplus W_{2}$ with $\courses(W_{i}) \eqsub \pool(R_{i}) \subseteq \pool(R)$ for each $i$, and for $R_{1} \vee R_{2}$ the witnessed branch gives $\courses(W) \eqsub \pool(R_{i}) \subseteq \pool(R)$.
		\end{proof}

	Some common requirement patterns are:
	\begin{align*}
		\mathsf{Exactly}(m,S) & \triangleq \Gather(S, m, m, \creditm) \\
		\mathsf{AtLeast}(m,S) & \triangleq \Gather(S, m, \infty, \creditm) \\
		\mathsf{NCourses}(n,S) & \triangleq \Gather(S, n, \infty, \countm) \\
		\mathsf{Mandatory}(S) & \triangleq \Gather(S, |S|, |S|, \countm) \\
		\mathsf{Waivable}(m,S,k,P) & \triangleq \mathsf{Exactly}(m,S) \ \vee\ \big(\Prior(k) \sep \mathsf{Exactly}(m,P)\big).
	\end{align*}

    A footprint of cardinality $|S|$ drawn from $S$ holds one course from the $\eqrel$-class of each member of $S$, so $\mathsf{Mandatory}(S)$ compels every course of $S$ up to $\eqrel$. $\mathsf{Mandatory}(S)$ can be satisfied only if $S$ is conflict-free, and because it bounds a count it can compel a zero-credit course, which no credit bound can.

	\begin{exa}
		\label{exa:zerocredit} IIT Palakkad M.Tech.\ R2.2.4~\cite{iitpkd-mtech} allows a program to make an internship compulsory as a zero-credit pass/fail course.
	\end{exa}

    The pattern $\mathsf{Waivable}$ describes a waiver, which is opened by a competency held on entry and shifts the credit requirement from one pool to another without changing the total. A separating composition of $n$ such requirements accommodates a waiver for each of $n$ courses, where an enumeration would need $2^n$ variants.

	\subsubsection{The resource model}
	\label{sec:resource-model}

    Definition~\ref{def:sat} uses the clauses of the Kripke resource semantics of BI, the logic of bunched implications~\cite{ohearn1999}. We put no order on footprints, so the additive connectives are classical and requirements form a fragment of Boolean BI. For a record $T$, footprints are combined using the partial operation $W_{1} \bullet W_{2} = W_{1} \cup W_{2}$, which is defined exactly when the two footprints are disjoint and their union is conflict-free. The empty footprint $\emptyset$ is the unit of this operation. Since the operation is commutative, associative wherever defined, and cancellative, the footprints of $T$ form a partial commutative monoid, as in separation logic~\cite{pym2004,calcagno2007}. The sets of footprints of $T$ then form a Boolean BI algebra~\cite{calcagno2007}, in which a requirement denotes, for a given $B$, the set of footprints that satisfy it. Hence every law of Boolean BI holds for requirements, and we prove only what depends on the atoms, on the record and on refinement.

    The multiplicative conjunction $\sep$ and the additive disjunction $\vee$ occur without restriction. Additive conjunction occurs only with an atom, in $R \wedge \Bound(P,m,M,\mode)$ and in $\Prior(k)$, which is the unit $\mathbf{1}$ conjoined with a pure atom on the background. There is no negation, implication or magic wand. $\Bound$ is not pure, since its truth depends on the footprint, so for a bound $\beta$, $(R_{1} \wedge \beta) \sep R_{2}$ and $(R_{1} \sep R_{2}) \wedge \beta$ differ in general. The first evaluates $\beta$ at the footprint of $R_{1}$ alone, the second at the whole footprint. Atoms that bound the size of the resource are known from other spatial logics. Demri et al.~\cite{demri2020} define the formula $\mathsf{size} \ge n$ in separation logic from negation and $\sep$, and the sheaves logic of Dal Zilio et al.~\cite{dalzilio2004} states Presburger constraints on the multiplicities of elements in nested multisets.

	\subsubsection{Entailment, equivalence and transfer of satisfaction}

	\begin{defn}
		\label{def:entail} For $R, R' \in \mathcal{R}$, write $R \models R'$ when for every $T$, $B$ and footprint $W$ with $T,B,W \models R$ there is a $W' \subseteq W$ with $T,B,W' \models R'$.
	\end{defn}

	Since every subset of a footprint is a footprint, such a $W'$ exists exactly when $T,B,W \models R' \sep \true$. Hence $R \models R'$ is the entailment of $R' \sep \true$ from $R$ in the Boolean BI algebras of footprints. In separation logic $R' \sep \true$ is the strongest intuitionistic assertion weaker than $R'$~\cite{reynolds2002}.

	\begin{defn}
		\label{def:equiv} For $R, R' \in \mathcal{R}$, write $R \equiv R'$ when for every $T$, $B$ and every footprint $W$ of $T$,
		\[
		T,B,W \models R \quad \text{if and only if} \quad T,B,W \models R' .
		\]
	\end{defn}

	Definition~\ref{def:equiv} is logical equivalence in these algebras. Taking $W' = W$ shows that requirements that are equivalent entail each other. The converse fails. For any non-empty $S$, $\mathsf{AtLeast}(0,S)$ and $\mathbf{1}$ entail each other, since $\emptyset$ satisfies both and is a subset of every footprint, but they are not equivalent, because the first is satisfied by every footprint drawn from $S$ and the second only by $\emptyset$.
	The following are standard laws of separating conjunction~\cite{reynolds2002}.

	\begin{lem}
		\label{lem:seplaws} For all requirements $R_{1}, R_{2}, R_{3} \in \mathcal{R}$,
		\begin{enumerate}[label=(\alph{*}), itemsep=0pt]
			\item $R_{1} \sep R_{2} \equiv R_{2} \sep R_{1}$

			\item $(R_{1} \sep R_{2}) \sep R_{3} \equiv R_{1} \sep (R_{2} \sep R_{3}
			)$

			\item $R_{1} \sep \mathbf{1} \equiv R_{1}$

			\item $R_{1} \sep R_{2} \models R_{1}$

			\item If $R_{1} \equiv R_{1}'$ then $R_{1} \sep R_{2} \equiv R_{1}' \sep R_{2}$.
		\end{enumerate}
	\end{lem}

	\begin{proof}
		Fix $T$ and $B$. The footprints of $T$ form a cancellative partial commutative monoid (Section~\ref{sec:resource-model}), so the sets of footprints, ordered by inclusion, form an ordered commutative monoid under $\sep$ with unit $\{\emptyset\}$~\cite[Definition~2]{calcagno2007}. The set of footprints that satisfy $\mathbf{1}$ is $\{\emptyset\}$. This gives (a), (b), (c) and (e). For (d), every footprint that satisfies $R_{2}$ satisfies $\true$, so by monotonicity every footprint that satisfies $R_{1} \sep R_{2}$ satisfies $R_{1} \sep \true$.
	\end{proof}

	\begin{cor}
		\label{cor:regroup} For a finite index set $J$ and families $\{X_{j}\}_{j \in J}$ and $\{Y_{j}\}_{j \in J}$ of requirements,
		\[
		\bigsep_{j \in J}(X_{j} \sep Y_{j}) \ \equiv\
		\Big(\bigsep_{j
			\in J}X_{j}\Big) \sep \Big(\bigsep_{j \in J}Y_{j}\Big).
		\]
	\end{cor}

	\begin{proof}
		By Lemma~\ref{lem:seplaws}(a), (b), (c) and (e), $\sep$ is a commutative monoid operation up to $\equiv$ with unit $\mathbf{1}$, and a finite product in a commutative monoid may be reordered and regrouped.
	\end{proof}

	Any order of $J$ gives an equivalent requirement, by Lemma~\ref{lem:seplaws}(a), (b) and (e).

	\begin{lem}
		\label{lem:lift} Let $T$ and $T'$ be records, $W$ a footprint of $T$ and $\varphi$ a choice of equivalents for $W$ in $T'$. Then
		\begin{enumerate}[label=(\alph{*}), itemsep=0pt]
			\item $\varphi$ is injective, $W{\uparrow}_{\varphi}T'$ is a footprint of $T'$, and $\courses(W{\uparrow}_{\varphi}T') = \varphi(\courses(W))$;

			\item $(W{\dres}S){\uparrow}_{\varphi}T' = (W{\uparrow}_{\varphi}T'){\dres}S$ and $\Gamma_{\mode}\big((W{\uparrow}_{\varphi}T'){\dres}S\big) = \Gamma_{\mode}(W{\dres}S)$, for every $S \subseteq \mathcal{C}$ and $\mode\in \{\creditm,\countm\}$;

			\item for $W_{1}, W_{2} \subseteq W$, $(W_{1} \cup W_{2}){\uparrow}_{\varphi}T' = W_{1}{\uparrow}_{\varphi}T' \cup W_{2}{\uparrow}_{\varphi}T'$, and $W_{1}{\uparrow}_{\varphi}T' \cap W_{2}{\uparrow}_{\varphi}T' = \emptyset$ whenever $W_{1} \cap W_{2} = \emptyset$.
		\end{enumerate}
	\end{lem}

	\begin{proof}
		(a) If $\varphi(c_{1}) = \varphi(c_{2})$ then $\eqrel(c_{1},c_{2})$, hence $\simrel(c_{1},c_{2})$ by Assumption~\ref{asm:coherence}(a), and $c_{1} = c_{2}$ because $\courses(W)$ is conflict-free. Each $\varphi(c)$ lies in $\passed(T')$, so $\best(\varphi(c),T')$ is defined and lies in $\credited{T'}$, and its course is $\varphi(c)$. Hence $W{\uparrow}_{\varphi}T' \subseteq \credited{T'}$ and $\courses(W{\uparrow}_{\varphi}T') = \varphi(\courses(W))$. If $\simrel(\varphi(c_{1}),\varphi(c_{2}))$, then $\simrel(c_{1},c_{2})$, because $\simrel$ is symmetric and closed under $\eqrel$ by Assumption~\ref{asm:coherence}(b), so $c_{1} = c_{2}$. So $\courses(W{\uparrow}_{\varphi}T')$ is conflict-free, and $W{\uparrow}_{\varphi}T'$ is a footprint of $T'$.

		(b) Both $\credited{T}$ and $\credited{T'}$ hold at most one enrollment for each course, and $\varphi$ is injective. The map $e \mapsto \best(\varphi(\course(e)),T')$ is therefore a bijection from $W$ onto $W{\uparrow}_{\varphi}T'$ that sends each enrollment to an enrollment of an equivalent course. Restriction tests the course of an enrollment up to $\eqrel$ (Definition~\ref{def:restrict}), so it commutes with the lifting, and the bijection maps $W{\dres}S$ onto $(W{\uparrow}_{\varphi}T'){\dres}S$. $\Gamma_{\countm}$ is preserved by any bijection, and $\Gamma_{\creditm}$ is constant on $\eqrel$-classes by Assumption~\ref{asm:coherence}(c).

		(c) The first claim holds because $\courses(W_{1} \cup W_{2}) = \courses(W_{1}) \cup \courses(W_{2})$ and the lifting is defined course by course. For the second, $W_{1}$ and $W_{2}$ are disjoint subsets of $W$, which holds one enrollment per course, so their course sets are disjoint. So are the images of these sets under $\varphi$, which is injective, and $\credited{T'}$ holds one enrollment per course.
	\end{proof}

	\begin{thm}
		\label{lem:transfer} Let $T$ and $T'$ be records with $\passed(T) \eqsub \passed(T')$, and let $B \subseteq B'$. Let $W$ be a footprint of $T$. Then, for every choice of equivalents $\varphi$ for $W$ in $T'$, $T,B,W \models R$ implies $T',B',W{\uparrow}_{\varphi}T' \models R$ for every requirement $R$. In particular, $T,B \models R$ implies $T',B' \models R$.
	\end{thm}

	\begin{proof}
		Let $\varphi$ be a choice of equivalents for $W$ in $T'$. By Lemma~\ref{lem:lift}(a), $W{\uparrow}_{\varphi}T'$ is a footprint of $T'$ whose courses are equivalent to those of $W$.

		We do induction on the structure of $R$, for every footprint $W$ of $T$ and every choice of equivalents $\varphi$ for it. For $\true$ there is nothing to show. For $\Prior(k)$, $W = W{\uparrow}_{\varphi}T' = \emptyset$ and $k \in B \subseteq B'$. For $R_{1} \wedge \Bound(P,m,M,\mode)$, the induction hypothesis applies to $R_{1}$, and $\Gamma_{\mode}((W{\uparrow}_{\varphi}T'){\dres}P) = \Gamma_{\mode}(W{\dres}P)$ by Lemma~\ref{lem:lift}(b). For $R_{1} \sep R_{2}$, a split $W = W_{1} \uplus W_{2}$ gives the split $W{\uparrow}_{\varphi}T' = W_{1}{\uparrow}_{\varphi}T' \uplus W_{2}{\uparrow}_{\varphi}T'$ by Lemma~\ref{lem:lift}(c), and the induction hypothesis applies to each part, with $\varphi$ restricted to the courses of that part. For $R_{1} \vee R_{2}$, it applies to the branch that $W$ satisfies. The last claim follows because a choice of equivalents exists, since every course of $W$ lies in $\passed(T)$ and so has an equivalent in $\passed(T')$.
	\end{proof}

	\begin{cor}
		\label{thm:upward} Let $T \subseteq T'$ and $B \subseteq B'$. If $T,B,W \models R$ then $T',B',W{\uparrow}T' \models R$. In particular $T,B \models R$ implies $T',B' \models R$.
	\end{cor}

	\begin{proof}
		Apply Theorem~\ref{lem:transfer} with the identity as the choice of equivalents. Every course passed in $T$ is passed in $T'$, because $T \subseteq T'$, and the lifting along the identity is $W{\uparrow}T'$.
	\end{proof}

    At a fixed record, satisfaction need not be preserved when the footprint grows, as $\mathsf{Exactly}(m,S)$ shows. It is preserved when the record grows, because the lifting $W{\uparrow}T'$ of Corollary~\ref{thm:upward} has the same courses as $W$. This differs from the intuitionistic interpretation of separation logic~\cite{ishtiaq2001}, where an assertion that holds of a heap still holds when the heap itself grows.

	\subsubsection{Refinement}

	\begin{defn}
		\label{def:requirement_refine} Let $R'$ and $R$ be requirements. The relation $R' \sqsubseteq R$, read as \emph{$R'$ refines $R$}, is defined by recursion on the structure of $R$.

		\begin{description}
			\item[$R = \true$.] Then $R' \sqsubseteq R$ for every $R'$.

			\item[$R = \Prior(k)$.] Then $R' \sqsubseteq R$ only for $R' = \Prior(k)$.

			\item[$R = R_{1} \wedge \Bound(P,m,M,\mode)$.] Then $R' \sqsubseteq R$ when either of the following two clauses applies.
			\begin{enumerate}[label=(\alph{*}), itemsep=0pt, topsep=2pt]
				\item \emph{Matching clause:} $R' = R'_{1} \wedge \Bound(P',m',M',\mode)$ with $R'_{1} \sqsubseteq R_{1}$, $m' \ge m$, $M' \le M$ and, for every $c \eqin \pool(R'_{1})$, $c \eqin P'$ implies $c \eqin P$ if $m > 0$, and $c \eqin P$ implies $c \eqin P'$ if $M < \infty$.
				\item \emph{Vacuous clause:} $m = 0$, $R' \sqsubseteq R_{1}$, and either $M = \infty$ or no $c \eqin \pool(R')$ has $c \eqin P$.
			\end{enumerate}

			\item[$R = R_{1} \sep R_{2}$.] Then $R' \sqsubseteq R$ when
			$R' = R'_{1} \sep R'_{2}$ with $R'_{1} \sqsubseteq R_{1}$ and
			$R'_{2} \sqsubseteq R_{2}$.

			\item[$R = R_{1} \vee R_{2}$.] Then $R' \sqsubseteq R$ when either of the following two clauses applies.
			\begin{enumerate}[label=(\alph{*}), itemsep=0pt, topsep=2pt]
				\item \emph{Component-wise clause:} $R' = R'_{1} \vee R'_{2}$ with $R'_{1} \sqsubseteq R_{1}$ and $R'_{2} \sqsubseteq R_{2}$.
				\item \emph{Branch clause:} $R' \sqsubseteq R_{1}$ or $R' \sqsubseteq R_{2}$.
			\end{enumerate}
		\end{description}
	\end{defn}

	Refinement is defined on the syntax of requirements and is therefore decided by recursion on their structure, whereas the semantic relation, that every footprint satisfying $R'$ satisfies $R$, quantifies over records, backgrounds and footprints. When the check fails it fails at a particular clause, so the author of a curriculum learns which bound or pool is at odds with the regulation. The definition depends only on pools, bounds and $\eqrel$, so a refinement that has been checked once stays valid when the catalog is revised, as long as the pools it names and $\eqrel$ on them are unchanged and the refining requirement uses $\true$ only within $\Draw$. A bare $\true$ has the whole catalog as its pool, so it may cease to refine a $\Draw$ when a course is added.

	In the matching clause a lower bound may be read over fewer courses than in the regulation, and an upper bound over more. For example, a limit of 6 credits on online and transfer courses together refines a limit of 6 credits on online courses.

	The $\sep$ clause matches components by position, so some sound refinements fall outside Definition~\ref{def:requirement_refine}. $R_{2} \sep R_{1}$ refines $R_{1} \sep R_{2}$ only if each component refines the other, although the two requirements accept the same footprints. For the same reason, $R$ does not refine $R \sep \mathbf{1}$. Two bounds on one requirement also read the same footprint and can be conjoined in either order without changing what Definition~\ref{def:sat} accepts, yet the matching clause always compares the outermost bound of $R'$ with the outermost bound of $R$, and only the vacuous clause passes over a bound. A curriculum therefore has to follow the shape of its regulation, with its conjuncts in the regulation's order and the regulation's bounds outermost.

			\begin{lem}
			\label{lem:refpreorder} For all requirements $R$, $R'$ and $R''$:
			\begin{enumerate}[label=(\alph{*}), itemsep=0pt]
				\item if $R' \sqsubseteq R$ then $\pool(R') \eqsub \pool(R)$;
				\item $R \sqsubseteq R$;
				\item if $R'' \sqsubseteq R'$ and $R' \sqsubseteq R$ then $R'' \sqsubseteq R$;
				\item $R' \sqsubseteq \Draw(S)$ if and only if $\pool(R') \eqsub S$.
			\end{enumerate}
		\end{lem}

		\begin{proof}
			(a) We do induction on the derivation of $R' \sqsubseteq R$. For $R = \true$, $\pool(R) = \mathcal{C}$. For the matching clause, $\pool(R') \subseteq \pool(R'_{1}) \eqsub \pool(R_{1})$ by the induction hypothesis. This settles the case unless $R = R_{1} \wedge \Bound(P,0,0,\countm)$. Then $m' = M' = 0$, so no course of $\pool(R')$ lies in $P'$ up to $\eqrel$. None lies in $P$ either, since $M < \infty$ and so every course of $\pool(R'_{1})$ in $P$ is in $P'$ up to $\eqrel$. Hence $\pool(R') \eqsub \pool(R)$. For the vacuous clause, $\pool(R') \eqsub \pool(R_{1})$ by the induction hypothesis. If $M = \infty$ then $\pool(R) = \pool(R_{1})$, and otherwise no course of $\pool(R')$ lies in $P$ up to $\eqrel$, so $\pool(R') \eqsub \pool(R)$. For $\Prior$ both pools are empty. For $\sep$ and the component-wise clause of $\vee$, $\pool(R') = \pool(R'_{1}) \cup \pool(R'_{2}) \eqsub \pool(R_{1}) \cup \pool(R_{2}) = \pool(R)$, since $\pool(R'_{i}) \eqsub \pool(R_{i})$ by the induction hypothesis. For the branch clause of $\vee$, $\pool(R') \eqsub \pool(R_{i}) \subseteq \pool(R)$ by the induction hypothesis.

			(b) We do induction on $R$. For $\true$ the clause admits every requirement. For $R_{1} \wedge \Bound(P,m,M,\mode)$ take $R'_{1} = R_{1}$, which refines $R_{1}$ by the induction hypothesis, and the same bound. The remaining conditions of the matching clause are then immediate. For $\Prior(k)$ the clause admits $\Prior(k)$ itself. For $\sep$ and $\vee$ the induction hypothesis on the immediate sub-terms gives the component-wise clause.

			(c) We do induction on $R$. For $R = \true$ the clause admits $R''$. Let $R = R_{1} \wedge \Bound(P,m,M,\mode)$. If $R' \sqsubseteq R$ by the vacuous clause, then $m = 0$ and $R'' \sqsubseteq R' \sqsubseteq R_{1}$, so $R'' \sqsubseteq R_{1}$ by the induction hypothesis. If $M < \infty$, no course of $\pool(R')$ lies in $P$ up to $\eqrel$, and by (a) none of $\pool(R'')$ does. The vacuous clause gives $R'' \sqsubseteq R$. If $R' = R'_{1} \wedge \Bound(P',m',M',\mode)$ by the matching clause and $R'' \sqsubseteq R'$ by the vacuous clause, then $m \le m' = 0$ and $R'' \sqsubseteq R'_{1} \sqsubseteq R_{1}$, so $R'' \sqsubseteq R_{1}$ by the induction hypothesis. If $M < \infty$, then $M' < \infty$, so no course of $\pool(R'')$ lies in $P'$ up to $\eqrel$. By (a) these courses lie in $\pool(R'_{1})$ up to $\eqrel$, where every course in $P$ is in $P'$, so none lies in $P$. The vacuous clause gives $R'' \sqsubseteq R$. For $R = R_{1} \wedge \Bound(P,m,M,\mode)$ in the remaining case both derivations use the matching clause, so $R' = R'_{1} \wedge \Bound(P',m',M',\mode)$ and $R'' = R''_{1} \wedge \Bound(P'',m'',M'',\mode)$ with $R''_{1} \sqsubseteq R'_{1} \sqsubseteq R_{1}$, $m'' \ge m' \ge m$ and $M'' \le M' \le M$. The induction hypothesis gives $R''_{1} \sqsubseteq R_{1}$. Let $c \eqin \pool(R''_{1})$. By (a), $c \eqin \pool(R'_{1})$. If $m > 0$ then $m' > 0$, so $c \eqin P''$ gives $c \eqin P'$ and then $c \eqin P$. If $M < \infty$ then $M' < \infty$, so $c \eqin P$ gives $c \eqin P'$ and then $c \eqin P''$. For $\Prior$ all three coincide. For $\sep$ both derivations are component-wise and the induction hypothesis applies to each component. For $R = R_{1} \vee R_{2}$, if $R' \sqsubseteq R_{i}$ for some $i$, then $R'' \sqsubseteq R_{i}$ by the induction hypothesis and the branch clause gives $R'' \sqsubseteq R$; otherwise $R' = R'_{1} \vee R'_{2}$ with $R'_{i} \sqsubseteq R_{i}$, and either $R'' \sqsubseteq R'_{i}$ for some $i$, whence $R'' \sqsubseteq R_{i}$ by the induction hypothesis and $R'' \sqsubseteq R$ by the branch clause, or $R''$ is component-wise below $R'$ and the induction hypothesis applies to each component.

			(d) If $R' \sqsubseteq \Draw(S)$, then $\pool(R') \eqsub \pool(\Draw(S)) \eqsub S$ by (a). Conversely, if $\pool(R') \eqsub S$, then no course of $\pool(R')$ lies in $\overline{S}$ up to $\eqrel$, and $R' \sqsubseteq \true$, so the vacuous clause gives $R' \sqsubseteq \Draw(S)$.
		\end{proof}

	\begin{thm}
		\label{thm:refine} Let $R'$ and $R$ be requirements. If $R' \sqsubseteq R$ then every footprint satisfying $R'$ satisfies $R$.
	\end{thm}

	\begin{proof}
		Fix $T$ and $B$. We show that $T,B,W \models R'$ implies $T,B,W \models R$ for every footprint $W$, by induction on the derivation of $R' \sqsubseteq R$, following the clauses of Definition~\ref{def:requirement_refine}.

		Every footprint satisfies $\true$. If $R = R_{1} \wedge \Bound(P,0,M,\mode)$ and $R' \sqsubseteq R$ by the vacuous clause, then $T,B,W \models R_{1}$ by the induction hypothesis. By Lemma~\ref{lem:poolsound}, $\courses(W) \eqsub \pool(R')$, so if $M < \infty$ no course of $W$ lies in $P$ up to $\eqrel$ and $\Gamma_{\mode}(W{\dres}P) = 0 \le M$.

		For $R = R_{1} \wedge \Bound(P,m,M,\mode)$ in the remaining case the matching clause gives $R' = R'_{1} \wedge \Bound(P',m',M',\mode)$ with $R'_{1} \sqsubseteq R_{1}$, $m' \ge m$ and $M' \le M$. Then $T,B,W \models R'_{1}$, so $T,B,W \models R_{1}$ by the induction hypothesis, and $m' \le \Gamma_{\mode}(W{\dres}P') \le M'$. By Lemma~\ref{lem:poolsound}, $\course(e) \eqin \pool(R'_{1})$ for every $e \in W$. If $m > 0$, the clause gives $W{\dres}P' \subseteq W{\dres}P$, so $m \le m' \le \Gamma_{\mode}(W{\dres}P') \le \Gamma_{\mode}(W{\dres}P)$. If $M < \infty$, it gives $W{\dres}P \subseteq W{\dres}P'$, so $\Gamma_{\mode}(W{\dres}P) \le \Gamma_{\mode}(W{\dres}P') \le M' \le M$. A bound $m = 0$ or $M = \infty$ holds of every footprint.

		For $R = \Prior(k)$ we have $R' = R$.

		For $R = R_{1} \sep R_{2}$ we have $R' = R'_{1} \sep R'_{2}$ with $R'_{i} \sqsubseteq R_{i}$, and the induction hypothesis applies to each part of the split $W = W_{1} \uplus W_{2}$ that witnesses $R'$. For $R = R_{1} \vee R_{2}$, either $W$ satisfies some $R'_{i}$ with $R'_{i} \sqsubseteq R_{i}$, under the component-wise clause, or $R' \sqsubseteq R_{i}$ for some $i$, under the branch clause. In both cases the induction hypothesis gives $T,B,W \models R_{i}$, and hence $T,B,W \models R$.
	\end{proof}

	In Theorem~\ref{thm:refine} the same footprint satisfies both requirements, whereas entailment asks only for a subset of it, so refinement implies entailment. The converses of the theorem and of this implication both fail. The requirements $R$ and $R \sep \mathbf{1}$ are satisfied by the same footprints, so each entails the other, while, as noted after Definition~\ref{def:requirement_refine}, $R$ does not refine $R \sep \mathbf{1}$.

	Refinement is sound but does not preserve satisfiability. Any requirement with an empty pool refines $\Draw(S)$, so a curriculum may refine a slot into a demand that no record meets.

	\subsection{Achievements and prerequisites}
	\label{sec:ach}

	A prerequisite names a course, which the student need only have attended, or a competency. Both are achievements, which are read from the record and the background and never consumed.

	\begin{defn}
		\label{def:dem} $\dem : \mathcal{K} \rightharpoonup \mathcal{R}$ is a partial map that gives a slot for each competency that can be earned through coursework. A record $T$ \emph{earns} a competency $k$, written $\earned(k,T)$, when $\dem(k)$ is defined and $T,B,W \models \dem(k)$ for some footprint $W$ of $T$. A slot contains no $\Prior$, so this does not depend on $B$. We call $\dem(k)$ the \emph{demonstration} of $k$.
	\end{defn}

	A competency is demonstrated by a footprint and not by $\credited{T}$, so the work that establishes a competency is conflict-free. By Assumption~\ref{asm:coherence}(a), it holds at most one course from each $\eqrel$-class. The footprint that earns a competency is read and not spent, so it may share enrollments with a footprint that satisfies a requirement and with one that demonstrates another competency. Since a demonstration is a slot, a competency may ask for a bound within a bound and may offer alternatives through $\vee$.

	\begin{defn}
		\label{def:ach} Let $\mathcal{A}= \mathcal{C}\uplus \mathcal{K}$ be the set of \emph{achievements}, and extend $\eqrel$ to $\mathcal{A}$ as the identity on $\mathcal{K}$, so that $\eqin$ and $\eqsub$ are defined over $\mathcal{A}$. The \emph{achievement set} with record $T$ and background $B$ is
		\[
		\Ach(T,B) = B \ \cup\ \satset(T) \ \cup\ \{\, k \in \mathcal{K} : \earned(k,T) \}.
		\]
	\end{defn}

	\begin{lem}
		\label{lem:achmono} Let $T, T'$ be records with $\satset(T) \eqsub \satset(T')$ and $\passed(T) \eqsub \passed(T')$, and let $B \subseteq B'$. Then $\Ach(T,B) \eqsub \Ach(T',B')$. If the two inclusions hold with $\subseteq$, so does the conclusion. The two inclusions hold with $\subseteq$ whenever $T \subseteq T'$.
	\end{lem}

	\begin{proof}
		Take the three components of Definition~\ref{def:ach} in turn. The inclusions of the backgrounds and of the cuts $\satset$ are hypotheses.

		For the third, let $\earned(k,T)$ hold through a footprint $W$ with $T,B,W \models \dem(k)$. Theorem~\ref{lem:transfer} gives a footprint of $T'$ that satisfies $\dem(k)$, whence $\earned(k,T')$. A competency is $\eqrel$-equivalent only to itself, so the third component is included, and the conclusion is up to $\eqrel$ only through the second.

		If the hypotheses hold with $\subseteq$, the second component is included with $\subseteq$, and so is the conclusion. If $T \subseteq T'$, every $e \in T$ witnessing $c \in \satset(T)$ or $c \in \passed(T)$ lies in $T'$, so both inclusions hold with $\subseteq$.
	\end{proof}

	\begin{defn}
		\label{def:preq} The map $\pre : \mathcal{C}\to 2^{2^{\mathcal{A}}}$ gives the prerequisites of a course in conjunctive normal form. Each element is a clause, and a clause is met by holding any one of its achievements.
	\end{defn}

    $\pre(c) = \emptyset$, the empty conjunction, means \emph{no prerequisite}. $\pre(c) = \{\emptyset\}$, a clause with no alternative, means \emph{unsatisfiable}. Naming a course in a prerequisite differs from naming a competency that the course demonstrates. The prerequisite $\pre(c) = \{\{c'\}\}$ is met once $c'$, or a course equivalent to it, has been attended, since $\Ach(T,B)$ contains $\satset(T)$. The prerequisite $\pre(c) = \{\{k
	\}\}$ with $\dem(k) = \mathsf{NCourses}(1,\{c'\})$ requires $c'$, or a course equivalent to it,
	to have been passed, unless the background already holds $k$, because a demonstration reads a footprint of $T$ and every footprint is drawn from $\credited{T}$.

	\begin{defn}
		\label{def:coreq} The map $\coreq : \mathcal{C}\to 2^{\mathcal{C}}$ gives the co-requisites of a course, which are taken with it or earlier.
	\end{defn}

\begin{exa}
		\label{exa:twoledgers} Recall the program from Section~\ref{sec:intro}, which requires 19 credits of core and allows a student to take an advanced elective only after demonstrating competence in discrete mathematics. Let $S_{\mathrm{core}}$ be the core pool, $\mathit{DS}$ the four-credit course and $k$ the competency. We have $\dem(k) = \mathsf{AtLeast}(4, \{\mathit{DS}\})$, the core demand is $\Gather(S_{\mathrm{core}}, 19, 19, \creditm)$ and the elective's prerequisite is $\{\{k\}\}$. Let $\mathit{DS} \in S_{\mathrm{core}}$, and take a student who meets the core requirement with a footprint that contains $\best(\mathit{DS},T)$. The same enrollment also demonstrates $k$, through the footprint $\{\best(\mathit{DS},T)\}$, while its credits are counted once.
	\end{exa}

	\subsection{Regulations and curricula}
	\label{sec:reg}

	\begin{defn}
		\label{def:regulation} Let $\mathcal{L}$ denote the finite set of labels, such as core, elective or project, under which a degree accounts for work. A \emph{regulation} is a map
		$\Sigma : \mathcal{L}\to \mathcal{R}$, with $\Sigma(\lambda) = \mathbf{1}$ when nothing is demanded at $\lambda$, together with a finite set $\rlist(\Sigma) \subseteq \mathcal{A}$ of achievements, its \emph{reads}. The map states the coursework of the degree.
	\end{defn}

	\begin{defn}
		\label{def:satreg} A record $T$ with background $B$ satisfies a regulation $\Sigma$ with footprint $W$, written $T,B,W \models \Sigma$, when
		\[
		T,\ B,\ W \ \models\ \bigsep_{\lambda \in \mathcal{L}}\Sigma(\lambda) \quad \text{and} \quad \rlist(\Sigma) \eqsub \Ach(T,B).
		\]
		We write $T,B \models \Sigma$ when such a $W$ exists.
	\end{defn}

	A course among the reads need only have been attended, and a competency among them may be held on entry or demonstrated. As observed after Definition~\ref{def:sat}, a requirement needs no course outside its footprint. Whatever a degree asks of the record beyond the courses it counts is therefore stated in the reads of its regulation, or follows from the prerequisites and co-requisites of its courses. By Corollary~\ref{thm:upward} and Lemma~\ref{lem:achmono}, $T,B \models \Sigma$ carries to every $T' \supseteq T$ and $B' \supseteq B$.

	\begin{exa}
		\label{exa:focus} The National University of Singapore asks its Computer Science students to complete one of ten focus areas by passing three of the area's primary courses, at least one of them at level 4000 or above, and lets a foundation course among the primaries count as one of the three~\cite{nus-cs}. With $P_{A}$ the primaries of area $A$ and $S_{4}$ the courses at level 4000 or above, the regulation has a competency $k_{F}$ among its reads, with
		\[
		\dem(k_{F}) = \bigvee\nolimits_{A} \Allowance\big(P_{A} \cap S_{4},\, 1,\, \infty,\, \countm,\ \mathsf{NCourses}(3, P_{A})\big).
		\]
		The three primaries, one of them at level 4000 or above, are read in one conflict-free footprint. A foundation course is spent at the label of the foundation and read, in the footprint that earns $k_{F}$, for the focus area, so its credits are counted once.
	\end{exa}

	A regulation may be satisfied by more than one footprint, and only the chosen footprint enters the average. We take the average over the best such choice and record the passed work outside it as surplus.

	\begin{defn}
		\label{def:cgpa} Let $\mathcal{W}(T,B,\Phi) = \{\, W : T,B,W \models \Phi \textrm { and }W \textrm{ is a footprint of }T \}$ be the collection of footprints satisfying regulation $\Phi$. For a footprint $W$ let $W_{\ell} = W{\dres}\LetterGraded$, and for a set $A$ of passed letter-graded enrollments with $\Gamma_{\creditm}(A) > 0$ let $\mu(A) = \sum_{e \in A}\Gamma_{\creditm}(\course(e)) \cdot \point(\grade(e)) \,/\, \Gamma_{\creditm}(A)$ be its credit-weighted mean grade point. An \emph{averaging rule} $\mathcal{V}$ gives, for every record $T$ and every footprint $W$ of $T$, a set $\mathcal{V}(W)$ of subsets of $W_{\ell}$. The set may depend on $T$, which the notation leaves implicit. The \emph{cumulative grade point average} under the averaging rule $\mathcal{V}$ is
		\[
		\gpa_{\mathcal{V}}(T,B,\Phi) = \max \{\, \mu(A) : W \in \mathcal{W}(T,B,\Phi),\ A \in \mathcal{V}(W),\ \Gamma_{\creditm}(A) > 0 \,\}.
		\]
		It is $0$ when no such $A$ exists. We write $\gpa(T,B,\Phi)$ for the rule $\mathcal{V}(W) = \{W_{\ell}\}$, which averages the whole footprint. The rule $\mathcal{V}$ is \emph{monotone} when, for all records $T$ and $T'$, every footprint $W$ of $T$ and every choice of equivalents $\varphi$ for $W$ in $T'$ such that $\point(\grade(\best(\varphi(c),T'))) \ge \point(\grade(\best(c,T)))$ for every letter-graded $c \in \courses(W)$, each $A \in \mathcal{V}(W)$ has $A{\uparrow}_{\varphi}T' \in \mathcal{V}(W{\uparrow}_{\varphi}T')$. The rule that averages the whole footprint is monotone, since a lifting keeps courses letter graded or pass/fail.
	\end{defn}

	The maximum ranges over a finite set, since $\mathcal{W}(T,B,\Phi)$ is a set of subsets of the finite set $\credited{T}$. For $\gpa(T,B,\Phi)$ the set over which the maximum ranges is empty exactly when $\Phi$ is unsatisfied, or is satisfied only by footprints with no letter-graded weight, and then $\gpa$ is $0$. A rule with $\mathcal{V}(W) = \emptyset$ excludes the footprint $W$, and a rule that allows fewer sets gives no higher average.

	\begin{defn}
		\label{def:surplus} Let $W^{*}(T,B,\Phi)$ be the footprint of a maximizing pair of Definition~\ref{def:cgpa}, fixed once and for all where several attain the maximum. When no set can be averaged, let it be a footprint that satisfies $\Phi$, fixed once and for all, if there is one, and the set $\credited{T}$ otherwise. The credited enrollments that the best footprint for regulation $\Phi$ leaves out are $\surplus(T,B,\Phi) = \credited
		{T}\setminus W^{*}(T,B,\Phi)$.
	\end{defn}

	Both $W^{*}$ and the surplus depend on $\mathcal{V}$, and a record that does not satisfy $\Phi$ has no surplus.

	\begin{defn}
		\label{def:reg_params} The \emph{regulation parameters} are the maximum number of terms of study $\dmax$, the per-term credit ceiling $\Lmax$, the attempt rule $\mayTake$ (Definition~\ref{def:improve}), the maximum number $\rho$ of breaks that are not counted toward the duration of the degree, the averaging rule $\mathcal{V}$, and the minimum grade average $\mathit{gpa}_{\min} \ge 0$. The parameters $\dmax$, $\Lmax$ and $\rho$ are natural numbers, and $\mathit{gpa}_{\min}$ is a rational number.
    \end{defn}
    \begin{defn}
        \label{def:qualifies} A record $T$ with background $B$ \emph{qualifies} for the award of a regulation $\Phi$, written $\qualifies(T,B,\Phi)$, when $T,B \models \Phi$ and $\gpa_{\mathcal{V}}(T,B,\Phi) \ge \mathit{gpa}_{\min}$, where $\mathcal{V}$ and $\mathit{gpa}_{\min}$ are the parameters of $\Phi$.
	\end{defn}

	When $\mathit{gpa}_{\min} > 0$ we assume, unless stated otherwise, that the averaging rule is monotone, as the results of Section~\ref{sec:planning} need. With $\mathit{gpa}_{\min} = 0$ the condition on the average always holds, as for a program of pass/fail courses, whose average is $0$.

	\begin{defn}
		\label{def:regrefine} Let $\Sigma$ and $\Sigma'$ be regulations. We say $\Sigma'$ \emph{refines} $\Sigma$, written $\Sigma' \sqsubseteq \Sigma$, if
		\[
		\Sigma'(\lambda) \sqsubseteq \Sigma(\lambda) \quad \forall \lambda \in \mathcal{L} \qquad \textrm{and} \qquad \rlist(\Sigma) \eqsub \rlist(\Sigma').
		\]
	\end{defn}

	\begin{thm}
		\label{thm:regrefine} Let $\Sigma$ and $\Sigma'$ be regulations. If $\Sigma' \sqsubseteq \Sigma$ then every footprint that satisfies $\Sigma'$ satisfies $\Sigma$. In particular, $T,B \models \Sigma'$ implies $T,B \models \Sigma$.
	\end{thm}

	\begin{proof}
		Let $W$ be a footprint of $T$ satisfying $\Sigma'$. By Definition~\ref{def:sat} applied to $\bigsep_{\lambda}\Sigma'(\lambda)$, unfolded by induction on $|\mathcal{L}|$, there is a pairwise disjoint family $\{W_{\lambda}\}_{\lambda \in \mathcal{L}}$ of footprints with $\bigcup_{\lambda} W_{\lambda} = W$
		and $T,B,W_{\lambda} \models \Sigma'(\lambda)$. Since $\Sigma'(\lambda) \sqsubseteq \Sigma(\lambda)$, Theorem~\ref{thm:refine} gives $T,B,W_{\lambda} \models \Sigma(\lambda)$ for the same $W_{\lambda}$. The family is unchanged, so $W$ itself witnesses $T,B \models \bigsep_{\lambda} \Sigma(\lambda)$. The reads of $\Sigma$ lie in those of $\Sigma'$ up to $\eqrel$, and those of $\Sigma'$ lie in $\Ach(T,B)$, so $T,B \models \Sigma$.
	\end{proof}

	\begin{defn}
		\label{def:curriculum} A \emph{curriculum} $\Phi$ of a regulation $\Sigma$ is a regulation that refines it. Each major within the degree is governed by a curriculum, which reports against the regulation's own labels and introduces no others.
	\end{defn}

	A curriculum has the parameters of the regulation it refines, except those that it states itself, which may only be stricter, so that the regulation relaxes the curriculum in the sense of Definition~\ref{def:relax}. A record that qualifies for the curriculum then qualifies for the regulation. By Theorem~\ref{thm:regrefine} every footprint that satisfies the curriculum satisfies the regulation, and the averaging rule of the regulation allows every set that the rule of the curriculum allows, so the average under the regulation is no lower, and its minimum is no higher.

	The matching clause of Definition~\ref{def:requirement_refine} requires $M' \le M$, and the ceiling of $\mathsf{AtLeast}$ is $\infty$. An $\mathsf{AtLeast}$ can therefore refine a slot only when that slot is unbounded above, unless the vacuous clause applies.

	Within these limits a curriculum may specialize its regulation in several ways. Beneath the $\Draw$ of a slot, the pool may be divided among smaller slots over more specific course pools with tighter bounds, while the slot's own bound stays in place above. A choice may be introduced only there, because a $\Draw$ is refined by any requirement over a narrower pool (Lemma~\ref{lem:refpreorder}(d)). A $\Prior$ conjunct, which consumes no credit, may be introduced there for the same reason, and the demand beneath is then open only to students who hold the competency on entry. A bound over a composition of slots may be tightened but not removed, unless it lies in a branch of a choice that the curriculum drops, or has $m = 0$ and constrains only courses that the curriculum cannot draw. The composition beneath it may be refined part by part, so a curriculum may narrow a shared limit without dividing it. Where the regulation offers a choice, a curriculum may commit to one branch, and in this way withhold a waiver that the regulation states.

	\begin{exa}
		\label{exa:running} The Bachelor of Technology regulation of the Indian Institute of Technology Palakkad, R2.5~\cite{iitpkd-btech}, accounts for work under six headings. These are an institute common core of 42 credits; a professional major of 63 credits, of which at least 15 must be Program Major Electives; 9 credits of Humanities and Social Sciences Electives; 6 of Science and Mathematics Electives, of which a stream may make at most 3 mandatory, a bound on curricula that Section~\ref{sec:div-refine} records; 15 of Open Electives, drawn from any course in the institute; and 9 of project work, of which at most one B.Tech.\ Project may be credited.

	The regulation names the major's core and its electives separately where it needs them apart, for example in R2.13 on minors and R2.15 on double majors. Both B.Tech.\ curricula of the corpus report them separately. We therefore take Program Major Core and Program Major Elective as labels, and return to the cost of that choice in Section~\ref{sec:div-spanning}. The regulation names the institute core course by course and fixes amounts for the rest. It leaves to each stream the choice of which courses form its major core and major electives, and an open elective may be any course of the institute. At the level of the regulation, therefore, those three pools are $\mathcal{C}$, and the curriculum narrows the first two.

	We write $S_{\mathit{IC}}$ for the named core courses, $S_{\mathit{HSE}}$, $S_{\mathit{SME}}$ and $S_{\mathit{PRJ}}$ for the courses offered under those headings, and $S_{\mathit{BTP}} \subseteq S_{\mathit{PRJ}}$ for the B.Tech.\ Projects among the project courses. The example states the credit headings alone. It leaves out the compulsory work that carries no credit and the limit of R2.10 on online electives. The regulation, so restricted, is
		\[
		\begin{array}{ll}
			\Sigma(\mathit{IC}) = \mathsf{Exactly}(42, S_{\mathit{IC}}) & \Sigma(\mathit{HSE}) = \mathsf{Exactly}(9, S_{\mathit{HSE}}) \\
			\Sigma(\mathit{PMC}) = \Gather(\mathcal{C}, 0, 48, \creditm) & \Sigma(\mathit{SME}) = \mathsf{Exactly}(6, S_{\mathit{SME}}) \\
			\Sigma(\mathit{PME}) = \Gather(\mathcal{C}, 15, 63, \creditm) & \Sigma(\mathit{OE}) = \mathsf{Exactly}(15, \mathcal{C}) \\
			\multicolumn{2}{l}{\Sigma(\mathit{PRJ}) = \Allowance\big(S_{\mathit{BTP}}, 0, 1, \countm,\ \mathsf{Exactly}(9, S_{\mathit{PRJ}})\big)} \\
			\multicolumn{2}{l}{\Sigma(\lambda) = \mathbf{1} \quad \text{for every other } \lambda .}
		\end{array}
		\]
		We derive both ceilings from the total of 63, read as the amount the major counts. The core can take at most 48 credits, which is what remains once the elective floor of 15 is met, and the electives at most 63. Each ceiling is the strongest demand that R2.5 implies on its label alone, and no requirement of $\Sigma$ states the total, which spans the two labels. While both pools are $\mathcal{C}$, any course may be drawn at either label, and the floor of 15 demands only 15 further credits of any courses. It singles out electives once a curriculum has narrowed the pools. Because the named core courses weigh exactly 42 credits, $\Sigma(\mathit{IC})$ compels every one of them, up to $\eqrel$, provided each carries positive credit. The stated figures sum to 144, the minimum that R2.3 sets for the degree.

		The plans of the Computer Science and Engineering curriculum~\cite{iitpkd-btechcse} place fifteen courses weighing 44 credits, $S_{\mathit{PMC}}$, in the Program Major Core. The curriculum has an elective pool $S_{\mathit{PME}}$, reports 19 credits of major electives, makes no Science and Mathematics Elective mandatory, and is
		\[
		\Phi(\mathit{PMC}) = \mathsf{Exactly}(44, S_{\mathit{PMC}}), \qquad
		\Phi(\mathit{PME}) = \Gather(S_{\mathit{PME}}, 19, 63, \creditm),
		\]
		with $\Phi(\lambda) = \Sigma(\lambda)$ at every other label. The document states every heading as a figure, and a note makes that of Program Major Elective a floor, since elective courses carry varied credits and a student need only reach 19 credits in total. Both plans reach 19 with six three-credit electives and a seventh of one credit.

		We check $\Phi \sqsubseteq \Sigma$ clause by clause. At $\mathit{PMC}$ the pool narrows from $\mathcal{C}$ to the fifteen named courses, the $\Draw$ beneath narrows with it, the floor rises from 0 to 44 and the ceiling falls from 48 to 44. The pool condition on the bounds holds because the bound and the $\Draw$ share their pool. At $\mathit{PME}$ the pool narrows to the stream's electives, the floor rises from 15 to 19 and the ceiling stays at 63. Every other label refines itself, by Lemma~\ref{lem:refpreorder}(b), and the condition on the reads holds because $\Sigma$ has no reads. The curriculum fixes a split that the regulation left to the stream, and at its minimum the curriculum's major weighs $63$ credits.
	\end{exa}

\section{Planning and progression}
	\label{sec:planning}
	
	For a calendar term $u \in \mathbb{N}$, let $\offered(u) \subseteq \mathcal{C}$ denote the set of courses offered in that term.

	\begin{defn}
		\label{def:admission} The \emph{admission term} $\adm \in \mathbb{N}$ of a student is the calendar term just before the first one in which the student can register, so registration is open to the student from term $\adm + 1$ on.
	\end{defn}

	Let $\mathit{Regular} \subseteq \mathbb{N}$ be the set of calendar terms that are regular semesters, which we take to be infinite. A calendar term outside it, such as the summer vacation, does not count toward the duration of a program. A term is \emph{regular} when it lies in $\mathit{Regular}$.
	
	\subsection{Eligibility and registration}
	
	\begin{defn}
		\label{def:eligible} A course $c \in \mathcal{C}$ is \emph{eligible} against an achievement set $A \subseteq \mathcal{A}$ when
		\[
		\eligible(c,A) \iff \forall D \in \pre(c).\ \exists a \in D.\ a \eqin A.
		\]
	\end{defn}
	
	Eligibility is monotone in the achievement set, since enlarging $A$ preserves $a \eqin A$ for each clause. We write $\eligible(c,T,B)$ for $\eligible(c,\Ach(T,B))$.
	
	\begin{defn}
		\label{def:improve} An \emph{attempt rule} is a predicate $\mayTake$ on courses, records and backgrounds, where $\mayTake(c,T,B)$ says that a student with record $T$ and background $B$ may attempt $c$, for the first time or again. It satisfies the following whenever $\eqrel(c,c')$.
		\begin{enumerate}[label=(\roman{*}), itemsep=0pt, topsep=2pt]
			\item $\mayTake(c,T,B) \iff \mayTake(c',T,B)$.
			\item If $T$ has no enrollment of $c'$, and $T'$ is $T$ with $c'$ in place of $c$ in every enrollment of $c$, then $\mayTake(x,T,B) \iff \mayTake(x,T',B)$ for every course $x$.
		\end{enumerate}
	\end{defn}

	\begin{defn}
		\label{def:attempts} Let $c$ be a course. An attempt rule is \emph{monotone at $c$} when $\mayTake(c,T,B)$ implies $\mayTake(c,T',B')$ for all backgrounds $B \subseteq B'$ and all records $T$ and $T'$ without pending grades such that
		\begin{enumerate}[label=(\alph{*}), itemsep=0pt, topsep=2pt]
			\item $\{\, e \in T : \eqrel(\course(e),c) \,\} = \{\, e \in T' : \eqrel(\course(e),c) \,\}$;
			\item $\{\, e \in T' : \grade(e) \notin \Passing \,\} \subseteq T$; and
			\item $\passed(T) \eqsub \passed(T')$ and $\satset(T) \eqsub \satset(T')$.
		\end{enumerate}
		It is \emph{monotone} when it is monotone at every course.
	\end{defn}

	Under a monotone rule, and as long as no grade is pending, only a change in the enrollments of $c$ and its equivalents, or a failure, can withdraw the permission to attempt $c$. The first happens under a limit on attempts or a threshold for improvement, and the second under a limit on the failures in the program. Passing a course that is not equivalent to $c$ never withdraws it. Unless stated otherwise, we assume that the attempt rule of a regulation is monotone.

	Most regulations give the rule in two parts. The \emph{counting rule} allows $c$ while the enrollments of $c$ and its equivalents that carry a grade are fewer than a limit. The \emph{improvement condition} says when $c$ may be attempted again although $c$ or an equivalent has been passed, usually when $c$ is letter-graded and the best grade in $c$ and its equivalents is below a threshold. Equivalent courses share the limit and the threshold. The attempt rule allows $c$ when the counting rule does and, once $c$ or an equivalent has been passed, the improvement condition holds. With the usual condition it reads only the enrollments of $c$ and its equivalents, so it is monotone. Where no grade can be improved, the condition never holds.

	A rule that allows a third attempt only after a remedial course, or an equivalent of it, has been passed is monotone as well. A limit on the improvements in the program, or on all its enrollments, is not monotone, and neither is a rule that allows attempts only while the average of all passed courses is below a value. Registration is in general not safe under such rules, although Section~\ref{sec:attempts-finding} gives one that does no harm. Let a third attempt be allowed at only one course of the program, let a student have failed $a$ and $b$ twice each, and let the curriculum demand $b$ but not $a$, where $b$ is offered only in the next term. Registering for $a$ now is admissible, but it uses up the third attempt, and $b$ can no longer be taken.

	\begin{defn}
		\label{def:avail} The courses a student may still register for in term $\tau$ are
		\[
		\avail(T,B,\tau) = \{\, c \in \offered(\tau) : \mayTake(c,T,B) \ \wedge\ \nexists e \in T.\ \eqrel(c,\course(e)) \wedge \grade(e) = \bot \,\}.
		\]
	\end{defn}
	
	A course is withdrawn while it or an equivalent has a pending grade. The counting rule does not count a pending enrollment, and a grade may stay pending across terms, so without this condition a retake pending from an earlier term would let the attempts exceed the limit. A student who has passed $c$ and may attempt it again can also take an equivalent course for which they are eligible, although a footprint holds only one of the two, because equivalent courses conflict.

	\begin{defn}
		\label{def:registrable} A course $c$ is \emph{registrable} in term $\tau$ when
		\[
			\registrable(c,T,B,\tau) \iff c \in \avail(T,B,\tau) \ \wedge\ \big(c \in \passed(T) \vee \eligible(c,T,B)\big).
		\]
	\end{defn}

	\subsection{States and feasibility}
	\label{sec:state}
	
	\begin{defn}
		\label{def:state} 
        Let $\adm$ be an admission term. A term $j > \adm$ is \emph{empty} in a record $T$ when no enrollment of $T$ lies in it. A regular term after $\adm$ is a \emph{term of study} in $T$ when it is not empty, and a \emph{break} in $T$ when it is empty. Let $\mathit{elapsed}(j)$ be the number of regular terms $u$ with $\adm < u \le j$. The \emph{deadline} $\tau_{\max}$ is the last term $j$ with $\mathit{elapsed}(j) \le \dmax + \rho$. For a term $\tau$, let $\mathit{studied}(T,\tau)$ be the number of regular terms after $\adm$ that are terms of study in $T$ or are $\tau$ itself. A \emph{student state} is a tuple $s = (T, B, \adm, \tau)$, where $T$ is the enrollment record, $B$ the background, $\adm$ the admission term and $\tau \in \mathbb{N}$ the current term. A state is \emph{well formed} when $\adm < \mathit{term}(e) \le \tau$ for every $e \in T$ and $\adm \le \tau \le \tau_{\max}$. No transition changes $\adm$, and we leave it implicit in $\mathit{elapsed}$, $\tau_{\max}$ and $\mathit{studied}$.
	\end{defn}
	
	\begin{defn}
		\label{def:resolution} A \emph{partial resolution} of $T$, written $T^{*}$, is a record obtained from $T$ by replacing some, possibly none, of the enrollments $e$ carrying $\bot$ by the same course and term with a grade drawn from $G(\course(e))$. A \emph{full resolution}, or simply a \emph{resolution}, written $T^{\circ}$, is a partial resolution in which no enrollment carries $\bot$.
    \end{defn}
    \begin{defn}
		\label{def:plan}    
        For a state $s = (T, B,\adm, \tau)$ and a curriculum $\Phi$, or any regulation with its parameters, a \emph{graduating plan} is a resolution $T^{\circ}$ of $T$ together with a finite sequence $P = (P_{1}, \dots, P_{h})$, each $P_{i}$ a set of enrollments $e$ with $\mathit{term}(e) = \tau+i$ and $\grade(e) \in \Passing$, no two distinct courses of which are $\eqrel$-equivalent. With $T_{0} = T^{\circ}$ and $T_{i} = T^{\circ} \cup P_{1} \cup \dots \cup P_{i}$, each $T_{i}$ is a record and the following hold, (L1) to (L3) for every $1 \le i \le h$,
		\begin{align}
			& \forall e \in P_{i}: \registrable(\course(e), T_{i-1}, B, \tau+i) \tag{L1} \\
			& \forall e \in P_{i}: \ \coreq(\course(e)) \eqsub \Ach(T_{i},B) \tag{L2} \\
			& \Gamma_{\creditm}(P_{i}) \le \Lmax \tag{L3} \\
			& \qualifies(T_{h},B,\Phi) \tag{L4} \\
			& \mathit{studied}(T_{h},\tau) \le \dmax \ \text{ and } \ \tau + h \le \tau_{\max} . \tag{L5}
		\end{align}
	\end{defn}

    A graduating plan may pass through breaks and terms that are not regular, and it places nothing in the current term $\tau$.

	Condition (L5) bounds $\mathit{studied}$ by $\dmax$, which limits the regular terms in which the student studies, and the deadline limits the regular terms that pass, as terms of study or as breaks. A student may therefore take up to $\rho$ breaks and still have $\dmax$ terms of study, and every further break takes the place of one. The count $\mathit{studied}$ includes the current term whenever it is regular, even while it is empty, because a registration can still make it a term of study. When $\rho = 0$, a well-formed state has $\mathit{studied}(T,\tau) \le \dmax$, since the terms counted are among the $\mathit{elapsed}(\tau) \le \dmax$ regular terms up to $\tau$.

	Condition (L5) can also be read as a single bound, namely that the duration is at most $\dmax$, where the duration is the number of regular terms that have passed less the breaks among them other than the current term $\tau$, of which at most $\rho$ are deducted. Let $j$ be the last term of an enrollment of $T_{h}$, or $\tau$ if that is later. The empty sets at the end of a plan can be dropped, so we may assume that $P_{h}$ is not empty, and then $j = \tau + h$. Of the $\mathit{elapsed}(j)$ regular terms after $\adm$ and up to $j$, $n = \mathit{studied}(T_{h},\tau)$ are terms of study in $T_{h}$ or are $\tau$, so that the other $\mathit{elapsed}(j) - n$ are breaks. The duration is $\mathit{elapsed}(j) - \min(\rho,\, \mathit{elapsed}(j) - n) = \max(n,\, \mathit{elapsed}(j) - \rho)$. This is at most $\dmax$ exactly when $n \le \dmax$ and $\mathit{elapsed}(j) \le \dmax + \rho$. Since $\mathit{elapsed}$ is non-decreasing, the latter holds exactly when $j \le \tau_{\max}$.

     Condition (L1) reads the achievements of $T_{i-1}$ and (L2) those of $T_{i}$, so a prerequisite must be met by the end of the term before and a co-requisite may be taken in the same term.
	
	\begin{prop}
		\label{prop:cycle} Consider the directed graph on $\mathcal{C}$ that has a \emph{strict} edge $c' \to c$ whenever $\{c'\} \in \pre(c)$ and a \emph{lax} edge $c' \to c$ whenever $c' \in \coreq(c)$. Let $Z$ be a cycle of this graph that contains a strict edge, and let $(T,B,\adm,\tau)$ be a state in which $T$ has no enrollment of any course $\eqrel$-equivalent to a course of $Z$. Then no graduating plan from $(T,B,\adm,\tau)$ passes every course of $Z$, unless it passes two distinct equivalent courses, at least one of them in $Z$. This applies in particular to an initial state $(\emptyset,B,\adm,\adm)$.
	\end{prop}
	
	\begin{proof}
		Suppose a graduating plan $(P_{1},\dots,P_{h})$ with resolution $T^{\circ}$ passes every course of $Z$, and that each course of $Z$ is the only one among its equivalents that it passes. A resolution changes grades only, so by hypothesis $T^{\circ}$ has no enrollment of a course $\eqrel$-equivalent to a course of $Z$, and the plan itself places every course of $Z$. For each course $c$ of $Z$, let $\sigma(c) \ge 1$ be the least index $i$ with $c \in \courses(P_{i})$. Then $c \notin \passed(T_{\sigma(c)-1})$, so (L1) gives $\eligible(c,\Ach(T_{\sigma(c)-1},B))$.

        We first show that if a course $c'$ of $Z$ has an $\eqrel$-equivalent $c''$ in $\satset(T_{i})$, then $\sigma(c') \le i$. By hypothesis $c'' \notin \satset(T^{\circ})$, so $c'' \in \courses(P_{j})$ for some $j \le i$, with a passing grade. The plan passes no course equivalent to $c'$ other than $c'$ itself, so $c'' = c'$ and $\sigma(c') \le j \le i$.

        Now take an edge $c' \to c$ of $Z$. If it is strict, the clause $\{c'\}$ of $\pre(c)$ and the eligibility of $c$ give $c' \eqin \Ach(T_{\sigma(c)-1},B)$. A course lies in $\Ach$ only through $\satset$, so $c'$ has an $\eqrel$-equivalent in $\satset(T_{\sigma(c)-1})$, and therefore $\sigma(c') \le \sigma(c) - 1$. If the edge is lax, (L2) gives $c' \eqin \Ach(T_{\sigma(c)},B)$, and in the same way $\sigma(c') \le \sigma(c)$. Following the edges of $Z$ once around, and using the strict edge at least once, we obtain $\sigma(c) < \sigma(c)$ for a course $c$ of $Z$, which is impossible.
	\end{proof}
	
	\begin{defn}
		\label{def:feasible} A well-formed state is \emph{feasible} for $\Phi$ when a graduating plan for $\Phi$ exists from it. A curriculum $\Phi$ is \emph{feasible} for a background $B$ and an admission term $\adm$ when a graduating plan for $\Phi$ exists from the initial state $(\emptyset, B, \adm,\adm)$. 
	\end{defn}
	
	The feasibility of a curriculum depends on a background and an admission term, because a plan places its courses in the terms after $\adm$ and the deadline counts from $\adm$. It is checked for each calendar term in which students are to be admitted. Two admission terms $\adm$ and $\adm'$ need only one check between them when, for every $i \ge 1$, $\offered(\adm + i) = \offered(\adm' + i)$ and the terms $\adm + i$ and $\adm' + i$ are both regular or both not. An attempt rule may read calendar terms, so a plan for $\adm$ cannot simply be moved to $\adm'$. It can be moved once every course that repeats an earlier one up to $\eqrel$ is dropped from it and the others are given highest passing grades, because the attempt rule is monotone, and so is the averaging rule when $\mathit{gpa}_{\min} > 0$.
    
    Under an offering that alternates between odd and even calendar terms, a curriculum can be feasible for admission terms of one parity and not the other. Let the curriculum demand $c_{1}$ and $c_{2}$, let $c_{1}$ be the prerequisite of $c_{2}$ and be offered only in odd calendar terms, let $c_{2}$ be offered only in even ones, and let $\dmax = 2$ and $\rho = 0$, with every term regular. A student admitted in an even calendar term $\adm$ is offered $c_{1}$ in term $\adm + 1$ and $c_{2}$ in term $\adm + 2$, and so has a plan. A student admitted in an odd calendar term $\adm$ is offered $c_{2}$ in term $\adm + 1$, when $c_{2}$ is not eligible, and $c_{1}$ in term $\adm + 2$, after which no term is left for $c_{2}$. 
	
	\begin{prop}
		\label{prop:feasmono} A graduating plan for $\Phi$ from a state $(T,B,\adm,\tau)$ is one from $(T,B',\adm,\tau)$ for every $B' \supseteq B$. In particular, if $\Phi$ is feasible for $B$ and $B \subseteq B'$, then $\Phi$ is feasible for $B'$, for the same admission term.
	\end{prop}
	
	\begin{proof}
		Let a graduating plan from $(T,B,\adm,\tau)$ be given. Conditions (L1) and (L2) read the background through $\Ach$, which is monotone in $B$ by Lemma~\ref{lem:achmono}, and $\eligible$ is monotone
		in its achievement argument. Condition (L1) also reads it through the attempt rule, which is monotone. Condition (L3) does not read $B$, and the offering is the same for both. Condition (L5) does not read $B$ either. Condition (L4) transfers by Corollary~\ref{thm:upward} with $T = T'$, and by Lemma~\ref{lem:achmono} for the reads. The average does not fall, since every footprint that satisfies $\Phi$ under $B$ satisfies it under $B'$ and the averaging rule does not read the background.
	\end{proof}
	
	We therefore validate a curriculum at the weakest background with which students are admitted to it, for each admission term. When these backgrounds have no weakest element, we need one plan for each minimal one.

	\subsection{Registration and transitions}
	
	\begin{defn}
		\label{def:safe} A record $T$ \emph{has its co-requisites met}, written $\coreqMet(T)$, when $\coreq(c) \eqsub \courses(T)$ for every course $c \in \courses(T)$. Let $s = (T,B,\adm,\tau)$ be a well-formed state and $\load(T,\tau) = \Gamma_{\creditm}(\{\, e \in T : \mathit{term}(e) = \tau \,\})$ the credit registered in term $\tau$. A set $S$ of courses is \emph{admissible} in state $s$, written $\safe(S,s)$, if
		\begin{enumerate}[label=(\alph{*}), itemsep=0pt]
			\item every $c \in S$ satisfies $\registrable(c,T,B,\tau)$;

			\item $S \cap \{\, \course(e) : e \in T,\ \mathit{term}(e) = \tau \,\} = \emptyset$;

			\item no two distinct courses of $S$ are $\eqrel$-equivalent;

			\item $\load(T,\tau) + \sum_{c \in S} \Gamma_{\creditm}(c) \le \Lmax$;

			\item $\coreqMet(T \cup \{\, (c,\tau,\bot) : c \in S \,\})$; and

			\item $\tau > \adm \text{ and } \mathit{studied}(T,\tau) \le \dmax$.
		\end{enumerate}
	\end{defn}

	We call this test the \emph{registration gate}. Condition (b) is needed because a course that was given a grade earlier in the term can still be registrable, whether it is passed or eligible, although a second enrollment of it in the term would not give a record. Condition (c) is needed because two equivalent courses can both be available, and condition (d) because (L3) checks the ceiling only for later terms. Condition (f) refuses a registration in the admission term, and in a regular term that the student has entered with no term of study left. By (L5), a well-formed state with $\tau > \adm$ that fails it is not feasible.

	Condition (e) keeps the record closed under co-requisites, so the co-requisites of a course are registered with it or were enrolled earlier. It is weaker than (L2), which asks that a co-requisite be attended. The gate is stated for a set of courses because two courses may be co-requisites of each other, and if they had to be registered one at a time, neither could go first.

	An institution may want some admissible registrations reviewed before they go through. Let $\regcheck$ be a function, supplied with the regulation, that takes a record, a background, an admission term and a current term to $\pass$ or $\warn$. For a set $S$ admissible in $s = (T,B,\adm,\tau)$ it is evaluated at $\regcheck(T',B,\adm,\tau)$, where $T' = T \cup \{\, (c,\tau,\bot) : c \in S \,\}$ is the record with the courses of $S$ added. On $\pass$ the registration goes through, and on $\warn$ it goes through only if a faculty advisor approves it. The gate itself is not subject to approval, so a set that is not admissible is refused in either case.

	For example, let a regulation ask that the courses of a set $F \subseteq \mathcal{C}$ be registered in the first semester, and let $k \in \mathcal{K}$ be a competency that records an exemption. The rule is
	\[
		\regcheck(T',B,\adm,\tau) = \warn \iff k \notin B \ \wedge\ \neg\,\big(F \eqsub \courses(T')\big) ,
	\]
	which warns at every registration until the record holds the courses of $F$. Where the rule has to be strict, $F \subseteq \coreq(c)$ for every course $c$ makes condition (e) refuse a first registration without $F$, but leaves no room for an exemption. Neither form reaches a student who does not register at all.

	In the transitions of Definition~\ref{def:transitions} the approval is a further condition on $\mathsf{allocate}$. It only restricts when an admissible set is registered, so the results below on the preservation of feasibility hold with it, whatever function $\regcheck$ is. Graduating plans do not read $\regcheck$. A feasible state may therefore have only plans that need an approval.

	A student files a request for courses in the current term, and the institution allocates a part of it, which may be smaller than the request, for instance when a cap on the enrollment of a course has been reached.

	\begin{defn}
		\label{def:transitions} A student starts in the state $(\emptyset,B,\adm,\adm)$. For a well-formed state $s = (T,B,\adm,\tau)$ and a set $S$ of courses, let $T^-(S,\tau) = T \setminus \{ (c, \tau, \bot) : c \in S \}$ be the record without the pending enrollments of the courses of $S$ in term $\tau$. Beside the state the student holds a set $\mathit{requested}$ of requested courses, empty at the start. The transitions from $s$ under curriculum $\Phi$ are
		\begin{align*}
			\mathsf{request}(S) & : \exists \ \text{partial resolution} \ T^{*} \ \text{of} \ T.\ \safe(S,(T^{*},B,\adm,\tau)) \implies \mathit{requested} \leftarrow S \\[2pt]
            \mathsf{allocate}(S) & : \emptyset \neq S \subseteq \mathit{requested},\ \safe(S,s) \implies T \leftarrow T \cup \{(c,\tau,\bot) : c \in S\},\\
			& \qquad\qquad \mathit{requested} \leftarrow \mathit{requested} \setminus S \\[2pt]
           \mathsf{drop}(S) & : (c,\tau,\bot) \in T \text{ for every } c \in S,\ \coreqMet(T^-(S,\tau)) \implies T \leftarrow T^-(S,\tau) \\[2pt] 
           \mathsf{grade}(e,g) & : e \in T,\ \grade(e) = \bot,\ g \in G(\course(e)) \implies \grade(e) \leftarrow g \\[2pt]
           \mathsf{raise}(e,g) & : e \in T,\ \grade(e) \neq \bot,\ g \neq \grade(e),\ \grade(e) \le_{G} g \implies \grade(e) \leftarrow g \\[2pt]
			\mathsf{lower}(e,g) & : e \in T,\ \grade(e) \neq \bot,\ g \in G(\course(e)),\ \grade(e) \not\le_{G} g \implies \grade(e) \leftarrow g \\[2pt]
          \end{align*}    
        \begin{align*}    
			\mathsf{advance} & : \tau+1 \le \tau_{\max} \implies \tau \leftarrow \tau+1 ,\ \mathit{requested} \leftarrow \emptyset \\[2pt]
			\mathsf{finish} & : \mathit{studied}(T,\tau) \ge \dmax \vee \tau = \tau_{\max} \vee \qualifies(T,B,\Phi) \implies \tau \leftarrow \tau_{\max} + 1 .
		\end{align*}
        
		$\grade(e) \leftarrow g$ replaces $e$ by the enrollment of the same course and term with grade $g$. A $\mathsf{lower}$ may follow, for instance, from disciplinary action. The new grade of a $\mathsf{raise}$ lies in $G(\course(e))$, since $\le_{G}$ compares only grades of one alphabet. An examination that is annulled is a $\mathsf{lower}$ to a grade outside $\Sitting$, where the scale has one. The enrollment then lies in neither cut and still counts as an attempt under the counting rule.
	\end{defn}
        
        The set $S$ of a $\mathsf{request}(S)$ must be admissible under some partial resolution $T^{*}$ of the record, that is, under some outcome of grades that are still pending. A $\mathsf{request}$ replaces the one the student holds, so a request can be revised, and withdrawn with $S = \emptyset$. The empty set is admissible at every well-formed state reached from the initial one at which condition (f) holds, and where (f) fails no request is held, since an $\mathsf{advance}$ clears the request and no transition within a term changes $\mathit{studied}(T,\tau)$. An $\mathsf{allocate}(S)$ registers an admissible part $S$ of the request and leaves the rest requested, so the institution can allocate in several rounds. An allocation reads the record as it is, so a course requested on a pending grade is allocated only when the grade has been given and admits it. 

	    A $\mathsf{drop}(S)$ removes pending enrollments of the current term, and its guard keeps the record closed under co-requisites. A change of registration is a $\mathsf{drop}$ followed by a new request. A $\mathsf{drop}$ changes no achievement set, since a pending enrollment lies in neither cut, and no satisfaction, since a pending enrollment is never credited.

		A grade can be given in a later term than that of its enrollment, for instance after a make-up examination, so neither $\mathsf{advance}$ nor $\mathsf{finish}$ waits for grades, and an enrollment still pending at a $\mathsf{finish}$ counts for nothing. A registration for the next term that is made before the grades of the current term are known is an $\mathsf{advance}$ followed by a request.

		The term an $\mathsf{advance}$ enters, if regular, is a term of study or a break according to whether it has an enrollment when it closes. A $\mathsf{finish}$ ends the program. It is enabled when the record qualifies for the award, when the current term is the deadline, or when $\mathit{studied}(T,\tau)$ has reached $\dmax$, in which case no term of study is left after the current term unless that term becomes a break. A state with $\tau > \tau_{\max}$, which only $\mathsf{finish}$ reaches, is \emph{final}. It is not well formed, so no transition applies to it, and the student graduates there if $\qualifies(T,B,\Phi)$.

	\begin{lem}
		\label{lem:safety} From a feasible state, the allocation of an admissible set of courses leads to a feasible state. That state remains feasible once the allocated courses are given passing grades if $\mathit{gpa}_{\min} = 0$, or highest passing grades if $\mathit{gpa}_{\min} > 0$.
	\end{lem}
	
	\begin{proof}
		Let $s = (T,B,\adm,\tau)$ be a well-formed state that is feasible for a curriculum $\Phi$, let $S$ be admissible in $s$, and choose $g_{c} \in \Passing \cap G(c)$ for each $c \in S$, a highest passing grade of $c$ if $\mathit{gpa}_{\min} > 0$. Put
		\[
		E = \{\, (c,\tau,g_{c}) : c \in S \,\}, \qquad T^{+} = T \cup E, \qquad T^{\bot} = T \cup \{\, (c,\tau,\bot) : c \in S \,\}.
		\]
		The allocation of $S$ leads to $(T^{\bot},B,\adm,\tau)$, and $(T^{+},B,\adm,\tau)$ is that state after the grades are awarded. By condition (b) of Definition~\ref{def:safe}, $T$ has no enrollment of a course of $S$ in term $\tau$, and $\tau > \adm$ by condition (f), so $T^{+}$ and $T^{\bot}$ are records and both states are well formed.

		Let $T^{\circ}$ and $P = (P_{1},\dots,P_{h})$ be a graduating plan from $s$, with $T_{i}$ as in Definition~\ref{def:plan}, and let $[S] = \{\, x \in \mathcal{C} : \eqrel(x,c) \text{ for some } c \in S \,\}$, the courses equivalent to one of $S$. Put $T'_{0} = T^{\circ} \cup E$ and, for $1 \le i \le h$,
		\[
		P'_{i} = \{\, e \in P_{i} : \course(e) \notin [S] \,\}, \qquad T'_{i} = T'_{0} \cup P'_{1} \cup \dots \cup P'_{i} .
		\]
		A resolution changes grades only, so $T'_{0}$ is a record, and it is a resolution of $T^{+}$ and of $T^{\bot}$. Each $T'_{i} \subseteq T_{i} \cup E$ is a record, and each $P'_{i} \subseteq P_{i}$ consists of passing enrollments in term $\tau+i$ of courses no two of which are equivalent. We check (L1) to (L5) for $P' = (P'_{1},\dots,P'_{h})$. The plan then serves both states, because these conditions read a state only through the resolution, the background, the admission term and the current term.

		The record $T'_{i}$ is $T_{i}$ with $E$ added and the enrollments of courses in $[S]$ that the plan placed removed. All these enrollments are of courses in $[S]$, so for every course $x \notin [S]$,
		\[
		T_{i} \text{ and } T'_{i} \text{ contain the same enrollments of courses equivalent to } x. \tag{$\ast$}
		\]
		A course in $[S]$ is equivalent to a course of $S$, which is passed in $T'_{i}$. Together with $(\ast)$ this gives $\satset(T_{i}) \eqsub \satset(T'_{i})$ and $\passed(T_{i}) \eqsub \passed(T'_{i})$, and so $\Ach(T_{i},B) \eqsub \Ach(T'_{i},B)$ by Lemma~\ref{lem:achmono}.

		For (L1), let $x$ be the course of an enrollment of $P'_{i}$, so that $x \notin [S]$. Apart from eligibility and the attempt rule, Definitions~\ref{def:avail} and~\ref{def:registrable} read for $x$ only the offering and the enrollments of courses equivalent to $x$, which agree at $T_{i-1}$ and $T'_{i-1}$ by $(\ast)$. The enrollments of $T'_{i-1}$ that $T_{i-1}$ lacks are passing and $\passed(T_{i-1}) \eqsub \passed(T'_{i-1})$, and likewise for $\satset$, so $T_{i-1}$ and $T'_{i-1}$ satisfy conditions (a) to (c) of Definition~\ref{def:attempts} for $x$. The attempt rule allows $x$ at $T_{i-1}$, so by monotonicity it allows $x$ at $T'_{i-1}$. Eligibility carries from $\Ach(T_{i-1},B)$ to $\Ach(T'_{i-1},B)$. Hence $\registrable(x,T'_{i-1},B,\tau+i)$. Condition (L2) follows from the inclusion of the achievement sets at $T_{i}$ and $T'_{i}$, and (L3) from $P'_{i} \subseteq P_{i}$.

		For (L4), Theorem~\ref{lem:transfer} carries the coursework of $\Phi$ from $T_{h}$ to $T'_{h}$, and the reads of $\Phi$ lie in $\Ach(T_{h},B) \eqsub \Ach(T'_{h},B)$. The hypothesis of Theorem~\ref{lem:transfer} on the passed courses is shown above. If $\mathit{gpa}_{\min} > 0$, we choose the equivalents so that each course of $[S]$ goes to a course of $S$ equivalent to it, and every other course to itself. The lifting of a footprint of $T_{h}$ along this choice lowers no grade point, since outside $[S]$ it keeps the same enrollments and in $[S]$ it reaches a course of $S$, whose best enrollment carries a highest passing grade. The averaging rule is monotone, so the average of $T'_{h}$ is no lower than that of $T_{h}$.

		For (L5), the length $h$ is unchanged, every enrollment of $T'_{h}$ outside $E$ is one of $T_{h}$, and $E$ lies in term $\tau$, which is counted for both records when it is regular. So $\mathit{studied}(T'_{h},\tau) \le \mathit{studied}(T_{h},\tau) \le \dmax$.
	\end{proof}

	\begin{lem}
		\label{lem:revise} From a feasible state, a $\mathsf{raise}$ leads to a feasible state if its new grade is passing and $\mathit{gpa}_{\min} = 0$, or if its new grade is a highest passing grade. A $\mathsf{raise}(e,g)$ with $g$ not passing leads to a feasible state if it withdraws no attempt, that is, if $\mayTake(x,U,B)$ implies $\mayTake(x,U',B)$ for every course $x$ and every record $U$ without pending grades that contains $e$, where $B$ is the background of the state and $U'$ is $U$ with the grade of $e$ replaced by $g$.
	\end{lem}

	\begin{proof}
		Let $s = (T,B,\adm,\tau)$ be a well-formed state that is feasible for $\Phi$, let $T'$ be the record after a $\mathsf{raise}(e,g)$ from $s$, and let $c = \course(e)$. Let $T^{\circ}$ and $P = (P_{1},\dots,P_{h})$ be a graduating plan from $s$. The enrollment $e$ is not pending, so $T^{\circ}$ with the grade of $e$ replaced by $g$ is a resolution of $T'$. A $\mathsf{raise}$ changes no term and, by the definition of $\le_{G}$, takes no course out of a cut.

		If the new grade $g$ is not passing, neither grade of $e$ is passing, since $\le_{G}$ ranks every passing grade above every grade that does not pass. The $\mathsf{raise}$ then changes no passing or pending enrollment and withdraws no attempt, so $\passed$ is unchanged along the plan and $\avail$ loses no course, while $\satset$ and the achievement sets can only grow. Hence $P$ with the new resolution satisfies (L1) to (L3) and (L5), and (L4) by Theorem~\ref{lem:transfer} for the coursework and by the growth of the achievement sets for the reads. The credited enrollments of the final record and their grades are unchanged, so every footprint is its own lifting along the identity, and, when $\mathit{gpa}_{\min} > 0$, by the monotonicity of the averaging rule the average does not fall.

		If $g$ is passing, put $S = \{c\}$, so that $[S]$ is the set of courses equivalent to $c$, and let $P'_{i}$ be $P_{i}$ without its enrollments of courses in $[S]$. The records of the two plans differ only in enrollments of courses in $[S]$, and $c$ is passed in every record of the new plan. An enrollment of these records whose grade is not passing is also one of the records of $P$. The proof of Lemma~\ref{lem:safety} therefore applies from $(\ast)$ on, with the same use of the monotonicity of the attempt rule. If $\mathit{gpa}_{\min} > 0$, the new grade of $e$ is a highest passing grade, so the lifting that sends each course of $[S]$ to $c$ and every other course to itself lowers no grade point and the average does not fall, as in the proof of Lemma~\ref{lem:safety}.
	\end{proof}

	When the attempt rule consists of the counting rule and a threshold, no $\mathsf{raise}$ to a grade that is not passing withdraws an attempt, since every grade counts as an attempt and the best grade of a passed course stays the same. A rule that does not count absences is monotone, but a $\mathsf{raise}$ from an absence to a failing grade can withdraw an attempt under it.

	When the new grade is passing, the proof of Lemma~\ref{lem:revise} does not use that it ranks at or above the old one. A $\mathsf{lower}$ to a passing grade therefore also leads from a feasible state to a feasible state if $\mathit{gpa}_{\min} = 0$.

	\begin{cor}
		\label{cor:time} From a feasible state, every $\mathsf{request}$ and $\mathsf{allocate}$ leads to a feasible state, as does every $\mathsf{raise}$ covered by Lemma~\ref{lem:revise}. Hence feasibility can be lost only at a $\mathsf{grade}$, a $\mathsf{lower}$, a $\mathsf{drop}$, an $\mathsf{advance}$, a $\mathsf{finish}$, a $\mathsf{raise}$ that withdraws an attempt and whose new grade is not passing, or, when $\mathit{gpa}_{\min}>0$, a $\mathsf{raise}$ to a passing grade below the highest.
	\end{cor}
	
	\begin{proof}
		An $\mathsf{allocate}$ leads to a feasible state by Lemma~\ref{lem:safety}, a $\mathsf{request}$ leaves the state as it is, and the claim for a $\mathsf{raise}$ is Lemma~\ref{lem:revise}.
	\end{proof}
	
	An $\mathsf{advance}$ can lose feasibility with no failing grade, because a plan places nothing in the current term. No plan from the new state can place in the term just entered the courses that an earlier plan placed there. If every plan needs them and no later term can take them, the state is not feasible until they are allocated in the term entered. Entering a regular term that a plan leaves as a break has the same effect when every plan needs all the remaining terms of study in later terms, because (L5) counts the current regular term as a term of study even while it is empty. A student who follows a plan with no slack therefore passes through states that are not feasible, from each $\mathsf{advance}$ until the allocation and throughout a break, and can still complete the plan. No transition reads feasibility, so the student is not blocked in such a state.

	Consider a graduating plan from a state $(T,B,\adm,\tau)$ reached from the initial one, and a later term in which the plan places courses. These courses are admissible when the term comes, provided that the student has since registered for exactly the courses of the plan and dropped none, that no grade already given in $T$ has been changed, and that every grade pending in $T$ and every grade of the earlier terms has been given by then as the plan and its resolution have it. Lemma~\ref{lem:safety} does not show this, since the state on entering the term need not be feasible. Conditions (a), (c) and (d) of Definition~\ref{def:safe} are part of the definition of a plan, and (b) holds since the term is empty. Condition (e) follows from (L2) and $\coreqMet(T)$, which holds in every such state, and (f) follows from (L5), since a regular term in which the plan places a course is one of its terms of study. The later terms of the plan then form a graduating plan from the state after the allocation, so that state is feasible.

	The other transitions named in Corollary~\ref{cor:time} can lose feasibility for different reasons. A $\mathsf{finish}$ from a feasible state whose record does not qualify for the award ends the program without graduation. The guard of $\mathsf{finish}$ can hold while terms that are not regular, which a plan may have needed, remain up to the deadline. A failing $\mathsf{grade}$ can lose feasibility when the course has no attempt left or is not offered again, or when the retake and the courses that depend on it no longer fit the terms and credit that remain. A $\mathsf{lower}$ can withdraw an achievement on which a plan or a registration rests. A $\mathsf{drop}$ can remove a course to which the plan's resolution gave a passing grade. When $\mathit{gpa}_{\min} > 0$, a $\mathsf{raise}$ to a passing grade below the highest, or a $\mathsf{grade}$ that is passing and below the highest, can lose feasibility as well, because either can make the course passed, or end its retake for improvement, when a plan needed that retake to lift the average.

	\section{Derived constructions}
	\label{sec:derivations}

	\subsection{Double majors and dual degrees}
	\label{sec:double_major}
	
	A student pursuing two majors under one regulation earns one award, and meets the demands of the two majors from disjoint credit. Since a regulation already joins the demands of its labels with $\sep$, merging the demands of a second major into it needs no new notion of disjointness. Whether the double major carries the whole second major or only its disciplinary labels is fixed by the disciplinary labels of the regulation, and which of the second curriculum's reads it carries is fixed by the disciplinary achievements of that curriculum. The second major's work may also meet some of the primary's demands outside the disciplinary labels, such as open electives, and the merge may then leave those demands out. A dual degree merges a curriculum with the demands of a second degree in the same way. The labels are then those of both regulations, each of which demands $\mathbf{1}$ at the labels of the other.

	\begin{defn}
		\label{def:disciplinary} A regulation may distinguish a subset $\mathcal{M}\subseteq \mathcal{L}$ of \emph{disciplinary labels}, those at which a curriculum states demands of its own discipline, and a regulation $\Omega$ of \emph{residual demands} with $\Omega(\lambda) = \mathbf{1}$ for $\lambda \in \mathcal{M}$. When it states none, $\Omega = \mathbf{1}$ at every label and has no reads.
        A curriculum $\Phi$ may distinguish a subset $\mathcal{D}(\Phi) \subseteq \rlist(\Phi)$ of \emph{disciplinary achievements}, those it reads for its own discipline. When it distinguishes none, $\mathcal{D}(\Phi) = \rlist(\Phi)$.
	\end{defn}
	
	\begin{defn}
		\label{def:regrestrict} The restriction of a regulation $\Sigma$ to a set $\mathcal{N} \subseteq \mathcal{L}$ of labels and a set $\mathcal{X} \subseteq \mathcal{A}$ of achievements is the regulation $\Sigma \dres (\mathcal{N},\mathcal{X})$ with
		\[
		(\Sigma \dres (\mathcal{N},\mathcal{X}))(\lambda) =
		\begin{cases}
			\Sigma(\lambda)  & \lambda \in \mathcal{N} \\
			\mathbf{1} & \textrm{otherwise}
		\end{cases}
		\]
		and with
		\[
		\rlist(\Sigma \dres (\mathcal{N},\mathcal{X})) = \rlist(\Sigma) \cap \mathcal{X}.
		\]
		We write $\Sigma \dres \mathcal{N}$ for $\Sigma \dres (\mathcal{N},\mathcal{A})$, which keeps every read.
	\end{defn}

	\begin{defn}
		\label{def:absorbs} A regulation $\Psi$ \emph{absorbs} a set $\mathcal{N} \subseteq \mathcal{L}$ of labels of a regulation $\Phi$ when $\bigsep_{\lambda \in \mathcal{L}} \Psi(\lambda) \models \bigsep_{\lambda \in \mathcal{N}} \Phi(\lambda)$. 
	\end{defn}
	
	\begin{defn}
		\label{def:merge} 
		Let $\Phi$ and $\Psi$ be regulations, and $\mathcal{O}$ a set of labels of $\Phi$. The \emph{merge} of $\Phi$ with $\Psi$ over $\mathcal{O}$ is the regulation with
		\[
		(\Phi \merge_{\mathcal{O}} \Psi)(\lambda) =
		\begin{cases}
			\Psi(\lambda) & \lambda \in \mathcal{O} \\
			\Phi(\lambda) \sep \Psi(\lambda) & \textrm{otherwise}
		\end{cases}
		\]
        and with
		\[
		\rlist(\Phi \merge_{\mathcal{O}} \Psi) = \rlist(\Phi) \cup \rlist(\Psi).
        \]
        We write $\Phi + \Psi$ for $\Phi \merge_{\emptyset} \Psi$, the \emph{extension} of $\Phi$ by $\Psi$.
      \end{defn}

	\begin{lem}
		\label{lem:mergeprops} Let $\Phi$ and $\Psi$ be regulations and $\mathcal{O}$ a set of labels of $\Phi$. 
		\begin{enumerate}[label=(\alph{*}), itemsep=0pt]
			\item If $\Phi' \sqsubseteq \Phi$ and $\Psi' \sqsubseteq \Psi$, then $\Phi' \merge_{\mathcal{O}} \Psi' \sqsubseteq \Phi \merge_{\mathcal{O}} \Psi$.
			\item If $T,B \models \Phi \merge_{\mathcal{O}} \Psi$, then $T,B \models \Psi$ and $T,B \models \Phi \dres (\mathcal{L} \setminus \mathcal{O})$. If $\Psi$ also absorbs $\mathcal{O}$ of $\Phi$, then $T,B \models \Phi$.
		\end{enumerate} 
	\end{lem}

	\begin{proof}
		  (a) At a label of $\mathcal{O}$ the claim is $\Psi'(\lambda) \sqsubseteq \Psi(\lambda)$. At every other label it is the $\sep$ clause of Definition~\ref{def:requirement_refine}, applied to $\Phi'(\lambda) \sqsubseteq \Phi(\lambda)$ and $\Psi'(\lambda) \sqsubseteq \Psi(\lambda)$. The reads of the two merges are unions, and a union keeps inclusion up to $\eqrel$.

        (b) The reads of the merge contain those of $\Phi$ and of $\Psi$, so both are met, and the restriction has the reads of $\Phi$. It remains to treat the coursework. By Definition~\ref{def:satreg}, Lemma~\ref{lem:seplaws}(a), (b) and~(e), which bring the labels of $\mathcal{O}$ together, and Corollary~\ref{cor:regroup} applied to the remaining labels, a witness splits as $W_{\Phi} \uplus W_{\Psi}$ with $T,B,W_{\Phi} \models \bigsep_{\lambda \notin \mathcal{O}} \Phi(\lambda)$ and $T,B,W_{\Psi} \models \bigsep_{\lambda} \Psi(\lambda)$. The first is $T,B \models \Phi \dres (\mathcal{L} \setminus \mathcal{O})$, since the labels at which the restriction gives $\mathbf{1}$ drop out by Lemma~\ref{lem:seplaws}(c), and the second is $T,B \models \Psi$. If $\Psi$ absorbs $\mathcal{O}$, some $W' \subseteq W_{\Psi}$ has $T,B,W' \models \bigsep_{\lambda \in \mathcal{O}} \Phi(\lambda)$. The footprints $W_{\Phi}$ and $W'$ are disjoint, so $W_{\Phi} \uplus W'$ witnesses $\bigsep_{\lambda} \Phi(\lambda)$ by Lemma~\ref{lem:seplaws}(a), (b) and~(e), that is, $T,B \models \Phi$.

	\end{proof}
      \begin{defn}
		\label{def:doublemajor} A \emph{double major} is a pair $(\Phi_{p}, \Phi_{s})$ of curricula of a regulation $\Sigma$ that distinguishes disciplinary labels, the \emph{primary} and the \emph{secondary}. For $\mathcal{O} \subseteq \mathcal{L} \setminus \mathcal{M}$ let $\Psi_{\mathcal{O}} = (\Phi_{s} \dres (\mathcal{M},\mathcal{D}(\Phi_{s}))) + (\Omega \dres \mathcal{O})$. When $\Psi_{\mathcal{O}}$ absorbs $\mathcal{O}$ of $\Phi_{p}$, the \emph{double major over} $\mathcal{O}$ is the regulation $\Phi_{p} +_{\mathcal{O}} \Psi_{\mathcal{O}}$. Its reads are those of $\Phi_{p}$, the disciplinary achievements $\mathcal{D}(\Phi_{s})$ and the reads of $\Omega$. Each double major over $\mathcal{O}$ has the parameters that $\Sigma$ sets for double majors. A record satisfies the double major when it satisfies the double major over some such $\mathcal{O}$. A graduating plan of a double-major student is a plan for one of these regulations, and a student who qualifies for the award of one of them is awarded the degree of the primary curriculum.
      \end{defn}
      \begin{defn}
        \label{def:dualdegree} A \emph{dual degree} is given by the curriculum $\Phi$ of a first degree, a regulation $\Psi$ that states the dual degree's own demands, and the set $\mathcal{O}$ of labels of $\Phi$ that the dual degree leaves out. It is $\Phi \merge_{\mathcal{O}} \Psi$, with the parameters of $\Psi$, and confers both awards.
	\end{defn}

	\begin{prop}
		\label{prop:merge} Let $(\Phi_{p}, \Phi_{s})$ be a double major under a regulation $\Sigma$. If a record $T$ with background $B$ satisfies the double major, then $T,B \models \Phi_{p}$, and therefore $T,B \models \Sigma$. 
	\end{prop}
	
	\begin{proof}
		A record that satisfies the double major satisfies $\Phi_{p} +_{\mathcal{O}} \Psi_{\mathcal{O}}$ for an $\mathcal{O}$ that $\Psi_{\mathcal{O}}$ absorbs of $\Phi_{p}$. Lemma~\ref{lem:mergeprops}(b) gives $T,B \models \Phi_{p}$ and $T,B \models \Psi_{\mathcal{O}}$, and Theorem~\ref{thm:regrefine} gives $T,B \models \Sigma$, since $\Phi_{p} \sqsubseteq \Sigma$.
	\end{proof}

    The proof also gives $T,B \models \Psi_{\mathcal{O}}$, so by Corollary~\ref{cor:regroup} and Lemma~\ref{lem:seplaws}(d), and since the reads of $\Phi_{s} \dres (\mathcal{M},\mathcal{D}(\Phi_{s}))$ are among those of $\Psi_{\mathcal{O}}$, $T,B \models \Phi_{s} \dres (\mathcal{M},\mathcal{D}(\Phi_{s}))$, but not necessarily $T,B \models \Phi_{s}$. For instance, let $\mathcal{L} = \{\lambda_{1},\lambda_{2}\}$, $\mathcal{M} = \{\lambda_{2}\}$, $\Sigma(\lambda_{1}) = \Draw(\mathcal{C})$ and $\Sigma(\lambda_{2}) = \mathbf{1}$, with no residual demands. Let $\Phi_{p}(\lambda_{1}) = \mathbf{1}$ and $\Phi_{s}(\lambda_{1}) = \mathsf{Exactly}(1,\{x\})$ for a course $x$ of one credit, and let both curricula be $\mathbf{1}$ at $\lambda_{2}$ and have no reads. The empty record satisfies the double major over $\emptyset$ and fails $\Phi_{s}$.

	By Lemma~\ref{lem:mergeprops}(b), a record that satisfies a dual degree $\Phi \merge_{\mathcal{O}} \Psi$ satisfies $\Psi$, and when $\Psi$ absorbs $\mathcal{O}$ of $\Phi$ it satisfies $\Phi$. Unlike a double major, a dual degree is not restricted to sets $\mathcal{O}$ that are absorbed, since its regulation fixes $\mathcal{O}$. A student who does not complete $\Psi$ qualifies for the first award alone when $\qualifies(T,B,\Phi)$. 

	\subsection{Honors}
	\label{sec:honors}
	
	\begin{defn}
		\label{def:honours} An \emph{honors regulation} is a pair of regulations $(\Sigma, \Sigma^{H})$. An \emph{honors curriculum} under it is a pair $(\Phi, \Phi^{H})$ with $\Phi \sqsubseteq \Sigma$ and $\Phi^{H} \sqsubseteq \Sigma^{H}$. A student qualifies for the honors award when $\qualifies(T,B,\Phi + \Phi^{H})$, and for the plain award when $\qualifies(T,B,\Phi)$. The two awards may set different parameters, in particular different minimum averages, and each award is read with its own.
	\end{defn}
	
	\begin{prop}
		\label{prop:honours} Let $(\Phi, \Phi^{H})$ be an honors curriculum under an honors regulation $(\Sigma,\Sigma^{H})$. Then $\Phi + \Phi^{H} \sqsubseteq \Sigma + \Sigma^{H}$, and any record that satisfies $\Phi + \Phi^{H}$ satisfies $\Phi$ and $\Sigma$.
	\end{prop}
	
	\begin{proof}
		The refinement is Lemma~\ref{lem:mergeprops}(a) with $\mathcal{O} = \emptyset$, applied to $\Phi \sqsubseteq \Sigma$ and $\Phi^{H} \sqsubseteq \Sigma^{H}$. Lemma~\ref{lem:mergeprops}(b) with $\mathcal{O} = \emptyset$ gives $T,B \models \Phi$, since $\Phi \dres \mathcal{L} = \Phi$, and Theorem~\ref{thm:regrefine} gives $T,B \models \Sigma$. 
	\end{proof}
	
	A record that satisfies $\Phi + \Phi^{H}$ but does not qualify for the honors award therefore still satisfies $\Phi$. It qualifies for the plain award unless $\mathit{gpa}_{\min} > 0$ and the average of $\Phi$ falls short of it. Qualifying for the honors award does not exclude such a shortfall, since the enrollments that serve $\Phi^{H}$ enter the honors average and can lift it above a minimum that no footprint satisfying $\Phi$ reaches. The enrollments that serve $\Phi^{H}$ outside the best footprint for $\Phi$ lie in $\surplus(T,B,\Phi)$. 
	
	\subsection{Minors}
	\label{sec:minors}
	
	A minor may share credits with the major, so it cannot be added to the regulation by extension, whose conjuncts require disjoint footprints. We treat a minor as a separate requirement $R_{\mathrm{minor}} \in \mathcal{R}$ on the same record, and a student holds it whenever $T,B \models R_{\mathrm{minor}}$, whatever footprint witnesses the degree. By Corollary~\ref{thm:upward}, a minor once held is never lost by further registration. A minor that permits overlap with the major at some labels but not others lies outside the calculus, which has no construct relating two footprints.
	
	\subsection{Revision}
	\label{sec:revision}
	
	Regulations, curricula, courses and competencies may be revised during a student's enrollment. We give conditions under which a revision preserves satisfaction and graduating plans.
	
	\begin{defn}
		\label{def:relax} A regulation $\Sigma'$ \emph{relaxes} $\Sigma$ when $\Sigma \sqsubseteq \Sigma'$, $\mathcal{V}'(W) \supseteq \mathcal{V}(W)$ for every record and every footprint $W$ of it, $\mayTake(c,T,B)$ implies $\mayTake'(c,T,B)$ for every course $c$, record $T$ and background $B$, and their parameters satisfy
		\[
		\dmax' \ge \dmax, \qquad \Lmax' \ge \Lmax, \qquad
		\rho' \ge \rho, \qquad \mathit{gpa}_{\min}' \le \mathit{gpa}_{\min}.
		\]
	\end{defn}

	The attempt rule of $\Sigma'$ has to be monotone, as that of any regulation, and allowing more attempts does not ensure this. A rule that allows two attempts at every course is monotone, and one that also allows a third attempt at a single course of the student's choice is not.

	\begin{prop}
		\label{prop:relax} Let $\Sigma'$ relax $\Sigma$. Then, 
		\begin{enumerate}[label=(\alph{*}), itemsep=0pt, topsep=2pt]
			\item Every graduating plan for $\Sigma$ is one for $\Sigma'$.
			\item Let $\Phi$ be a curriculum of $\Sigma$. Every graduating plan for $\Phi$ under the parameters of $\Sigma$ is one under those of $\Sigma'$.
		\end{enumerate}
	\end{prop}
	
	\begin{proof}
		Condition (L3) weakens as $\Lmax$ grows. Satisfaction reads no parameter, and the average in (L4) can only rise and the minimum only fall. Condition (L5) weakens as $\dmax$ and $\rho$ grow, since the bound on $\mathit{studied}$ weakens as $\dmax$ grows and the deadline moves later with either. Condition (L1) reads the attempt rule through $\avail$ and $\registrable$, and both weaken when the rule allows more. Condition (L2) reads no parameter. This proves (b). For (a), the same holds of (L1), (L2), (L3) and (L5) with $\Sigma$ in place of $\Phi$, and in (L4) every footprint that satisfies $\Sigma$ satisfies $\Sigma'$ by Theorem~\ref{thm:regrefine}, so the average does not come down.
	\end{proof}

	Let a regulation $\Sigma$ be revised to a regulation $\Sigma'$ that relaxes $\Sigma$. By Lemma~\ref{lem:refpreorder}(c) and the transitivity of $\eqsub$ on the reads, every curriculum $\Phi \sqsubseteq \Sigma$ satisfies $\Phi \sqsubseteq \Sigma'$ and so is a curriculum of $\Sigma'$, and by Theorem~\ref{thm:regrefine} every record satisfying $\Phi$ satisfies $\Sigma'$. By Proposition~\ref{prop:relax}(b), every graduating plan for $\Phi$ under the parameters of $\Sigma$ is one under those of $\Sigma'$.
	
	Let a curriculum $\Phi$ of $\Sigma$ be revised to a curriculum $\Phi'$ of $\Sigma$ that relaxes $\Phi$. By Theorem~\ref{thm:regrefine}, every record that satisfies $\Phi$ satisfies $\Phi'$, so students can be transferred to the revised curriculum without individual checks. Feasibility transfers with them by Proposition~\ref{prop:relax}(a).
	
	\begin{defn}
		\label{def:coursecompat} A course $c'$ \emph{supersedes} $c$ when
		\begin{enumerate}[label=(\roman{*}), itemsep=0pt]
			\item $\eqrel(c,c')$;
			
			\item for every $D' \in \pre(c')$ there is $D \in \pre(c)$ with $D \eqsub D'$; and
			
			\item $\coreq(c') \eqsub \coreq(c)$.
		\end{enumerate}
	\end{defn}
	
	\begin{prop}
		\label{prop:courserev} Let $c'$ supersede $c$, $T$ be a record with no enrollment of $c'$, and $T'$ be obtained from $T$ by replacing every enrollment of $c$ by one of $c'$ with the same term and grade. Then $T'$ is a record, $\eligible(c',A)$ holds whenever $\eligible(c,A)$ does and $\coreq(c') \eqsub A$ whenever $\coreq(c) \eqsub A$, for every achievement set $A$, and $T',B,W' \models R$ whenever $T,B,W \models R$, where $W'$ is the image of $W$ under the same replacement. Also $\Ach(T,B) \eqsub \Ach(T',B)$, so $T'$ satisfies every regulation that $T$ satisfies.
	\end{prop}
	
	\begin{proof}
		$T'$ is a record because $T$ had no enrollment of $c'$ to collide with, and the grade is admissible for $c'$ because no $\eqrel$-class straddles $\LetterGraded$ and $\PassFail$, Assumption~\ref{asm:coherence}(c). Each cut of $T'$ is the corresponding cut of $T$ with $c'$ in place of $c$, and the replacement keeps terms and grades. The cuts of $T$ therefore lie in those of $T'$ up to $\eqrel$, by condition (i). The map that sends $c$ to $c'$ and every other course to itself is a choice of equivalents. The best enrollment of $c'$ in $T'$ is the image of the best enrollment of $c$ in $T$, and the lifting along this choice is $W'$. Theorem~\ref{lem:transfer} therefore applies, and Lemma~\ref{lem:achmono} gives the inclusion of the achievement sets, and with it the reads of a regulation. By condition (ii), every clause of $\pre(c')$ contains a clause of $\pre(c)$ up to $\eqrel$, so an achievement set that meets the latter meets the former, which proves the claim on eligibility. Condition (iii) and the transitivity of $\eqsub$ give the claim on co-requisites, so (L2) is no stronger for $c'$ than for $c$.
	\end{proof}

	Attempts carry over as well. By Definition~\ref{def:improve}, the attempt rule allows the same courses at $T$ and $T'$, and it allows $c'$ when it allows $c$. With the claim on eligibility, $c'$ is registrable at $T'$ in every term in which it is offered and $c$ is registrable at $T$.

	A revised course $c'$ that differs from $c$ in its credits, or that is similar to a course to which $c$ is not, cannot be equivalent to $c$ (Assumption~\ref{asm:coherence}) and so does not supersede it. It enters as a new course, declared similar to $c$ and to the courses it overlaps with, and a curriculum admits it through a choice. Let $A$ be a requirement within $\Phi$ that names $c$, and let $A'$ be $A$ with $c'$ in place of $c$ and with its bounds adjusted to the credits of $c'$. If $c'$ carries one credit more than $c$, for instance, $\mathsf{Exactly}(18,S)$ becomes
	\[
		\mathsf{Exactly}(18,S) \ \vee\ \mathsf{Exactly}\big(19,\, (S \setminus \{c\}) \cup \{c'\}\big) .
	\]
	Let $\Phi'$ be $\Phi$ with $A \vee A'$ in place of $A$. Since $A \sqsubseteq A \vee A'$ by the branch clause, $\Phi \sqsubseteq \Phi'$, so $\Phi'$ relaxes $\Phi$ under the same parameters, with the attempt rule and the averaging rule extended to $c'$ so that they stay monotone and give what they gave on records without $c'$, and students can be transferred to it without individual checks. $\Phi'$ is a curriculum of $\Sigma$ when $\Phi' \sqsubseteq \Sigma$, for which the choice has to lie beneath a $\Draw$ of $\Sigma$, or in a choice that $\Sigma$ offers, and the bounds of $\Sigma$ have to admit the new total. Every prerequisite clause that names $c$ is given $c'$ as an alternative, which only widens eligibility. A co-requisite that names $c$ has no such alternative, since $\coreq$ gives a set of courses, so a student who took $c'$ does not meet it. The old course $c$ stays in the catalog, since records refer to it, and it is withdrawn from the offering only when no student's plan depends on it.

	\begin{defn}
		\label{def:demrelax} Let $\mathcal{K} \subseteq \mathcal{K}'$. A partial map $\dem'$ from $\mathcal{K}'$ to slots \emph{relaxes} $\dem$ when for every $k$ in the domain of $\dem$, $\dem'(k)$ is defined and every footprint that satisfies $\dem(k)$ satisfies $\dem'(k)$. By Theorem~\ref{thm:refine} this holds when $\dem(k) \sqsubseteq \dem'(k)$.
	\end{defn}

	\begin{prop}
		\label{prop:demrelax} Let $\dem'$ relax $\dem$, and write $\Ach'$ for the achievement set under $\dem'$. Then $\Ach(T,B) \subseteq \Ach'(T,B)$ for every record $T$ and background $B$. Under $\dem'$, a course that was eligible is eligible, a footprint that satisfied a regulation satisfies it, and every graduating plan is still one, provided the attempt rule allows under $\dem'$ whatever it allows under $\dem$. A rule that does not read $\dem$ meets this condition, and so does one that reads it only in an improvement condition $T,B \models \Phi$.
	\end{prop}

	\begin{proof}
		Let $k \in \Ach(T,B)$ be earned through a footprint $W$ that satisfies $\dem(k)$. Then $W$ satisfies $\dem'(k)$, by Definition~\ref{def:demrelax}, and $k \in \Ach'(T,B)$. The other two components of Definition~\ref{def:ach} do not read $\dem$. Eligibility is monotone in the achievement set. No clause of Definition~\ref{def:sat} reads the achievement set, and the reads of a regulation ask for membership in it, so $T,B,W \models \Sigma$ carries over with the same footprint. For a plan, (L1) reads $\dem$ only through eligibility and through the attempt rule, which allows what it allowed by hypothesis, and (L2) through the achievement set, (L3) and (L5) do not read it, and (L4) holds because every footprint that satisfied the curriculum still does, as just shown, so the average does not decrease. For the same reason the improvement condition $T,B \models \Phi$ carries over, so a rule that reads $\dem$ only in it meets the hypothesis.
	\end{proof}

	The revisions in the other direction, removing a branch of a demonstration, raising a floor, lowering a ceiling or narrowing a pool, can take a competency from a student who has earned it. A revision that the results above do not cover reaches the students already enrolled through a migration, which is decided for all of them together.

	\begin{defn}
		\label{def:migration} Let $\Phi$ and $\Phi'$ be curricula over the same courses, grades, competencies and demonstrations and let $K \subseteq \mathcal{K}$. A \emph{cohort} is a finite set $\mathcal{S}$ of well-formed states, whose admission terms may differ. The \emph{migration} of $\mathcal{S}$ from $\Phi$ to $\Phi'$ with \emph{grant} $K$ moves every state $(T,B,\adm,\tau)$ of $\mathcal{S}$ to the state $(T, B \cup K,\adm, \tau)$ under $\Phi'$. It is \emph{safe} when every state of $\mathcal{S}$ that is feasible for $\Phi$ moves to a state that is feasible for $\Phi'$, where a moved state whose term lies beyond the deadline of $\Phi'$ counts as not feasible.
	\end{defn}

	\begin{prop}
		\label{prop:migration} Consider a migration of a cohort from $\Phi$ to $\Phi'$ with grant $K$.
		\begin{enumerate}[label=(\alph{*}), itemsep=0pt, topsep=2pt]
			\item If $\Phi'$ relaxes $\Phi$, the migration is safe.
			\item If the migration is safe, so is the migration with any grant $K' \supseteq K$.
		\end{enumerate}
	\end{prop}

	\begin{proof}
		By Proposition~\ref{prop:feasmono}, a graduating plan from $(T,B \cup K,\adm,\tau)$ is one from $(T,B \cup K',\adm,\tau)$, which gives (b) and reduces (a) to the empty grant. For (a) with the empty grant, a graduating plan for $\Phi$ is one for $\Phi'$ by Proposition~\ref{prop:relax}(a), and the deadline of $\Phi'$ is no earlier than that of $\Phi$.
	\end{proof}

	Safety is decided by two searches for a graduating plan for each state, one for each curriculum. Under (a), moreover, every graduating plan for $\Phi$ remains one for $\Phi'$, so each student can continue as planned. A safe migration in general gives no such guarantee, and it may lengthen the shortest graduating plan of a student within the deadline.

	A grant can state a transitional provision, as the following example shows. Let $\Phi'$ be $\Phi$ with a new compulsory course $c$ that carries credit, demanded as $\mathsf{Mandatory}(\{c\}) \vee \Prior(k)$ in separating composition with the core of $\Phi$, for a new competency $k$. The curriculum $\Phi$ does not refine $\Phi'$, and $\Phi'$ does not refine $\Phi$ when $c$ lies outside the pool of the core of $\Phi$ up to $\eqrel$. A student who is feasible for $\Phi$ and has a plan into which $c$ can still be placed and counted stays feasible with the empty grant. A student with one term of study left, whose remaining courses fill the ceiling $\Lmax$ of that term and who has no other term up to the deadline in which $c$ is offered, does not, so the migration of a cohort that contains such a student is unsafe with the empty grant, and it is safe with the grant $\{k\}$. A student admitted afterwards does not hold $k$ and has to pass $c$.

	\section{Validation}
	\label{sec:validation}

	\subsection{Corpus and method}
	\label{sec:corpus}
	
	We read nine regulations from five countries, five curricula from two institutions and one course map from a sixth country, and traced one prerequisite chain through a departmental subject catalog. For each source we asked whether an encoding exists for each of the main clauses bearing on the award, and whether the stated credit figures sum to the stated totals.  

	The corpus bears on the planning layer only through attempt limits and the rule on repeating a passed course ($\mayTake$), the duration ($\dmax$, $\rho$) with its breaks and summer contact courses, the minimum average ($\mathit{gpa}_{\min}$), prerequisites, among them the credit thresholds for admission to a thesis, progression gates and the one co-requisite we encoded. We established every shortfall of an encoding by reading the documents.

	A Python implementation of the calculus follows its definitions one by one and contains the main encodings of this section. Its tests search random instances for counterexamples to the main results of Sections~\ref{sec:calculus} to~\ref{sec:derivations}, and check that the encodings accept and reject the records they should. The implementation enumerates footprints, which is practical only for small records. For records of the size of a whole degree, satisfaction is also encoded as an answer set program, and the tests compare the two on random instances. Every lemma, theorem, proposition and corollary of Sections~\ref{sec:calculus} to~\ref{sec:derivations} is also proved in Lean~4~\cite{lean4}, from the definitions given here and with the library Mathlib~\cite{mathlib}.  The calculus, its definitions and the statements of the results are the author's. The author decided what the implementation and the formalization should cover, and directed their development. Claude (Anthropic) was used to write most of the Python code and the Lean files, and Lean checks the proofs. The code and the proofs are available at \url{https://doi.org/10.5281/zenodo.25780298}.

\begin{table}[ht]
\centering
\footnotesize
\begin{tabular}{lllll}
\toprule
Source & Abbr. & Country & Kind & Citation \\
\midrule
IIT Palakkad B.Tech.\ & B.Tech. & India & regulation & \cite{iitpkd-btech} \\
IIT Palakkad M.Tech.\ & M.Tech. & India & regulation & \cite{iitpkd-mtech} \\
IIT Palakkad M.Sc. & M.Sc. & India & regulation & \cite{iitpkd-msc} \\
MIT General Institute Requirements & MIT-GIR & USA & regulation & \cite{mit-girs} \\
MIT Course 6 catalog & MIT-6 & USA & catalog & \cite{mit-course6} \\
ETH Zurich, Informatik & ETH & Switzerland & regulation & \cite{eth-po} \\
Univ.\ Münster, Informatik & M\"unster & Germany & regulation & \cite{muenster-po} \\
Univ.\ Passau, Bachelor programs & Passau-R & Germany & regulation & \cite{passau-astupo} \\
Univ.\ Heidelberg, Informatik & Heidelberg & Germany & regulation & \cite{heidelberg-po} \\
Univ.\ Melbourne, BSc & Melbourne & Australia & course map & \cite{unimelb-map} \\
NUS, BComp (CS) & NUS & Singapore & regulation & \cite{nus-cs} \\
IIT Palakkad MCaM & MCaM & India & curriculum & \cite{iitpkd-mcam} \\
IIT Palakkad MSoCD & MSoCD & India & curriculum & \cite{iitpkd-msocd} \\
IIT Palakkad B.Tech.\ CSE & CSE & India & curriculum & \cite{iitpkd-btechcse} \\
IIT Palakkad B.Tech.\ DSE & DSE & India & curriculum & \cite{iitpkd-btechdse} \\
Univ.\ Passau, B.Sc.\ Informatik & Passau-C & Germany & curriculum & \cite{passau-curriculum} \\
\bottomrule
\end{tabular}
\caption{The corpus.}
\label{tab:corpus}
\end{table}

Every document above was fetched at an institutional or departmental URL, except the Melbourne guide, which we read in our own copy. Each is cited by its own section or article numbers where it has them. The Melbourne document~\cite{unimelb-map} is a course-planning guide that refers students to the University Handbook for the course requirements. Tables~\ref{tab:coverage} and~\ref{tab:outside} summarize the findings.

\begin{table}[p]
\centering
\footnotesize
\renewcommand{\arraystretch}{0.62}
\setlength{\tabcolsep}{2.2pt}
\begin{tabular}{@{}p{5.95cm}cccccccccccccccc@{}}
\toprule
\begin{tabular}[b]{@{}l@{}}Finding\\ \quad(Section)\end{tabular} & \rotatebox{90}{B.Tech.} & \rotatebox{90}{M.Tech.} & \rotatebox{90}{M.Sc.} & \rotatebox{90}{MIT-GIR} & \rotatebox{90}{MIT-6} & \rotatebox{90}{ETH} & \rotatebox{90}{M\"unster} & \rotatebox{90}{Passau-R} & \rotatebox{90}{Heidelberg} & \rotatebox{90}{Melbourne} & \rotatebox{90}{NUS} & \rotatebox{90}{MCaM} & \rotatebox{90}{MSoCD} & \rotatebox{90}{CSE} & \rotatebox{90}{DSE} & \rotatebox{90}{Passau-C} \\
\midrule
\begin{tabular}[t]{@{}l@{}}Credited projection, best grade\\ \quad(\S\ref{sec:projection-finding})\end{tabular} &  & \hfull & \hfull &  &  &  & \hfull &  &  &  &  &  &  &  &  &  \\
\begin{tabular}[t]{@{}l@{}}Two cuts\\ \quad(\S\ref{sec:cuts-finding})\end{tabular} & \hfull &   &  & &  &  &  &  &  &  &  &  &  &  &  &  \\
\begin{tabular}[t]{@{}l@{}}No double counting; $\eqrel$ and $\simrel$\\ \quad(\S\ref{sec:nodouble-finding})\end{tabular} & \hfull &  &   &  & \hfull & \hfull &  & \hfull & \hfull &  &  &  &  & \hfull & \hfull &  \\
\begin{tabular}[t]{@{}l@{}}Stacked bounds, count and credit\\ \quad(\S\S\ref{sec:bounds-finding}, \ref{sec:nus-finding}, \ref{sec:curricula-findings})\end{tabular} & \hfull & & &  &  & \hfull & \hfull &  & \hfull & \hfull & \hfull &  &  &  &  & \hfull \\
\begin{tabular}[t]{@{}l@{}}Footprint named by the student\\ \quad(\S\ref{sec:footprint-finding})\end{tabular} &  &  &  &  &  & \hfull &  &  &  &  &  &  &  &  &  & \hfull \\
\begin{tabular}[t]{@{}l@{}}Zero-credit work compelled by count\\ \quad(\S\ref{sec:windows-finding})\end{tabular} & \hfull & \hfull & \hfull &  &  &  &  &  &  &  &  &  &  &  &  &  \\
\begin{tabular}[t]{@{}l@{}}Prerequisites and co-requisites\\ \quad(\S\S\ref{sec:chain-finding}, \ref{sec:nus-finding})\end{tabular} &  &  &  &  & \hfull &  & \hfull & \hfull & \hfull &  & \hhalf &  &  &  &  & \hfull \\
\begin{tabular}[t]{@{}l@{}}Attempt limits; improvement\\ \quad(\S\ref{sec:attempts-finding})\end{tabular} & \hhalf &  &  &  &  & \hfull & \hfull & \hfull & \hfull &  &  &  &  &  &  & \hfull \\
\begin{tabular}[t]{@{}l@{}}Average over the best footprint,\\ averaging rules\\ \quad(\S\ref{sec:cgpa-finding})\end{tabular} & \hhalf & \hhalf & \hhalf &  &  &  & \hhalf &  & \hhalf &  &  &  &  &  &  & \hfull \\
\begin{tabular}[t]{@{}l@{}}Honors as an extension\\ \quad(\S\ref{sec:honors-finding})\end{tabular} & \hfull &  &  &  &  &  &  &  &  &  &  &  &  & \hfull &  &  \\
\begin{tabular}[t]{@{}l@{}}Double major, dual degree\\ \quad(\S\ref{sec:doublemajor-finding})\end{tabular} & \hfull &  &  &  &  &  &  &  & \hfull &  &  &  &  &  &  &  \\
\begin{tabular}[t]{@{}l@{}}Waivers, background-dependent demands\\ \quad(\S\S\ref{sec:waiver-finding}, \ref{sec:nus-finding}, \ref{sec:curricula-findings})\end{tabular} &  &  &  &  &  & &  &  &  &  & \hhalf & \hfull &  &  &  &  \\
\begin{tabular}[t]{@{}l@{}}Achievement read, not spent\\ \quad(\S\S\ref{sec:bounds-finding}, \ref{sec:waiver-finding}, \ref{sec:nus-finding}, \ref{sec:curricula-findings}, \ref{sec:div-double})\end{tabular} &  &  &  & \hhalf &  & \hfull &  &  &  &  & \hfull & \hfull &  &  &  &  \\
\begin{tabular}[t]{@{}l@{}}Curriculum \\ \quad(\S\ref{sec:curricula-findings})\end{tabular} & \hfull &  &  &  &  &  &  &  &  &  &  & \hfull & \hfull & \hfull &  & \hfull \\
\begin{tabular}[t]{@{}l@{}}Breaks and summer terms\\ \quad(\S\ref{sec:terms-finding})\end{tabular} & \hhalf & \hhalf & \hhalf &  &  &  &  &  &  &  &  &  &  &  &  & \\
\bottomrule
\end{tabular}
\caption{Constructs of the calculus and the documents of the corpus that state them. \hfull\ encoded, \hhalf\ encoded after reformulation, blank where we record no finding. The documents are those of Table~\ref{tab:corpus}, under its abbreviations, and the text of each section cites the clauses. The averaging rules of R24.4 and its M.Tech.\ and M.Sc.\ counterparts are encoded but are not monotone (Section~\ref{sec:div-average}). Of the curricula, only Computer Science and Engineering is checked to refine its regulation (Example~\ref{exa:running}).}
\label{tab:coverage}
\smallskip
\setlength{\tabcolsep}{2.2pt}
\begin{tabular}{@{}p{5.95cm}cccccccccccccccc@{}}
\toprule
\begin{tabular}[b]{@{}l@{}}Finding\\ \quad(Section)\end{tabular} & \rotatebox{90}{B.Tech.} & \rotatebox{90}{M.Tech.} & \rotatebox{90}{M.Sc.} & \rotatebox{90}{MIT-GIR} & \rotatebox{90}{MIT-6} & \rotatebox{90}{ETH} & \rotatebox{90}{M\"unster} & \rotatebox{90}{Passau-R} & \rotatebox{90}{Heidelberg} & \rotatebox{90}{Melbourne} & \rotatebox{90}{NUS} & \rotatebox{90}{MCaM} & \rotatebox{90}{MSoCD} & \rotatebox{90}{CSE} & \rotatebox{90}{DSE} & \rotatebox{90}{Passau-C} \\
\midrule
\begin{tabular}[t]{@{}l@{}}Averages not over a footprint\\ \quad(\S\S\ref{sec:cgpa-finding}, \ref{sec:nus-finding}, \ref{sec:div-average})\end{tabular} & \hnone & \hnone & \hnone &  &  &  & \hnone &  & \hnone &  & \hnone &  &  &  &  &  \\
\begin{tabular}[t]{@{}l@{}}Bounds on what is taken\\ \quad(\S\ref{sec:div-taken})\end{tabular} & \hnone & \hnone & \hnone &  &  &  &  &  &  &  &  &  &  &  &  &  \\
\begin{tabular}[t]{@{}l@{}}Demands spanning labels\\ \quad(\S\S\ref{sec:curricula-findings}, \ref{sec:div-spanning})\end{tabular} & \hnone & \hnone & \hfull\,\hnone & \hhalf &  &  &  &  &  &  &  &  & \hnone &  &  &  \\
\begin{tabular}[t]{@{}l@{}}Deliberate double counting\\ \quad(\S\ref{sec:div-double})\end{tabular} & \hnone &  &  & \hhalf &  &  &  &  &  &  &  &  &  &  &  &  \\
\begin{tabular}[t]{@{}l@{}}Bounds on refinement\\ \quad(\S\ref{sec:div-refine})\end{tabular} & \hnone &  &  &  &  &  &  &  &  &  &  &  &  &  &  &  \\
\begin{tabular}[t]{@{}l@{}}Progression gates and deadlines\\ \quad(\S\S\ref{sec:windows-finding}, \ref{sec:gates-finding})\end{tabular} & \hnone & \hnone & \hnone & \hnone &  & \hnone &  & \hnone & \hnone & \hnone &  &  &  &  &  & \hnone \\
\begin{tabular}[t]{@{}l@{}}Rules on examinations\\ \quad(\S\ref{sec:attempts-finding})\end{tabular} &  &  &  &  &  & \hnone & \hnone & \hnone & \hnone &  &  &  &  &  &  &  \\
\begin{tabular}[t]{@{}l@{}}External competencies\\ \quad(\S\ref{sec:waiver-finding})\end{tabular} &  &  &  &  &  &  & \hnone & \hnone & \hnone &  &  &  &  &  &  &  \\
\begin{tabular}[t]{@{}l@{}}Decisions of an authority\\ \quad(\S\S\ref{sec:doublemajor-finding}, \ref{sec:waiver-finding}, \ref{sec:terms-finding})\end{tabular} & \hnone & \hnone & \hnone &  &  &  &  &  &  &  &  & \hnone &  &  &  &  \\
\begin{tabular}[t]{@{}l@{}}Units finer or coarser than a course\\ \quad(\S\S\ref{sec:nodouble-finding}, \ref{sec:bounds-finding})\end{tabular} &  &  &  &  &  &  &  &  & \hnone &  &  &  &  & \hnone & \hnone &  \\
\bottomrule
\end{tabular}
\caption{Kinds of clause that the language does not carry, and the documents of the corpus that state them. \hnone\ marks a clause outside the language. A \hfull\ or \hhalf, as in Table~\ref{tab:coverage}, marks a document that states such a clause in a form the language carries, directly or after reformulation.}
\label{tab:outside}
\end{table}

	\subsection{Findings by construct}
	\label{sec:confirms}

	\subsubsection{The credited projection}
	\label{sec:projection-finding}
	
	IIT Palakkad's M.Tech.\ (R7.4) and M.Sc.\ (R6.4) regulations~\cite{iitpkd-mtech,iitpkd-msc} say that a course enters the average at most once, however many times it was registered, and at its best grade, which is $\credited{T}$. The B.Tech.\ regulation~\cite{iitpkd-btech} states no such rule, and its R24.3 does not say how a course registered more than once enters the average.
	
	Münster \S16(5)(a)~\cite{muenster-po} states the second half of that rule. A student may retake at most two passed examinations solely to improve the grade, the project seminar and the final module excepted, and the better grade counts. The cap is a budget of two across the program apart from the minor (\S16(5)(b)), and it may not be spent twice on the same examination. A retake uses up the budget even when it is passed, so passing one examination again can withdraw the retake of another, and no monotone attempt rule expresses it.
	
	\subsubsection{The two cuts}
	\label{sec:cuts-finding}
	
	IIT Palakkad B.Tech.\ R2.5~\cite{iitpkd-btech} asks for \textit{Good} or \textit{Very Good} attendance in a prerequisite course, and R13.5 awards grade $\mathrm{W}$ for
	attendance below 85\%, unless the Dean permits the student to sit the examination. A student who fails the examination receives $\mathrm{U}$ and may still progress, so a prerequisite $\{\{c\}\}$ is met through $c \in \satset(T)$. The encoding needs $\Passing \subsetneq \Sitting$, with $\mathrm{U} \in \Sitting$ and $\mathrm{W} \notin \Sitting$. The encoding does not cover a student whom the Dean permits to sit the examination, who may hold $\mathrm{U}$ or a passing grade without the attendance that R2.5 asks. The M.Tech.\ and M.Sc.\ regulations~\cite{iitpkd-mtech,iitpkd-msc} ask instead that a prerequisite be successfully completed (R4.5.4), that is, passed with its credit earned (R4.5.2), which is the encoding with $\Sitting = \Passing$.
	
	\subsubsection{No double counting}
	\label{sec:nodouble-finding}
	
  	Passau, ETH and Heidelberg state the principle that $\sep$ enforces. Passau \S16(1)~\cite{passau-astupo} does not permit credits to be obtained multiple times for the same courses, and its next sentence leaves $\eqrel$ to the examination board, which determines, after hearing the lecturer concerned, which courses count as the same. ETH Art.~38(5)~\cite{eth-po} provides that credits from a single learning unit may neither be split nor counted more than once within the degree, and Art.~38(6) bars credit already counted toward a Bachelor's degree from being counted again toward an ETH Master's degree. Heidelberg states it for two areas. Annex~1~B \cite{heidelberg-po} lets a student carry up to two Bachelor seminars out of the compulsory area and into the elective area, and then rules out recognizing those modules in the compulsory area as well. IIT Palakkad B.Tech.\ R2.13~\cite{iitpkd-btech} states it for one case, barring from a minor the credits that count toward a student's major core and major electives. The same clause lets the twelve credits of a minor count within the degree total, and the regulation states no general prohibition.
	
	The B.Tech.\ curricula in Computer Science and Engineering~\cite{iitpkd-btechcse} and in Data Science and Engineering~\cite{iitpkd-btechdse} share courses across their cores by number in both directions, CS2020A in the second and DS2020 in the first, and for those $\eqrel$ is the identity. Data structures and algorithms, however, is taught under two different numbers. CS2030 has three credits, with the two-credit laboratory CS2130 beside it, and DS2030 has five credits, with the laboratory inside it. The contents overlap, and by institute practice, which no document of the corpus states, no two courses counted toward a degree requirement may be similar. The regulation speaks of a similar course only in R2.10, which bars an online course while a similar course is offered at the institute, except for a student permitted to be away from it. The institute's practice is $\simrel(\mathrm{CS2030}, \mathrm{DS2030})$, a condition on what is counted, because the two courses differ in credits and Assumption~\ref{asm:coherence}(c) then forbids declaring them $\eqrel$-equivalent. The content of DS2030 also corresponds to the pair CS2030 and CS2130 and to neither course alone, a correspondence between a course and a set that a relation on courses such as $\eqrel$ does not express. The corpus itself states such a pair of similar courses, since MIT's Course 6 catalog~\cite{mit-course6} does not give credit for both 6.1000, of twelve units, and 6.100B, of six.

	R2.15 demands the Program Major Core of both disciplines (Section~\ref{sec:doublemajor-finding}). Each core weighs exactly its stated total, 44 credits in the first curriculum and 43 in the second, and every core course is therefore compelled. A merge of the two keeps both cores at $\mathit{PMC}$, as $\Phi_{p}(\mathit{PMC}) \sep \Phi_{s}(\mathit{PMC})$. It demands CS2030 in one core and DS2030 in the other, which no footprint contains together, and it demands CS2020A and DS2020 twice, once in each core, so no record satisfies the merge as encoded and no state is feasible for it. Records satisfy it when one of the two similar courses is accepted for the other and each shared course is counted in both cores. The first of these would extend $\eqrel$ to sets, as just described, and the second is the deliberate double counting of Section~\ref{sec:div-double}. 
    
    By departmental practice, which R2.15 does not state, a double-major student counts DS2030 toward the Data Science core and replaces CS2030 and CS2130 in the Computer Science core by at least five credits of major electives. A competency among the reads states this without extending $\eqrel$. Let $\simrel(\mathrm{CS2130}, \mathrm{DS2030})$ hold as well, and let $k_{\mathrm{DSA}}$ be earned by passing both CS2030 and CS2130 or by passing DS2030, that is, $\dem(k_{\mathrm{DSA}}) = \mathsf{Mandatory}(\{\mathrm{CS2030}, \mathrm{CS2130}\}) \vee \mathsf{NCourses}(1, \{\mathrm{DS2030}\})$. The Computer Science curriculum has $k_{\mathrm{DSA}}$ among its reads, and its core carries, in place of the two courses, $\mathsf{Exactly}(5, \{\mathrm{CS2030}, \mathrm{CS2130}\}) \vee \Gather(S_{\mathit{PME}}, 5, 9, \creditm)$, in which the ceiling of 9 keeps the core within the 48 credits of $\Sigma(\mathit{PMC})$. The whole core sits beneath one bound $\Allowance(S_{\mathit{PMC}} \cup S_{\mathit{PME}}, 44, 48, \creditm, \cdot)$, with which it refines $\Sigma(\mathit{PMC})$. A student of the Computer Science major alone earns $k_{\mathrm{DSA}}$ by the two courses, which also pay for the first branch, and one who has passed DS2030 can take the second branch as well. In the double major, DS2030 is spent at the Data Science core and read for $k_{\mathrm{DSA}}$, and the Computer Science core takes five elective credits. A record that satisfies the merge then satisfies the Computer Science curriculum itself. The encoding leaves the shared courses CS2020A and DS2020 as they were, demanded once in each core, so the merge stays unsatisfiable until one core gives them up.

	A student who has passed CS2030 may still register for DS2030, and the two then never count together. Read as a bar on registration, the institute's rule would be a bound on what is taken, under which Lemma~\ref{lem:safety} fails (Section~\ref{sec:div-taken}).
	
	\subsubsection{Bounds}
	\label{sec:bounds-finding}
	
	ETH Art.~37~\cite{eth-po} nests four lower bounds. At least 45 of a possible 52 credits must come from the \emph{Grundlagenfächer} $S_{\mathrm{GF}}$, and Art.~35(7)(a) additionally requires every learning unit of that category to be taken and its assessment sat. At least 32 credits must come from the \emph{Kernfächer}, drawn from at least two of the three specializations $S_{1}, S_{2}, S_{3}$ into which Art.~21 groups them. With $R$ the slot of the \emph{Kernfächer}, this is the disjunction over the three pairs $i < j$ of $\Allowance(S_{i}, 1, \infty, \countm, \Allowance(S_{j}, 1, \infty, \countm, R))$. At least 84 credits must come from those two categories together. The super-category \emph{Hauptfächer}, which comprises the \emph{Grundlagenfächer}, the \emph{Kernfächer} and the \emph{Wahlfächer}, must supply 96 inside a degree total of 180 (Art.~11(1)). The \emph{Wahlfächer} carry no minimum of their own but take up the difference between 84 and 96, and Art.~37(3)(b) leaves the student free to close that gap with further \emph{Kernfächer} instead. The four pools are laminar, that is, any two are nested or disjoint, so the bounds form a stack. Art.~35(7)(a) is a condition on the attended cut, $S_{\mathrm{GF}} \eqsub \satset(T)$, stated by placing the courses of $S_{\mathrm{GF}}$ among the reads of the regulation. Every record that satisfies it has sat all its courses, 52 credits, while a footprint needs only 45.

	Münster \S7 and \S16(1)~\cite{muenster-po} require at least 6 credits in each of two named elective baskets, \emph{Praktische Informatik} and \emph{Formale Methoden}. The Passau curriculum~\cite{passau-curriculum} and IIT Palakkad B.Tech.\ R2.5~\cite{iitpkd-btech} each state a two-bound slot (Sections~\ref{sec:curricula-findings} and~\ref{sec:div-spanning}).
	
	IIT Palakkad B.Tech.\ R2.10~\cite{iitpkd-btech} bounds a category from above by the provenance of the work. Across the program at most three credits of Program Major Elective and three of Open Elective may be taken as online MOOC or NPTEL courses, and these do not enter the CGPA. With $S_{\mathrm{MOOC}}$ the approved online courses, the second of these is
		\[
		\Allowance\big(\mathcal{C},\, 15,\, 15,\, \creditm,\ \Allowance(S_{\mathrm{MOOC}},\, 0,\, 3,\, \creditm,\ \Draw(\mathcal{C}))\big) ,
		\]
		a ceiling on part of a slot whose floor is stated for the whole. The regulation's bound stays outermost, as refinement requires. The clause caps what a student may \emph{register for}, which Section~\ref{sec:div-taken} treats as the sign of a bound outside the language. We nevertheless read it here as a cap on credited online work, because its own example speaks of what a student may credit, R2.7 bounds surplus separately and a further online course can only be surplus. R2.10 also limits the online and co-curricular electives outside the Program Major Electives that count toward credit and not toward the CGPA to one course or three credits, of which the formula states the three credits for online open electives. The exclusion of the online courses from the average is the averaging rule $\mathcal{V}(W) = \{W_{\ell} \setminus W{\dres}S_{\mathrm{MOOC}}\}$. The co-curricular courses leave it in the same way.
	
	The corpus also states a bound whose measure differs from that of the slot carrying it. IIT Palakkad's M.Tech.\ R2.2.6 and M.Sc.\ R2.2.6~\cite{iitpkd-mtech,iitpkd-msc}, drafted together, let a program allow its students to credit at most two courses targeted at the undergraduate level, spread across program core and program electives. The categories are denominated in credits, whereas the bound is a count and the two courses need not weigh the same, so no credit bound states it and count mode on the categories would discard their credit demands. Over a requirement $R$ for the two categories it would be $\Allowance(S_{\mathrm{UG}}, 0, 2, \countm, R)$, with $S_{\mathrm{UG}}$ the undergraduate courses, the case that the $\mode$ of an $\Allowance$ serves. The clause bounds what may be credited, since R4.1.5 exempts the nine additional credits from it, so it lies inside the language, but it straddles two labels, and Section~\ref{sec:div-spanning} records that such a demand cannot be placed.
	
	Heidelberg states bounds of this kind inside a single slot. Annex~1~B~\cite{heidelberg-po} fixes the computer-science elective area $S_{\mathit{WI}}$ at 22 credits and then caps three of its sub-pools separately, at most two elective modules from the Master's program in Data and Computer Science ($S_{\mathrm{mdcs}}$), at most two Bachelor seminars carried across from the compulsory area ($S_{\mathrm{sem}}$) and at most 16 credits from the subject modules of the Mathematics Bachelor ($S_{\mathrm{math}}$), as
		\[
		\begin{aligned}
		&\Allowance\big(S_{\mathrm{math}}, 0, 16, \creditm,\
		\Allowance(S_{\mathrm{mdcs}}, 0, 2, \countm, \\
		&\qquad \Allowance(S_{\mathrm{sem}}, 0, 2, \countm,\
		\mathsf{Exactly}(22, S_{\mathit{WI}})))\big) .
		\end{aligned}
		\]
		Unlike the bound of R2.2.6, these bounds lie within one label, so the calculus can place these bounds as well as express their measures.
	
	The bounds in the corpus are not always laminar. Melbourne's course map~\cite{unimelb-map} states nearly every requirement in subjects and in points together, one standard subject being 12.5 points. Science subjects are bounded between 18 and 20 and breadth subjects between 4 and 6 within a total of 24, and level-one study is capped at 125 points, that is, ten subjects, across the degree. Science and breadth partition the degree, while level-one work is drawn from both, so the level-one cap crosses that partition. With $S_{\mathrm{sci}}$, $S_{\mathrm{bre}}$ and $S_{1}$ the three pools,
		\[
		\begin{aligned}
		&\Allowance\big(S_{\mathrm{sci}}, 18, 20, \countm,\
		\Allowance(S_{1}, 0, 10, \countm, \\
		&\qquad \Allowance(S_{\mathrm{bre}}, 4, 6, \countm,\
		\Gather(S_{\mathrm{sci}}\cup S_{\mathrm{bre}}, 24, 24, \countm)))\big)
		\end{aligned}
		\]
		states the four demands together, since each $\Allowance$ reads the same footprint through its own pool, whether or not the pools nest.
	
	Heidelberg supplies a second family of crossing pools. The twenty credits of \emph{Übergreifende Kompetenzen} of Annex~1~D~\cite{heidelberg-po} are assembled by Annex~3 from four credits inside the compulsory \emph{Anfängerpraktikum}, two inside the compulsory \emph{Bachelorseminar}, six inside the application area of Annex~1~C, and eight chosen freely. The pool crosses both the compulsory and the application-area pools, which a stack of bounds carries. The encoding fails on granularity, since the shared credit is a fraction of a module and an enrollment of a footprint carries the whole $\Gamma_{\creditm}$ of its course. The shared credit is counted once in the total, since \S3(2) allots Informatik 100 credits, whereas the Informatik modules of Annex~1 sum to 106, of which six lie inside the two compulsory modules. The two compulsory modules enter the final grade at their full credit, while \S4(4) keeps \emph{Übergreifende Kompetenzen} out of that calculation. 
	
	\subsubsection[The footprint named by the student]{The footprint named by the student}
	\label{sec:footprint-finding}
	
	ETH's diploma request (Art.\ 38)~\cite{eth-po} lists the successfully completed coursework that should count toward each category, which the calculus models as choosing a footprint $W \in \mathcal{W}(T,B,\Phi)$ (Definition~\ref{def:cgpa}) at graduation. A maximum of 190 credits can appear on the certificate, and the rest is listed on an addendum to it. ETH delegates the choice to the student, and so does the Passau curriculum~\cite{passau-curriculum}, under which a student who completes more elective modules than required must state which of them are to enter the final grade. 
	
	\subsubsection[Deadlines and zero-credit compulsory work]{Deadlines and zero-credit compulsory work}
	\label{sec:windows-finding}
	
	The corpus states two start deadlines on a first attempt at credit-bearing work, both on the Heidelberg Bachelor's thesis, which carries twelve credits. \S17(3)~\cite{heidelberg-po} requires the thesis to be begun no later than the semester after the result of the last coursework is announced, and \S3(10) requires it to be registered within five semesters of the end of the standard period of study, where registration counts as its start (\S17(5)). \S3(10) asks in the same clause that the coursework be complete by that term. Heidelberg \S18(5) and Passau \S21(9)~\cite{passau-astupo} set further ones for repeating a failed thesis, of six and three months. Heidelberg \S14(4) and Passau \S9(4)--(5) also set times within which a failed examination is to be repeated. The other deadlines in the corpus are completion deadlines, most of which fall on examinations, on particular foundation modules and on zero-credit items. Those on credited work in general are the credit thresholds and time limits of Section~\ref{sec:gates-finding}. IIT Palakkad B.Tech.\ R2.5~\cite{iitpkd-btech} requires the National Service Scheme (NSS) or its sports counterpart to be completed in the first year and the English course within two semesters, none of them carrying credit. Heidelberg \S3(7)--(8)~\cite{heidelberg-po} requires the orientation examination, passed by completing the compulsory introductory module on practical computer science, by the end of the third semester. ETH Art.~30~\cite{eth-po} requires the basic examination within four semesters. Art.~29 places that examination on the foundation-year category, and Art.~31 passes it block by block on a weighted average. A requirement reads which courses were passed and not when, so the language states no deadline of any kind, and we treat the deadlines and their sanctions as progression gates (Section~\ref{sec:gates-finding}). A bound on the first attempt at each course of the footprint would be upward closed, and the metatheory would allow it. We leave it out because only one clause of the corpus, \S3(10), sets a start deadline by a fixed term, and its sanction is itself a gate.
	
	By R2.5 and R19.2, NSS is graded Y or N and stays out of the average. Carrying no credit, NSS is compelled by $\mathsf{Mandatory}$, a bound on $\Gamma_{\countm}$, and by no bound on $\Gamma_{\creditm}$. M.Tech.\ and M.Sc.\ R2.2.4 do the same for a compulsory internship.
	
	\subsubsection{A prerequisite chain}
	\label{sec:chain-finding}
	
	MIT's Course 6 catalog~\cite{mit-course6} gives a chain with two disjunctive prerequisites. 6.1210 (Introduction to Algorithms) requires 6.100A together with either 6.1200 (Mathematics for Computer Science) or the shorter 6.120A combined with one of four named probability or statistics subjects. Under a grade scale with $\Passing \subsetneq \Sitting$, a subject failed with an attended grade is in $\satset(T)$ and meets a prerequisite that names it. We did not establish whether MIT counts a failed subject toward a prerequisite, and an encoding in which it does not takes $\Sitting = \Passing$ for MIT. Writing $\mathit{probability}$ for a competency with $\dem(\mathit{probability}) = \mathsf{NCourses}(1, S_{\mathrm{prob}})$, with $S_{\mathrm{prob}}$ the four named subjects, $\pre(\text{6.1210})$ is $\{\{6.100\mathrm{A}\}, \{6.1200, 6.120\mathrm{A}\}, \{6.1200, \mathit{probability}\}\}$, the catalog's nested disjunction distributed into conjunctive form. The competency, being demonstrated, asks that one of the four subjects be passed, whereas a subject that a clause names need only be attended. 
	
	6.1220 (Design and Analysis of Algorithms) requires 6.1200 and 6.1210, with no alternative. A further subject, 6.1420, requires 6.1200 and 6.1210 together with one of three theory subjects, so that $\pre(\text{6.1420}) = \{\{6.1200\}, \{6.1210\}, \{6.1220, 6.1400, 18.404\}\}$. Together these give a chain four courses deep.

	Three regulations admit a student to the Bachelor's thesis at 120 credits, Heidelberg \S15(2)~\cite{heidelberg-po}, Passau \S20(1)~\cite{passau-astupo} and Münster \S11(3)~\cite{muenster-po}. The Passau curriculum~\cite{passau-curriculum} repeats the rule. A competency $k$ with $\dem(k) = \mathsf{AtLeast}(120, \mathcal{C})$, as a prerequisite of the thesis, states it.
	
	\subsubsection{Attempt limits}
	\label{sec:attempts-finding}
	
	Münster \S16(2)--(2c)~\cite{muenster-po} permits three attempts at each examination of a compulsory module and two at each examination of an elective module in the two baskets, with named exceptions. \S16(2a) adds a conditional attempt, an oral supplementary examination sat before the second resit of a written compulsory-module examination is failed, which returns only a bare pass or a fail. A module is definitively failed as soon as one of its examinations is failed with its attempts exhausted (\S16(2)), or, for a module with several examinations, when the attempts are exhausted without a sufficient module grade (\S16(2b)).
	
	Passau \S9(4)--(6)~\cite{passau-astupo} permits two resits per module, while a failed thesis may be repeated once (\S21(9)). Separately, \S9(7) treats failure to complete the degree within eight semesters as the first failed attempt at the degree itself and allows a second attempt extending to semester ten. These are attempts at the degree and not at a course, so the counting rule does not count them.
	
	Heidelberg \S4(2)~\cite{heidelberg-po} grades the consequence of \emph{definitive} failure by the module's kind. A compulsory module costs the right to examination, a compulsory elective does the same unless the handbook names a compensation route, and a free elective costs nothing until every alternative is exhausted. \S14 sets the resit budget that makes a failure definitive. It allows one resit of an examination as a rule (\S14(2)) and three for the \emph{Grundlagen} modules of Annex~1~A or 5~A (\S14(3)). On written application in exceptional cases, it allows a second resit for at most three modules across the program, excluding the thesis (\S14(5)). That last allowance is a count over a program denominated in credits, but it bounds attempts and so bears on the attempt rule and not on the $\mode$ of a bound.
	
	ETH Art.~31~\cite{eth-po} budgets by block. Each block of the basic examination may be repeated once, the resit covering every examination in the block and not only those failed. Outside the basic examination a failed assessment may be repeated once unless the department or institution offering it provides otherwise (Art.~35(5)). There is no grade improvement (Art.~35(6)).
	
	The attempt rule models the per-course budgets among these as restrictions on registration and not as degree requirements. Once the counting rule, which counts over the $\eqrel$-class, allows no further attempt for a compulsory course $c$, $c$ and every course equivalent to it leave $\avail(T,B,\tau)$, and, if none of them has been passed, a plan must meet the slot with a course of its pool that is not equivalent to $c$, if there is one.
	
	Since the limit may depend on the course, the attempt rule can distinguish compulsory from elective modules, as Münster requires, and can fix Heidelberg's resit budgets by module kind. A module compulsory in one program and elective in another has one limit under the attempt rule of each curriculum. A limit on failed attempts that modules share is a monotone attempt rule. The second resit that Heidelberg \S14(5) allows for at most three modules is not, since passing one module at its second resit can withdraw that resit from another, and Lemma~\ref{lem:safety} fails under such a rule. No attempt rule expresses the graded consequences of definitive failure in Heidelberg \S4(2), which are sanctions.

	The regulations also differ on the unit of an attempt. Münster \S16(2) and Heidelberg \S14(2) budget attempts per examination (Heidelberg with module-level exceptions in \S14(3) and \S14(5)), and Passau \S9(4)~\cite{passau-astupo} per module, which is the unit the counting rule counts. The two differ whenever one module or block holds several examinations, which are sat and repeated together in a block of the ETH basic examination and have attempts of their own in the several Münster modules with two \emph{Modulteilprüfungen}.

	The Passau curriculum~\cite{passau-curriculum} states that repeating an examination to improve a mark is not possible, ETH Art.~35(6)~\cite{eth-po} rules out repeating an assessment that has been passed, and Heidelberg \S14(1)~\cite{heidelberg-po} says the same of a passed examination. Münster states the same rule as its default and allows the exceptions of \S16(5), the first of which Section~\ref{sec:projection-finding} describes. The Passau, ETH and Heidelberg rules correspond to an improvement condition that never holds.

	IIT Palakkad B.Tech.\ R23.4~\cite{iitpkd-btech} permits a student to repeat a successfully completed course only after taking all core and elective courses and still falling short of the required CGPA of 5.0. We read the first condition as $T,B \models \Phi$ for the curriculum $\Phi$ of the student, and the second as $\gpa_{\mathcal{V}}(T,B,\Phi) < \mathit{gpa}_{\min}$, the average of Definition~\ref{def:qualifies}, which leaves additional courses out. The clause also says that such students may be given options to select the courses considered for this average, which we do not encode beyond the choice of a footprint. The attempt rule does not tell equivalent courses apart, so in the model the repeat may also be in an equivalent course. 

	The rule of R23.4 has both conditions as its improvement condition, and it is not monotone, since passing another course can lift the average. It nevertheless makes the same states feasible as the attempt rule that consists of the counting rule and the improvement condition $T,B \models \Phi$ alone. The latter is monotone, by Theorem~\ref{lem:transfer} for the coursework and Lemma~\ref{lem:achmono} for the reads, and it satisfies Definition~\ref{def:improve}(ii) for the same reason, since a replacement can be undone. At a record that does not qualify, the two rules allow the same courses, since the average is below $\mathit{gpa}_{\min}$ whenever $\Phi$ is satisfied. A graduating plan under R23.4 is one under the monotone rule, which allows every repeat that R23.4 allows. Conversely, let $P_{1},\dots,P_{h}$ be a graduating plan under the monotone rule and let $i$ be the least index for which $T_{i}$ qualifies, which exists by (L4). Then $P_{1},\dots,P_{i}$ is a graduating plan under both rules, since no record before $T_{i}$ qualifies.

	A set that is admissible under R23.4 is admissible under the monotone rule, so Lemma~\ref{lem:safety} holds under R23.4 as well, for a monotone averaging rule such as $\gpa$ but not for the rules of R24.4 (Section~\ref{sec:cgpa-finding}). The same holds of the other results of Sections~\ref{sec:planning} and~\ref{sec:revision} on feasibility. Those on a given plan, the first claim of Proposition~\ref{prop:feasmono} and Propositions~\ref{prop:relax} and~\ref{prop:demrelax}, hold for the monotone rule only, since under a larger background, a lower minimum average or weaker demands a record can qualify earlier, and R23.4 then refuses a repeat that the plan places.

	\subsubsection{The average as a maximization}
	\label{sec:cgpa-finding}
	
	IIT Palakkad B.Tech.\ R24.4~\cite{iitpkd-btech}, M.Tech.\ R7.5 and M.Sc.\ R6.5~\cite{iitpkd-mtech,iitpkd-msc} leave one elective of a category out of the average, the one with the lowest grade among those without which the category still meets its minimum credit requirement. On the student's request the course whose exclusion gives the best average may be left out instead. The two rules differ when credits vary. With ten credits at grade point 9, a four-credit elective at 7 and a one-credit elective at 6, leaving out the lowest grade gives $118/14 \approx 8.43$, and leaving out the four-credit elective gives $96/11 \approx 8.73$.
	 Both are averaging rules, with $\mathcal{V}(W) = \{W_{\ell}\}$ for the footprints they admit and $\mathcal{V}(W) = \emptyset$ for all others. The rule on request admits $W$ when it leaves out at most one credited elective of each category. The default admits $W$ when it leaves out exactly the elective that the clause names in each category where it names one, and no other elective. The proviso that the category still meets its minimum is $T,B,W \models \Phi$. Both give an average only when some satisfying footprint holds all the student's credited electives but at most one in each category. Neither rule is monotone (Section~\ref{sec:div-average}). R24.3 (M.Tech.\ R7.3, M.Sc.\ R6.3) averages every completed elective, and an elective beyond the ceiling of its slot lies in no footprint.
	
	Heidelberg \S20(3)~\cite{heidelberg-po} lets students in the 100\%-subject component track request that up to two compulsory modules from Annex~1, excluding the Bachelor's thesis and Bachelor's
	Colloquium, be omitted from the 70\% component of the final grade. With $S_{H}$ these modules and the clause read as the average of the 70\% component, the rule is $\mathcal{V}(W) = \{\, (W_{\ell}{\dres}S_{70}) \setminus X : X \subseteq W_{\ell}{\dres}S_{H},\ |X| \le 2 \,\}$, where $S_{70} \supseteq S_{H}$ holds the modules of that component, the thesis and the Colloquium not among them, and no category minimum constrains the choice of $X$. The weights of 70\% and 30\% that join the two components are not expressed.
	
	Under the Passau curriculum~\cite{passau-curriculum}, for every module group except the computer-science electives, a student may nominate at most one examined module to be left out of the final grade. With $S_{\mathit{CS}}$ the computer-science electives and $t$ the thesis, which lies in no module group and always counts, the rule is $\mathcal{V}(W) = \{\, W_{\ell} \setminus X : X \subseteq W_{\ell},\ X{\dres}(S_{\mathit{CS}} \cup \{t\}) = \emptyset,\ |X{\dres}Q| \le 1 \text{ for every module group } Q \,\}$. The average $\gpa$ captures it only where the group's own credit minimum already makes the excluded module surplus. Neither this rule nor Heidelberg's is $\gpa$, since the module left out of the grade stays in the footprint.
	
	  Münster \S7a(6)~\cite{muenster-po} lets a student who might otherwise change minor subject complete a second minor instead, and \S17(5) provides that where more than one minor has been completed successfully, only the better minor grade enters the overall grade. A record with two minors, each a forty-credit block under \S7a(4), admits two footprints, and taking the better of them is the maximum in $\gpa$. The weights of \S17(7), which are not in proportion to the credits, are not expressed, nor is its mean over all the electives passed in a basket.

	\subsubsection{Honors as an extension with surplus}
	\label{sec:honors-finding}
	
	IIT Palakkad B.Tech.\ R2.12.2--R2.12.3~\cite{iitpkd-btech} ask for twelve additional credits of Program Major Electives beyond the ordinary degree requirement, and for a CGPA of at least 8.5 at graduation. The honors award asks $\qualifies(T,B,\Phi + \Phi^{H})$ with $\Phi^{H}(\mathit{PME}) = \mathsf{Exactly}(12, S_{\mathit{PME}})$, $\Phi^{H} = \mathbf{1}$ at every other label and no reads, and $\mathit{gpa}_{\min} = 8.5$ against 5.0 for $\Phi$ (R25.1), with the additional electives in the average. R2.12.1 also makes a consistently maintained CGPA of 8.5 the condition for opting for the honors courses, which start in the fifth semester, and this condition on the average is outside the language, like the gates of Section~\ref{sec:gates-finding}. A student who does not satisfy the honors condition still receives the standard degree, with the remaining electives listed as additional courses. The fallback is Proposition~\ref{prop:honours}, and the listing is the surplus. The remaining electives are surplus only where the best footprint for $\Phi$ leaves them out, since $\Phi(\mathit{PME})$ admits up to 63 credits, whereas R2.12.3 lists the electives with the lower grades. Both course plans of the curriculum~\cite{iitpkd-btechcse} carry an honors variant that is the same plan plus four three-credit Program Major Electives, taking the total from 144 to 156, as required by $\Phi + \Phi^{H}$. 
	
	\subsubsection{Double major and dual degree}
	\label{sec:doublemajor-finding}
	
	IIT Palakkad B.Tech.\ R2.15~\cite{iitpkd-btech} awards the second major solely on the basis of its Program Major Core, so $\mathcal{M} = \{\mathit{PMC}\}$ and the double major retains only $\Phi_{s} \dres (\mathcal{M},\mathcal{D}(\Phi_{s}))$. Heidelberg \S3(2) and \S3(4)~\cite{heidelberg-po}, by contrast, define a 50\%-subject-specific component track in which each of the two major subjects carries 74 credits. Both subjects must be entirely completed, together with 20 credits of \emph{Übergreifende Kompetenzen} and the thesis, which is written in the first major subject. Annexes~5 and~7 give each subject ten of the twenty cross-disciplinary credits. With $\mathcal{M} = \mathcal{L}$ each curriculum then carries its 74 subject credits and its own ten cross-disciplinary credits, and the thesis lies in the primary curriculum alone, so the merge demands each once. The two are curricula of one regulation, as a double major requires, when that regulation demands 74 subject credits and ten cross-disciplinary credits and has $\true$ at the label of the thesis. Then $\Phi_{s} \dres (\mathcal{M},\mathcal{D}(\Phi_{s})) = \Phi_{s}$ under the default $\mathcal{D}(\Phi_{s}) = \rlist(\Phi_{s})$, $\Omega = \mathbf{1}$ at every label and $\mathcal{O} = \emptyset$, and Lemma~\ref{lem:mergeprops}(b) gives $T,B \models \Phi_{p}$ and $T,B \models \Phi_{s}$, as \S3(4) requires. As in the 100\% track, some of the cross-disciplinary credits lie inside subject modules, two in the \emph{Bachelorseminar} and four in the \emph{Anfängerpraktikum} where it is chosen, so this encoding is subject to the limit of granularity of Section~\ref{sec:bounds-finding}. The merge construction captures both schemes, with $\mathcal{M} = \{\mathit{PMC}\}$ in the first and $\mathcal{M} = \mathcal{L}$ in the second. It awards the degree of the primary curriculum, which matches Heidelberg's rule that the first subject determines the degree (\S3(2)). R2.15 names its award a B.Tech.\ with double major and calls the discipline of admission the first major. 

	R2.15 also sets a double major at a minimum of 180 credits and draws the credits beyond the common categories and the two cores from major and open electives. Let $\Phi_{p}$ be the Computer Science and Engineering curriculum and $\Phi_{s}$ the Data Science and Engineering one, with $\Phi_{p}(\mathit{OE}) = \mathsf{Exactly}(15,\mathcal{C})$, since an open elective may be any course of the institute. The core of $\Phi_{s}$ weighs 43 credits, every footprint that satisfies it holds all its courses, and three of its five five-credit courses weigh 15 credits. Hence $\Psi_{\{\mathit{OE}\}}$ of Definition~\ref{def:doublemajor}, with $\Omega = \mathbf{1}$, absorbs $\{\mathit{OE}\}$ of $\Phi_{p}$. With no residual demand, the merge over $\mathcal{O} = \{\mathit{OE}\}$ asks for 172 credits, against 187 for the merge over $\emptyset$, and a student who satisfies either satisfies $\Phi_{p}$ by Proposition~\ref{prop:merge}. Both statements suppose that some record satisfies the merge, which for this pair needs the readings of Section~\ref{sec:nodouble-finding}, or the competency $k_{\mathrm{DSA}}$ given there with the shared courses demanded in one core only. Both totals add the weights that the curricula state for the two cores, and so count CS2020A and DS2020, of four credits each, in both. If one core gives them up without a replacement, each total falls by eight. R2.15 states a total and no residual demand. With $\Omega(\mathit{OE}) = \mathsf{Exactly}(8,\mathcal{C})$ the merge over $\{\mathit{OE}\}$ asks, by the same count, for 180 credits for this pair, and $\Psi_{\{\mathit{OE}\}}$ still absorbs $\{\mathit{OE}\}$ of $\Phi_{p}$. The same $\Omega$ gives other totals for other pairs, and therefore does not state R2.15's total, which spans labels (Section~\ref{sec:div-spanning}).

	R2.14 offers B.Tech.\ students a B.Tech.\ and M.Tech.\ dual degree, with two additional semesters and a total of 172 to 180 credits, of which at least 42 come from the M.Tech.\ program. Each dual degree has a Senate-approved curriculum. The credits from the B.Tech.\ program must include the institute core (42 credits), the Humanities and Social Sciences Electives (9), the Science and Mathematics Electives (6), at least 15 credits of Open Electives and the Program Major Core (42 to 48). The credits from the M.Tech.\ program may be split among institute core, program core, program electives, open electives and projects, with between 18 and 30 credits of projects, toward which only postgraduate project-based courses count. The clause states one total and divides it between the two programs, so we read the two shares as disjoint. In the dual degree $\Phi \merge_{\mathcal{O}} \Psi$, $\Phi$ is the B.Tech.\ curriculum, $\mathcal{O}$ is $\{\mathit{PME}, \mathit{PRJ}\}$, the labels of R2.5 that the five above leave out, and $\Psi$ what the dual-degree curriculum states beyond the five, with $\Gather(S_{\mathrm{PG}}, 18, 30, \creditm)$ at its project label for $S_{\mathrm{PG}}$ the postgraduate project-based courses. The exit that R2.14 allows, on completing all the requirements of the original B.Tech.\ program, is $\qualifies(T,B,\Phi)$, and courses taken toward $\Psi$ can be drawn for $\Phi$ wherever its pools admit them. The floor of 42 and the total of 172 to 180 span labels. The calculus does not model the conditions for admission to the dual degree, which are 108 credits earned in the first six semesters and a grade average of 8, followed by a selection by a faculty panel, nor the rule of R10.3 that the degree is awarded only after the end of the tenth semester.

	We read one dual-degree curriculum, for Data Science and Engineering with the M.Tech.\ in Data Science~\cite{iitpkd-dualds}, and the M.Tech.\ curriculum of the same school~\cite{iitpkd-mtechds}. Neither is counted in the corpus. The table of the dual degree keeps the five categories of R2.14 at the figures of the B.Tech.\ curriculum~\cite{iitpkd-btechdse}, with 43 credits of major core and 15 of open electives, and it has no B.Tech.\ project. Its remaining part $\Psi$ has the B.Tech.\ major electives and 42 postgraduate credits, namely 2 of institute core, 11 of program core, 9 of program electives and a project of 20. The M.Tech.\ curriculum has 56 credits, with 4 of institute core, 17 of program core, 9 of program electives, 6 of open or humanities electives and the same project. Since $\Psi$ keeps two categories of the M.Tech.\ curriculum whole but drops one and lowers two, it is not a restriction of that curriculum to a set of labels, and the M.Tech.\ regulation asks for at least 54 credits for its own award (R2.2.1), so a record that satisfies the dual degree need not satisfy an M.Tech.\ curriculum.

	The table states a total of 172 and lists 20 credits of major electives. Its rows give that total with 15, which is what the semester plan on the same page places, as five electives of three credits. We therefore take 15, the floor of R2.5, as the figure of the dual degree, against 20 in the B.Tech.\ curriculum. A student who exits must still meet the 20 credits of major electives of $\Phi$, five beyond the 15 of the dual degree, and its project. So $\Psi$ absorbs $\mathcal{O}$ of $\Phi$ only if postgraduate courses lie in the pools of its major electives and its project, and otherwise the dual degree does not imply the exit.

	\subsubsection{Waivers}
	\label{sec:waiver-finding}
	
	The curriculum of the M.Tech.\ in Computing and Mathematics~\cite{iitpkd-mcam} states a waiver of the form $\mathsf{Waivable}$. It provides that a student who has already credited one or more courses of similar content to core courses prescribed here, at a grade equivalent to B (8 on a 10-point scale) or above, during a previous degree at another institution, may request that those core courses be replaced, whereupon the coordinating department may recommend additional elective courses in lieu of them. For courses completed in a previous degree at IIT Palakkad itself, the department recommends the electives irrespective of the grade, and in both cases the Dean (Academics) approves the change. With $S_{\mathrm{elec}}$ the elective pool of this curriculum and $k_{c}$ the competency of having credited content equivalent to a core course $c$ at B or above, or at any passing grade at IIT Palakkad, the clause for each core course $c$ that may be replaced is
	\[
	\begin{aligned}
	\mathsf{Waivable}(\Gamma_{\creditm}(c), \{c\}, k_{c}, S_{\mathrm{elec}}) \ ={}& \mathsf{Exactly}(\Gamma_{\creditm}(c),\{c\}) \\
	&\vee\ \big(\Prior(k_{c}) \sep \mathsf{Exactly}(\Gamma_{\creditm}(c),S_{\mathrm{elec}})\big).
	\end{aligned}
	\]
	We let the electives carry the credits of $c$, an amount the curriculum does not state. The condition $\Prior(k_{c})$ of the waiver spends nothing, and a student who scored below B at another institution has no $k_{c}$ in the background and is left with the first branch. The clause relies on the distinction between credit and achievement, for if the previous degree's courses were credited into the footprint, they would pay for the core and the additional electives would be surplus.
	
	Münster \S14(6)~\cite{muenster-po}, Heidelberg \S7(6)~\cite{heidelberg-po} and Passau \S8(3)~\cite{passau-astupo} all allow competencies acquired outside higher education to be credited for up to half of the degree, but these discharge the demand and do not move it to another pool, so they change the total and fall outside $\mathsf{Waivable}$. A demand $R$ is discharged by $R \vee \Prior(k)$. The cap of half the degree bounds the discharged credit across labels and is outside the language (Section~\ref{sec:div-spanning}). ETH Art.~37(3)(b)~\cite{eth-po} lets a student take further \emph{Kernfächer} in place of \emph{Wahlfächer}, which is membership in a union of pools and needs no waiver.
	
	\subsubsection{A focus area as an achievement}
	\label{sec:nus-finding}

	The National University of Singapore states the requirements of its Bachelor of Computing in Computer Science for each cohort~\cite{nus-cs}. Its 160 credits divide into a common curriculum of 40, unrestricted electives of 40 and program requirements of 80, the last comprising a foundation of nine named courses, a breadth-and-depth block of 32 credits and three mathematics courses. The breadth-and-depth block is a stack of bounds, with at least 12 credits at level 4000 or above, between 6 and 12 credits of industry experience, at most 12 credits of CP-coded courses apart from those, all within 32 credits of computing courses. The common curriculum carries a second stack, 12 credits of interdisciplinary and cross-disciplinary courses with at least two of the former and at most one of the latter. A rule that at least 80\% of the program requirements lie at levels 1000 to 4000 is a bound over the composition of the three parts, which the grammar admits because the three parts fall under one label. The page states the rule for the major of any Bachelor's program. Whether it binds here depends on how many of the credits required at level 4000 or above lie above level 4000, about which the encoding assumes nothing.

	 The rule that a student complete one of ten focus areas is encoded in Example~\ref{exa:focus}, by a competency among the reads. 

	Students without H2 mathematics must take a bridging course inside their unrestricted electives, which is a disjunction on the background in the pattern of $\mathsf{Waivable}$. A student with a grade average of 4.00 or higher, after 70\% of the credits, may replace industry experience by a dissertation, which conditions a demand on the average and is therefore outside the language. The further rule that the dissertation be passed for the highest honors classification can be stated as the demand of an honors award (Definition~\ref{def:honours}). The only co-requisite among the clauses we encoded (the MIT catalog states others) is that the software engineering course must be taken in the same semester as its communication course, which is stricter than our concurrent-or-earlier reading.

	\subsubsection{Encoding curricula}
	\label{sec:curricula-findings}
	
	Example~\ref{exa:running} encodes the credit headings of the B.Tech.\ regulation~\cite{iitpkd-btech} and the Computer Science and Engineering curriculum~\cite{iitpkd-btechcse} beneath it, and checks the refinement clause by clause. For the other curricula we encode the curriculum alone, or only its core in the case of Data Science and Engineering, and do not check it against its regulation. A curriculum whose requirement at a label is a separating composition or a choice, as in the two M.Tech.\ curricula below, refines a regulation that states a single bound at that label only when the composition is placed beneath a bound of its own, as the core with $k_{\mathrm{DSA}}$ is in Section~\ref{sec:nodouble-finding}.
	
	The M.Tech.\ in Computing and Mathematics~\cite{iitpkd-mcam} requires a Program Major Core of 19 credits from a pool of six courses weighing 23 credits. Four common courses account for 15 credits, while the remaining 4 credits must come from either
	\textit{Linear Algebra} or \textit{Theory of Computation}, depending on the student's entry background. A single requirement $\mathsf{Exactly}(19,S_{\mathrm{core}})$ does not capture this structure, because the four-credit surplus allows any one of the five four-credit courses to be omitted.
	
	Let $S_{0}$ denote the four common courses, $\mathrm{LA}$ and $\mathrm{ToC}$ the two remaining ones, and $k_{\mathrm{LA}}$ and $k_{\mathrm{ToC}}$ the competencies in their content, with $\dem(k_{\mathrm{LA}}) = \mathsf{NCourses}(1,\{\mathrm{LA}\})$ and $\dem(k_{\mathrm{ToC}}) = \mathsf{NCourses}(1,\{\mathrm{ToC}\})$. A student admitted with a mathematics background holds $k_{\mathrm{LA}}$ in $B$, and one admitted with a computer science background holds $k_{\mathrm{ToC}}$. With $S_{\mathrm{elec}}$ the elective pool of Section~\mbox{\ref{sec:waiver-finding}}, we encode the requirement and the reads as
	\[
	\begin{aligned}
	\Phi(\mathit{PMC}) ={}& \mathsf{Exactly}(15,S_{0}) \ \sep\ \Big(\mathsf{Exactly}(4,\{\mathrm{LA},\mathrm{ToC}\}) \\
	&\vee\ \big(\Prior(k_{\mathrm{LA}}) \sep \Prior(k_{\mathrm{ToC}}) \sep \mathsf{Exactly}(4,S_{\mathrm{elec}})\big)\Big), \qquad k_{\mathrm{LA}}, k_{\mathrm{ToC}} \in \rlist(\Phi).
	\end{aligned}
	\]
	A student with $k_{\mathrm{LA}} \in B$ must take Theory of Computation to hold $k_{\mathrm{ToC}}$, and vice versa. A student who holds neither passes both courses, and only one of them counts toward the core. By departmental practice, which the page does not state, a student may not take the course that the background already covers. That bar is a bound on what is taken, which Section~\ref{sec:div-taken} places outside the language, so the encoding admits that course and leaves it as surplus. By the same practice, a student who holds both competencies on admission, such as a student with a mathematics background who holds $k_{\mathrm{ToC}}$, takes four credits of electives in place of the course, which the second branch encodes. 
	
	The M.Tech.\ in System on Chip Design~\cite{iitpkd-msocd} also asks for 19 credits of core, but its pool weighs exactly nineteen credits, so $\mathsf{Exactly}(19,S_{\mathrm{core}})$ over its own core pool is faithful and compels all seven courses. The same curriculum states its elective and project categories as 6 or 9 credits against 24 or 21, the two pairings summing to thirty either way and, with the 19 credits of core and the eight of the remaining categories, the degree to 57. A three-credit Mini Project may stand in for the second Program Major Elective. The semester plan lists the choice as one row of the elective category, but its project rows sum to 21 credits and its elective rows to 9, so the pairing of 6 with 24 is reached only when the Mini Project counts as project work. We therefore place the Mini Project in the project pool, and the trade between the two categories is a choice between two whole paths. Under one label, with $S_{\mathit{PJ}}$ the project pool, it is
	\[
	\big(\mathsf{Exactly}(6,S_{\mathit{PME}}) \sep \mathsf{Exactly}(24,S_{\mathit{PJ}})\big)
		\ \vee\
		\big(\mathsf{Exactly}(9,S_{\mathit{PME}}) \sep \mathsf{Exactly}(21,S_{\mathit{PJ}})\big) .
	\]
	
	 The M.Tech.\ regulation~\cite{iitpkd-mtech} reports program electives and project work at separate labels, and a regulation joins its labels with $\sep$. Writing $\Phi(\mathit{PME}) = \mathsf{Exactly}(6,\cdot) \vee \mathsf{Exactly}(9,\cdot)$ and $\Phi(\mathit{project}) = \mathsf{Exactly}(24,\cdot) \vee \mathsf{Exactly}(21,\cdot)$ leaves the two branches uncorrelated, and a student drawing 6 elective credits against a 21-credit project satisfies both while falling three credits short of the degree. Correlating them is a demand spanning labels (Section~\ref{sec:div-spanning}).
	
	The Passau curriculum~\cite{passau-curriculum} states 132 compulsory credits across five module groups, and a two-bound elective slot of 18 credits, of which at least 15 come from computer-science electives and at most 3 from foreign-language training and key qualifications together. With $S_{\mathit{CS}}$ the elective computer-science pool and $S_{\mathit{K}}$ the joint language and key-qualification pool,
	\[
	\begin{aligned}
	\Phi(\mathit{elective}) ={}& \Allowance\big(S_{\mathit{CS}},\, 15,\, 18,\, \creditm,\
		\Allowance(S_{\mathit{K}},\, 0,\, 3,\, \creditm, \\
		&\qquad \Gather(S_{\mathit{CS}}\cup S_{\mathit{K}},\, 18,\, 18,\, \creditm))\big) .
	\end{aligned}
	\]
	
	A footnote of the curriculum says that key-qualification courses of more than three credits in total may lead a student to finish with more than 180 credits. A footprint holds a module whole, so no footprint that satisfies $\Phi(\mathit{elective})$ holds a single one of more than three credits, and the encoding counts none of its credits toward the slot. If the curriculum counts three of them, this is the limit of granularity that Section~\ref{sec:bounds-finding} records for Heidelberg.

	The curriculum also states a further elective subject of at least 18 credits, chosen from four listed areas or, on application, another approved one. This adds one more slot. A student who chooses Mathematics must have completed Analysis~I, Lineare Algebra~I and Einführung in die Stochastik among the compulsory modules, a condition that a competency among the reads can state. Compulsory work, the elective slot, the elective subject
	and the 12-credit thesis sum to at least the regulation's stated total of 180 credits.
	
	\subsubsection{The Potsdam example}
	\label{sec:potsdam}

    \begin{table}[t]
	\centering
		\small
	\begin{tabularx}{\textwidth}{>{\raggedright\arraybackslash}p{4.3cm}LL}
	\toprule
	Hahn et al.~\cite{hahn2024} & Meaning & Here \\
	\midrule
	$\mathtt{sum}(\mathtt{int}(H,s),c,\mathtt{bw},(L,U))$ & $L \le \sum_{m \in H \cap S} c(m) \le U$ & $\Allowance(H, L, U, \creditm, R)$ \\
	$\mathtt{sum}(\mathtt{int}(H,s),c,\mathtt{geq},L)$ & $L \le \sum_{m \in H \cap S} c(m)$ & $\Allowance(H, L, \infty, \creditm, R)$ \\
	$\mathtt{card}(\mathtt{int}(H,s),\mathtt{leq},U)$ & $|H \cap S| \le U$ & $\Allowance(H, 0, U, \countm, R)$ \\
	$\mathtt{subseteq}(A,s)$ & $A \subseteq S$ & $\Allowance(A, |A|, |A|, \countm, R)$, which over $\Draw(A)$ is $\mathsf{Mandatory}(A)$ \\
	$\mathtt{equal}(\mathtt{int}(s,F),E)$ & $S \cap F = E$ & $\Allowance(F, |E|, |E|, \countm, R)$ over a pool meeting $F$ in $E$ only \\
	module group & a set of modules & a pool $S \subseteq \mathcal{C}$ \\
	exogenous modules $E$ & imposed by a board & a pool fixed case by case; the slot is indexed by $E$ \\
	sequence $(S_{i})_{i}$ & a study plan & a graduating plan, Definition~\ref{def:plan} \\
	$\mathtt{sum}(\mathtt{before}(\cdot),c,\mathtt{geq},90)$ & credits before a module & a competency in $\pre$, via $\dem$ \\
	$\mathtt{empty}(\mathtt{int}(m(w),s(2k)))$ & season of a module, $M_{w} \cap S_{2k} = \emptyset$ & the offering, $M_{w} \cap \offered(\adm + 2j) = \emptyset$, and $M_{s} \cap \offered(\adm + 2j-1) = \emptyset$ for the summer modules, for a student whose first term is a winter semester \\
	\bottomrule
	\end{tabularx}
	\caption{The predicates of Hahn et al.\ against the constructs of the calculus. The first two columns keep their letters. $S$ is the set of modules of a study plan, written $s$ in their encoding, and $s(2k)$ its semester at position $2k$; $H$ and $A$ are sets of modules, $F$ is their group of foundational modules and $E$ the set of exogenous modules. In the third column $R$ is the requirement beneath the bound. Each bound there is read on the footprint, where theirs is read on all of $S$.}
	\label{tab:asp}
	\end{table}

	Table~\ref{tab:asp} sets the vocabulary of Hahn et al.~\cite{hahn2024} beside the constructs of the calculus, and the regulation of their Example~1 is encoded below. Write $G_{B}$, $G_{F}$, $G_{A}$ and $G_{P}$ for its module groups, $O = G_{F} \cup G_{A}$, $\mathcal{C}$ for the set of all modules, $\mathit{im}$ and $\mathit{msc}$ for the internship and the thesis, $\mathit{fm}_{1}$ for a foundational module, $E \subseteq G_{F}$ for the modules the examination board imposes, and $k_{90}$ for the competency with $\dem(k_{90}) = \mathsf{AtLeast}(90, \mathcal{C})$ and $\pre(\mathit{msc}) = \{\{k_{90}\}\}$. The global constraints (14)--(16) of their example, with the bounds (12) and (13), are one slot,
	\[
	\begin{array}{l}
	\Allowance\big(G_{B}, 27, 27, \creditm,\ \Allowance(O, 24, 24, \creditm,\ \Allowance(G_{P}, 24, 24, \creditm, \\
	\qquad \Allowance(\{\mathit{im}, \mathit{msc}\}, 2, 2, \countm, \\
	\qquad\qquad \Allowance(G_{F}, |E|, |E|, \countm,\ \mathsf{Exactly}(120, (\mathcal{C} \setminus G_{F}) \cup E))))\big)\big) ,
	\end{array}
	\]
	and the temporal constraint (20) is the prerequisite of the thesis. Their study plan satisfies this slot with $E = \{\mathit{fm}_{1}\}$, and the thesis is eligible in its fourth semester, when 90 credits precede it. The season constraints (18) and (19) keep the winter modules $M_{w}$ out of the even positions of a study plan and the summer modules $M_{s}$ out of the odd ones, the odd positions being winter semesters. For a student whose first term is a winter semester they are the offering $\offered(\adm + 2j-1) = \mathcal{C} \setminus M_{s}$, $\offered(\adm + 2j) = \mathcal{C} \setminus M_{w}$ ($j \ge 1$). Their sequences correspond to plans from the initial state, which place nothing in the admission term, and (L1) places a module only in a term of its season. The slot reads (14) and (15) on the footprint, so a record that takes further modules of $G_{F}$, or more than 120 credits, still meets it with the extra modules as surplus, whereas Hahn et al.\ exclude such records. Their constraint (17), that a module is taken at most once, holds because a passed module leaves $\avail$ when the improvement condition never holds, and the condition $|E| \le 2$ in (14) is a condition on the set $E$.

	\subsubsection{Breaks and summer terms}
	\label{sec:terms-finding}

	The three IIT Palakkad regulations bound the duration of a program in semesters, and they leave the semesters of a withdrawal out of the count. The B.Tech.\ regulation~\cite{iitpkd-btech} allows at most twelve semesters, ``excluding the period of break that the student may have taken on valid grounds'' (R2.8, R10.2), and fourteen for a dual degree or a double major (R10.4). The note to R10 states that its timelines exclude the semesters withdrawn under R9. R9.1 lets the Senate permit a student to withdraw for a semester or longer, normally for a continuous period of at most two semesters. The M.Tech.\ and M.Sc.\ regulations~\cite{iitpkd-mtech,iitpkd-msc} say the same with a maximum of six semesters and the permission of the Dean (M.Tech.\ R2.3.1, R6.4.1; M.Sc.\ R2.3.1, R9.1, R9.2). 

	These clauses fix $\dmax = 12$ for the B.Tech.\ and $\dmax = 6$ for the M.Tech.\ and the M.Sc., and B.Tech.\ R10.4 fixes $\dmax = 14$, which a double major takes from $\Sigma$ and a dual degree from $\Psi$. A withdrawn semester is a break, and we take $\rho = 2$, the length of one break of the normal maximum. The permission to withdraw is the decision of an authority, which we do not model, and a withdrawal is simply read off the record. B.Tech.\ R9.1 bounds one continuous period, normally at two semesters, whereas the model bounds the breaks of the whole program, and every break after the second takes the place of a term of study. R11.2 makes an absence of more than six weeks without sanctioned leave a ground for termination, whereas the model reads any empty regular term as a break. Finally, R10.1 awards the degree only after the end of the eighth semester, whereas the calculus has no minimum duration and enables $\mathsf{finish}$ as soon as $\qualifies(T,B,\Phi)$ holds.

	B.Tech.\ R7.1 lets a contact course be offered ``during the regular semester or in summer vacation'' to students who have obtained a U grade in a core course. M.Tech.\ and M.Sc.\ R4.10.1 say the same of final-year students, with ``summer''. We read the summer as a calendar term outside $\mathit{Regular}$, which leaves it out of the duration, and a contact course as the failed course itself, offered in that term. A student with no term of study left can still pass a failed core course there, up to the deadline.

	B.Tech.\ R7.3 and M.Tech.\ and M.Sc.\ R4.10.4 withhold a contact course when a regular course on the same subject is offered in that period, which is a fact about $\offered$. So is the condition of R7.1 that a teacher willing to offer the course is found. The model does not express the condition that the student must hold a U grade in the course (R7.1), since $\avail$ would also admit a first attempt in a summer term and the attempt rule does not read the current term. Nor does it express the limit of two contact courses in a semester or a summer (B.Tech.\ R7.2; M.Tech.\ and M.Sc.\ R4.10.5), which counts one kind of course within a term. The same holds for the request that B.Tech.\ R7.4 asks of a final-year student and for the bar of B.Tech.\ R7.6 on withdrawing from a contact course. Under M.Tech.\ R6.4.2, a student who has only three credits of program electives and three of open electives left may take up other work and complete them through NPTEL courses during the break. That is a registration in a break, which here would make the term a term of study.

	\subsection{What lies outside}
	\label{sec:divergence}

	\subsubsection{Average and credit floor}
	\label{sec:div-average}
		
	  The average $\gpa$ places no limit on how many electives may leave a category whose minimum still holds, and further electives may enter under a slot unbounded above, whereas R24.4 (M.Tech.\ R7.5, M.Sc.\ R6.5) leaves out one elective of a category. Both rules of R24.4 restore the limit as averaging rules (Section~\ref{sec:cgpa-finding}). R24.3 (M.Tech.\ R7.3, M.Sc.\ R6.3) counts a failed core course in the running average and a failed elective not at all, so that average reads the category of a course and is not an average over a footprint. 

	IIT Palakkad B.Tech.\ R25.1~\cite{iitpkd-btech} asks for a CGPA of 5.0, considering only the successfully completed courses, for the award, and R2.7 and R24.4 keep additional courses out of the final CGPA. That is $\mathit{gpa}_{\min} = 5$ under the average $\gpa$ of the whole footprint, which leaves the additional courses out as surplus. The two rules of R24.4 are not monotone, since the default names the lowest-graded elective that can be spared, which a raise can change, and both ask the footprint to hold all but at most one credited elective of each category, which a further passed elective can prevent. Under them the results of Section~\ref{sec:planning} that read the average need not hold, although they hold for the B.Tech.\ under $\gpa$ and under the rule of Section~\ref{sec:bounds-finding} that leaves out the online courses, which is monotone.
	
	 The calculus has no per-term floor. The floors of IIT Palakkad B.Tech.\ R2.8~\cite{iitpkd-btech} (registration) and R8.1 (earned credit) are progression gates (Section~\ref{sec:gates-finding}).
	
	\subsubsection{Bounds on what is taken}
	\label{sec:div-taken}
	
	Every bound of the language constrains a footprint, whereas some regulations bound the surplus.
	
	The IIT Palakkad B.Tech.\ regulation~\cite{iitpkd-btech} limits additional work to eighteen credits (R2.7, R6.3), and R24.4 lets a student register for at most six additional courses. The M.Tech.~\cite{iitpkd-mtech} and M.Sc.~\cite{iitpkd-msc} regulations limit it to nine credits (R4.1.5, M.Tech.\ R7.6, M.Sc.\ R6.6). 
	
	Such bounds are downward closed over the record, whereas satisfaction is upward closed by Corollary~\ref{thm:upward}, so no requirement expresses them. The planning layer relies on upward closure. If a further enrollment could falsify a requirement, an admissible registration could falsify the curriculum that a plan was about to satisfy, and Lemma~\ref{lem:safety} would be false. 
	
	 The registration layer can carry such a bound. Attempt limits are downward closed in the same sense, and $\avail$ places them on registration and not on satisfaction. A cap on the credited total of the record can be placed there too, as a clause of $\avail$ withdrawing every course once $\Gamma_{\creditm}(\credited{T})$ reaches the limit. When the degree total is fixed, this bounds the surplus. Lemma~\ref{lem:safety} fails under it, since passing a registered course can bring the record to the cap, which withdraws every course at once, including those a plan still has to place. No regulation in the corpus states an exact degree total with no permitted surplus. 
	
	\subsubsection{Demands spanning multiple labels}
	\label{sec:div-spanning}
	
	Definition~\ref{def:satreg} composes labels solely through disjointness, so the language cannot constrain the combined footprint of two labels.
	
	The IIT Palakkad M.Tech.\ regulation~\cite{iitpkd-mtech} requires between 54 and
	60 credits for the degree while imposing separate lower bounds on five categories whose minima sum to 32 credits. The total therefore spans the labels, as do that of the M.Sc.\ regulation and those of B.Tech.\ R2.14 and R2.15 (Section~\ref{sec:doublemajor-finding}). R2.2.6 of the M.Tech.\ and M.Sc.\ regulations spans two labels (Section~\ref{sec:bounds-finding}), and at MIT~\cite{mit-girs} the Communication Requirement spans the humanities requirement and the major.
	
	A bound may straddle any composition inside a single label, so a limit shared between two parts of one demand is expressible. Whether such a requirement is expressible therefore depends on how the regulation partitions its labels. The IIT Palakkad M.Tech.\ regulation places program electives and project work under separate labels, whereas the M.Sc.~\cite{iitpkd-msc} regulation, drafted alongside it, combines them into a single label. A joint bound on the two, such as the 9 to 21 credits that the M.Sc.\ regulation asks for, is therefore a single slot under the M.Sc.\ regulation, whereas under the M.Tech.\ regulation it would span two labels.
	
	B.Tech.\ R2.5~\cite{iitpkd-btech} states the professional major as 63 credits with at least 15 from electives, which at the curriculum, where $S_{\mathit{PMC}}$ and $S_{\mathit{PME}}$ are known, is a single two-bound slot, 
	\[
	\Allowance\big(S_{\mathit{PMC}} \cup S_{\mathit{PME}}, 63, 63, \creditm,\ \Allowance(S_{\mathit{PME}}, 15, \infty, \creditm, \Draw(S_{\mathit{PMC}} \cup S_{\mathit{PME}}))\big),
	\]
	with the total outermost so that it refines the regulation's slot, under one label. At the level of the regulation, whose pools are $\mathcal{C}$, the same slot is $\mathsf{Exactly}(63, \mathcal{C})$ and the floor has no effect. However, R2.15 awards a second major on the core of the second discipline alone, and $\Phi_{s} \dres (\mathcal{M},\mathcal{D}(\Phi_{s}))$ in the double major is the secondary's core alone only if the core is a label of its own and $\mathcal{D}(\Phi_{s})$ is empty. With core and electives as separate labels, as Example~\ref{exa:running} has them, the total of 63 spans the two and is left to the curriculum's arithmetic. With one label, the double major of R2.15 is not a merge. 
	
	\subsubsection{Deliberate double counting}
	\label{sec:div-double}
	
	A course assigned to one label cannot also satisfy another, because $\sep$ is the only conjunction of two requirements and labels are composed by disjointness.
	
	MIT~\cite{mit-girs} deliberately permits overlap. The Communication Requirement is satisfied by four communication-intensive subjects, two in the humanities, arts and social sciences and two in the major, and most of them also count toward other General Institute Requirements or the major. Under IIT Palakkad B.Tech.\ R2.13~\cite{iitpkd-btech} the twelve credits of a minor may also count toward the 144 credits of the degree, provided they lie outside the Program Major Core and Program Major Electives.
	
	The competency layer models the MIT case. Let $\dem(k_{H})$ require two of the communication-intensive subjects in the humanities and $\dem(k_{M})$ two of those in the major, and place $k_{H}$ and $k_{M}$ among the reads of the regulation. The reads take no footprint, so the same subjects still satisfy the humanities requirement and the major. The encoding does not record the four subjects MIT states, since no label holds them.
	
	The B.Tech.\ overlap has no encoding, because a minor is a separate requirement on the same record (Section~\ref{sec:minors}), whose twelve credits may come from anywhere in the degree. 
	
	\subsubsection{Bounds on refinement}
	\label{sec:div-refine}

	R2.5~\cite{iitpkd-btech} lets a stream make at most 3 of its 6 Science and Mathematics Elective credits mandatory. This clause on curricula bounds how far a curriculum may tighten the regulation's slot. For $S' \subseteq S_{\mathit{SME}}$ weighing six credits, the curriculum slot $\Allowance(S_{\mathit{SME}}, 6, 6, \creditm, \mathsf{Mandatory}(S'))$ refines $\mathsf{Exactly}(6, S_{\mathit{SME}})$ and violates the clause. Such a bound would constrain $\sqsubseteq$ itself and the language has none. Example~\ref{exa:running} only records the clause, which is left to the authority that approves curricula.

	\subsubsection{Term-boundary progression gates}
	\label{sec:gates-finding}
	
	Passau \S9(3)~\cite{passau-astupo} requires 30 credits by semester three or 40 by semester four, as its curriculum repeats~\cite{passau-curriculum}. IIT Palakkad B.Tech.\ R2.8 and R8.1~\cite{iitpkd-btech} require at least nine credits a semester to be registered and earned respectively, and R8.1 issues a warning after one shortfall and termination after two consecutive ones. R2.8 allows fewer than nine registered credits in special situations, with the Dean's permission, and R8.1 asks for nine earned credits or whatever remains, with a grade average of at least 5. The M.Tech.\ and M.Sc.\ regulations state the rule for earned credit without the allowance for what remains (M.Tech.\ R7.9~\cite{iitpkd-mtech}, M.Sc.\ R6.9~\cite{iitpkd-msc}). MIT asks for one communication-intensive subject a year and lets its Committee on Academic Performance act on a student who falls behind~\cite{mit-girs}.

	 ETH Art.~30 and~33~\cite{eth-po} and Heidelberg \S3(7)--(8)~\cite{heidelberg-po} set the deadlines of Section~\ref{sec:windows-finding}, with exclusion and the loss of the right to examination, respectively, as sanctions. Melbourne's 2019 course map~\cite{unimelb-map} similarly requires students to complete at least four subjects at each year level before progressing to the next.

	Under Heidelberg \S3(10) the right to examination lapses if, within five semesters of the end of the standard period of study, the coursework of Annex~1 or Annex~5 is not complete or the Bachelor's thesis has not been registered. Exceptions are permitted when the student is not responsible for the delay. Unlike the credit-threshold gates above, this one names a specific act, the registration of the thesis. These gates are conditions on the record tied to $\tau$ and not to the duration, and the calculus does not represent them. A fuller treatment would state them as further clauses of Definition~\ref{def:transitions}.

	\section{Conclusion}
	\label{sec:conclusion}
	
	We have presented a calculus for degree regulations in which a requirement consumes credit from a footprint, $\sep$ keeps the footprints of its conjuncts disjoint, and achievements are read without being consumed. Upward closure and the soundness of refinement rest on no property of a particular regulation. Lemma~\ref{lem:safety} asks only that the attempt rule be monotone, or allow no more than a monotone rule that makes the same states feasible, as that of R23.4 does (Section~\ref{sec:attempts-finding}), and, under a minimum grade average, that the averaging rule be monotone. By Corollary~\ref{cor:time}, feasibility can be lost only when a grade is awarded or lowered, a course is dropped, a term ends or the program is ended, a raise of a failing grade withdraws an attempt, or, under a minimum average, a grade is raised to a passing grade below the highest.
	
	The requirement language bounds what may be credited and not what may be taken (Section~\ref{sec:divergence}), since satisfaction is upward closed and such bounds are not. It composes labels only through disjointness, so whether a demand on the combined footprint of two labels is expressible depends on how a regulation partitions its labels. It also lets no course discharge two credit demands, so MIT's Communication Requirement is carried by the competency layer, although no label then records its subjects. 
	
	The calculus has no examination layer, that is, no account of the structure within a course. The ETH, Münster, Passau and Heidelberg regulations state rules on examinations, resits and dependencies between them (Section~\ref{sec:attempts-finding}). Hahn et al.~\cite{hahn2024} model examination tasks and their dependencies, whereas the counting rule counts resolved enrollments. They also generate plans, which we do not do. Nine documents of the corpus state term-boundary progression gates (Table~\ref{tab:outside}). These tie a threshold in credits, subjects or examinations passed, or an act such as registering the thesis, to a semester or year, most of them with a sanction, and the transitions do not express them. 

	 The offering is taken as known for every term that remains, whereas an institution may announce it only a term ahead. The corpus was not read for offering patterns beyond the contact courses of Section~\ref{sec:terms-finding}, and the season constraints of Hahn et al.\ are the one pattern we encode.

	A graduating plan places courses only in the terms after the current one. A state can therefore fail to be feasible while a registration in the current term would complete the degree. Admitting the current term into a plan would break Lemma~\ref{lem:safety}, because one registration can displace another under the term's ceiling.
	
	 Deciding satisfaction is in NP, since a footprint, its division among the conjuncts, a choice of branches and a footprint for each competency read, with its division and its choice of branches, form a certificate. It is NP-hard already for a single $\mathsf{Exactly}$ slot, which is subset sum over the credits of a pool, although, when $\simrel = \eqrel$, that slot is decided in time pseudo-polynomial in the credits. With an arbitrary $\simrel$, which need not be $\eqrel$ (Section~\ref{sec:nodouble-finding}), a single slot over courses of one credit already contains the independent-set problem, by the reduction that Parameswaran et al.~\cite{parameswaran2011} give for forbidden pairs.

	Take a conjunction of $\Gather$ slots in count mode, or with uniform credits, each carrying $\Allowance$ bounds over pairwise disjoint sub-pools of its pool, and let $\simrel = \eqrel$. In that fragment the demands of a slot are bounds on disjoint parts of a footprint, and we expect the search for a witness to reduce to a flow problem, as Parameswaran et al.\ show for slots without such bounds. The reduction does not survive varied credits, since the fragment then contains subset sum. Nor does it survive stacked bounds over arbitrary crossing pools, unless $\mathrm{P} = \mathrm{NP}$. A slot that asks for $k$ courses and allows at most one from each pair $\{u,v\}$ of adjacent vertices of a graph, whose vertices are the courses, contains the independent-set problem. Disjunction makes satisfaction NP-hard even in count mode. For sets $S_{1},\dots,S_{n}$ of three courses each among $3q$ courses, all of them passed and no two of them similar, a separating composition of $q$ copies of $\bigvee_{j}\mathsf{Mandatory}(S_{j})$ is satisfied exactly when $q$ of the sets are pairwise disjoint, which is exact cover by three-element sets. 
    
    Computing the average $\gpa$ reduces to questions of the same kind. For a value $v > 0$, the average is at least $v$ exactly when some satisfying footprint $W$ with letter-graded weight has $\sum_{e \in W_{\ell}} \Gamma_{\creditm}(\course(e)) \cdot (\point(\grade(e)) - v) \ge 0$. This is satisfaction with a linear objective, so a search on $v$ computes the maximum. For the IIT Palakkad B.Tech., the institute core and the major core are compelled course by course (Example~\ref{exa:running}) and R2.7 caps additional work at eighteen credits, so the search ranges over the few electives that a footprint can leave out.

	Beyond satisfaction, a plan is a schedule, whose courses must follow their prerequisites and fit the remaining terms under the ceiling. Plan existence stays in NP when the offering and the regular terms are given as periodic tables, $\dmax$ and $\rho$ are written in unary and the attempt rule and membership in $\mathcal{V}(W)$ are decided in polynomial time, as they are for every rule of Section~\ref{sec:validation} except the attempt rules that read $T,B \models \Phi$, with the resolution, the plan and further footprints added to the certificate. These are, for each term of the plan, a footprint for each competency outside $B$ on which the eligibility in (L1) relies, with its division and its choice of branches. When $\mathit{gpa}_{\min} > 0$, the certificate also holds a set $A \in \mathcal{V}(W)$ with $\mu(A) \ge \mathit{gpa}_{\min}$, for the footprint $W$ of the final record. For the improvement condition $T,B \models \Phi$, it also holds one for satisfaction at each record after which a repeat is placed. The rule of R23.4 makes the same states feasible, so plan existence under it is the same question. The ceiling makes plan existence NP-hard for a second reason, independent of subset sum, since when a curriculum compels a set of courses that have no prerequisites and are offered in every term, plan existence is bin packing, as Turaev et al.~\cite{turaev2026} show.
	
	\section*{Acknowledgments}
	\addcontentsline{toc}{section}{Acknowledgments}
	    The author used Claude (Anthropic) to assist with the literature survey, parsing and summarizing the corpus documents, writing the Python implementation and the Lean proofs, and improving the presentation of the paper.

	\begingroup
	\raggedright
	
	\endgroup
\end{document}